%% file: main.tex
\documentclass[preprint,3p,times]{elsarticle}

\input{packages}
\journal{Nuclear Instruments and Methods in Physics Research Section A}

\makeatletter
\def\ps@pprintTitle{%
  \let\@oddhead\@empty \let\@evenhead\@empty
  \def\@oddfoot{\raisebox{0mm}[0pt][0pt]{\parbox{\textwidth}%
    {\footnotesize\itshape Prepared for submission to NIM-A\hfill\today}}}%
  \let\@evenfoot\@oddfoot}
\makeatother

\begin{document}


\begin{frontmatter}

\title{Wafer Process Quality Control of the ATLAS High Granularity Timing Detector Pre-Production LGAD Sensors}

\input{HGTD_authors_Elsevier_20261118}

\begin{abstract}
The increase of the instantaneous luminosity at the HL-LHC will be a challenge for the ATLAS detector. To mitigate pile-up effects, a High Granularity Timing Detector (HGTD) will be integrated into the forward regions of ATLAS, as precise timing information will improve the correct assignment of tracks to vertices. HGTD will utilise the novel Low-Gain Avalanche Diode (LGAD) technology for its sensors. Each sensor is a $15 \times 15$ array of $\SI{1.3}{\milli\meter} \times \SI{1.3}{\milli\meter}$ LGAD pads. A total of 22000 usable sensors are foreseen to be produced and tested. For the wafer Process Quality Control (PQC) campaign, an equal amount of test-structures are produced alongside the sensors, and measured at two sites to monitor the wafer production process quality and uniformity and extract wafer-level fabrication parameters during production. The devices included in the test-structures are two different LGAD geometries, a PIN diode, a MOS capacitor, Van-der-Pauw structures and Gate-Controlled-Diodes. Each device is used to extract electrical parameters related to the wafer quality and uniformity. The PQC setups at the two sites are described, and the results of the initial HGTD sensor production, which corresponds to $5 \, \%$ of the total production volume, are presented. These measurements contributed in establishing the exact methodology for the full-scale testing during production and in defining concrete criteria for the wafer acceptance.
\end{abstract}


\end{frontmatter}


\input{sections/introduction}
\input{sections/sensors}
\input{sections/setup}
\input{sections/daq_software}
\input{sections/parameters}
\input{sections/results}
\input{sections/conclusions}

\input{sections/acknowledgements}

\bibliographystyle{elsarticle-unsrt-etal}
\bibliography{bibliography}

\end{document}

%% file: packages.tex
\usepackage{amssymb}
\usepackage{amsmath}
\usepackage{lipsum}
\usepackage{multirow}
\usepackage{adjustbox}
\usepackage[colorinlistoftodos]{todonotes}
\usepackage{placeins}
\usepackage{siunitx}
\usepackage{minted}
\usepackage{subcaption}
\usepackage{float}
\usepackage{lineno}
\usepackage{adjustbox}
\usepackage{graphicx}
\usepackage{tikz}
\usepackage{hyperref}
\usepackage{xurl}
\usepackage{cleveref}
\usepackage{upgreek}

\renewcommand{\unit}[1]{\, \mathrm{#1}}

\newsavebox\pcboxA
\newsavebox\pcboxB
\newsavebox\pcboxC
\newsavebox\pcboxD
\newlength\pcH

%% file: HGTD_authors_Elsevier_20261118.tex
\author[mainz]{T.~Manoussos\texorpdfstring{\corref{cor1}}{}}
\ead{theodoros.manoussos@cern.ch}
\author[usp]{G.T.~Saito\texorpdfstring{\corref{cor1}}{}}
\ead{g.saito@cern.ch}
\author[rabat]{M.~Ait~Tamlihat}
\author[tdli,sjtu]{H.M.~Alfanda}
\author[jinr]{N.~Atanov}
\author[jinr]{O.~Atanova}
\author[mascir]{I.~Azzouzi}
\author[ihep]{J.~Barreiro~Guimar\~{a}es~Da~Costa}
\author[ifae]{L.T.~Bazzano~Hurrell}
\author[lpnhe]{T.~Beau}
% ...
\affiliation[mainz]{organization={Institut f\"{u}r Physik and PRISMA$^{++}$ Excellence Cluster, Universit\"{a}t Mainz}, city={Mainz}, country={Germany}}
\affiliation[usp]{organization={Instituto de F\'isica, Universidade de S\~ao Paulo}, city={S\~ao Paulo}, country={Brazil}}
\affiliation[rabat]{organization={Facult\'e des sciences, Universit\'e Mohammed V}, city={Rabat}, country={Morocco}}
\affiliation[tdli]{organization={State Key Laboratory of Dark Matter Physics, Tsung-Dao Lee Institute, Shanghai Jiao Tong University}, city={Shanghai}, country={China}}
\affiliation[sjtu]{organization={State Key Laboratory of Dark Matter Physics, Key Laboratory for Particle Astrophysics and Cosmology (MOE), Shanghai Key Laboratory for Particle Physics and Cosmology, School of Physics and Astronomy, Shanghai Jiao Tong University}, city={Shanghai}, country={China}}
\affiliation[jinr]{organization={Affiliated with an international laboratory covered by a cooperation agreement with CERN}}
\affiliation[mascir]{organization={Moroccan Foundation for Advanced Science Innovation and Research (MAScIR)}, city={Rabat}, country={Morocco}}
\affiliation[ihep]{organization={Institute of High Energy Physics, Chinese Academy of Sciences}, city={Beijing}, country={China}}
\affiliation[ifae]{organization={Institut de F\'isica d'Altes Energies (IFAE), Barcelona Institute of Science and Technology}, city={Barcelona}, country={Spain}}
\affiliation[lpnhe]{organization={LPNHE, Sorbonne Universit\'e, Universit\'e Paris Cit\'e, CNRS/IN2P3}, city={Paris}, country={France}}
% ...
\affiliation[cern]{organization={CERN}, city={Geneva}, country={Switzerland}}
% ...
\cortext[cor1]{Corresponding authors}

%% file: sections/introduction.tex
\section{Introduction}
\label{sec:intro}

The Large Hadron Collider (LHC) at CERN \cite{LHC} undergoes a High Luminosity upgrade (HL-LHC) \cite{HL-LHC}, which, starting from 2030, will increase the delivered luminosity by a factor of five w.r.t. the original design value, reaching instantaneous luminosities up to $\mathcal{L} = \SI{7.5e34}{\per\centi\meter\squared\per\second}$ \cite{HL-LHC}. This poses a significant challenge for the performance of the ATLAS detector \cite{ATLAS}, as the detector occupancy (pile-up) is expected to increase to an average of 200 interactions per bunch crossing. To mitigate pile-up effects in the Phase-II upgrade of the ATLAS experiment for the HL-LHC, a High Granularity Timing Detector (HGTD) will be integrated in the forward (end-cap) regions of ATLAS, between the new all-silicon Inner Tracker (ITk) and the Liquid Argon (LAr) calorimeter, covering a pseudo-rapidity range of $2.4 < \left| \eta \right| < 4.0$ \cite{CERN-LHCC-2020-007}. High-precision timing information improves the probability of correct assignment of tracks to primary vertices. The target per-track time resolution for minimum ionizing particles for HGTD is $35 \, \mathrm{ps}$ at the beginning of operation, up to $50 \, \mathrm{ps}$ after a $1 \, \mathrm{MeV}$ neutron-equivalent fluence of $2.5 \times 10^{15} \, \mathrm{n_{eq}/cm^2}$ and a total ionizing dose of $2 \, \mathrm{MGy}$. In addition to timing, HGTD will precisely measure the bunch-by-bunch luminosity, which is essential for high-precision measurements \cite{CERN-LHCC-2020-007}.

The detector consists of two disks on each end-cap symmetrically placed $3.5\unit{m}$ away from the interaction point, each containing two double-sided layers, ensuring multiple hits per track. In total, there are 8032 modules, each $\sim 2 \times 4 \, \mathrm{cm^2}$, composed of two sensors bump-bonded to two ASICs and glued on a PCB. The ASIC is a custom low-jitter front end readout chip that has been developed by HGTD, called ALTIROC \cite{ASIC, ASIC_TB}. Each channel of the ASIC consists of a mixed analogue-digital front-end read-out that includes a front-end amplifier, a constant fraction discriminator (CFD) and a time-to-digital converter (TDC). The ASIC is capable of of timing measurements with jitter under $70\unit{ps}$ for a $4\unit{fC}$ signal, while the minimum threshold at which the discriminator can be tuned is $2\unit{fC}$.

This paper introduces the Process Quality Control (PQC) of the initial HGTD sensor production and presents the first results. The HGTD sensors as well as the quality control procedures for the sensors and the quality control-test structures are introduced in \cref{sec:sensor}. An overview of the setups used for PQC measurements as well as the data acquisition software and the parameter extraction methods are described in \cref{sec:setup} and the results for the PQC of the initial production are presented in \cref{sec:result}. Finally, in \cref{sec:conclusion}, a conclusion and an outlook are given.

%% file: sections/sensors.tex
\section{The HGTD Sensors}
\label{sec:sensor}

\subsection{Low-Gain Avalanche Diodes (LGADs)}
\begin{figure}[h]
    \centering
    \includegraphics[width=0.37\textwidth]{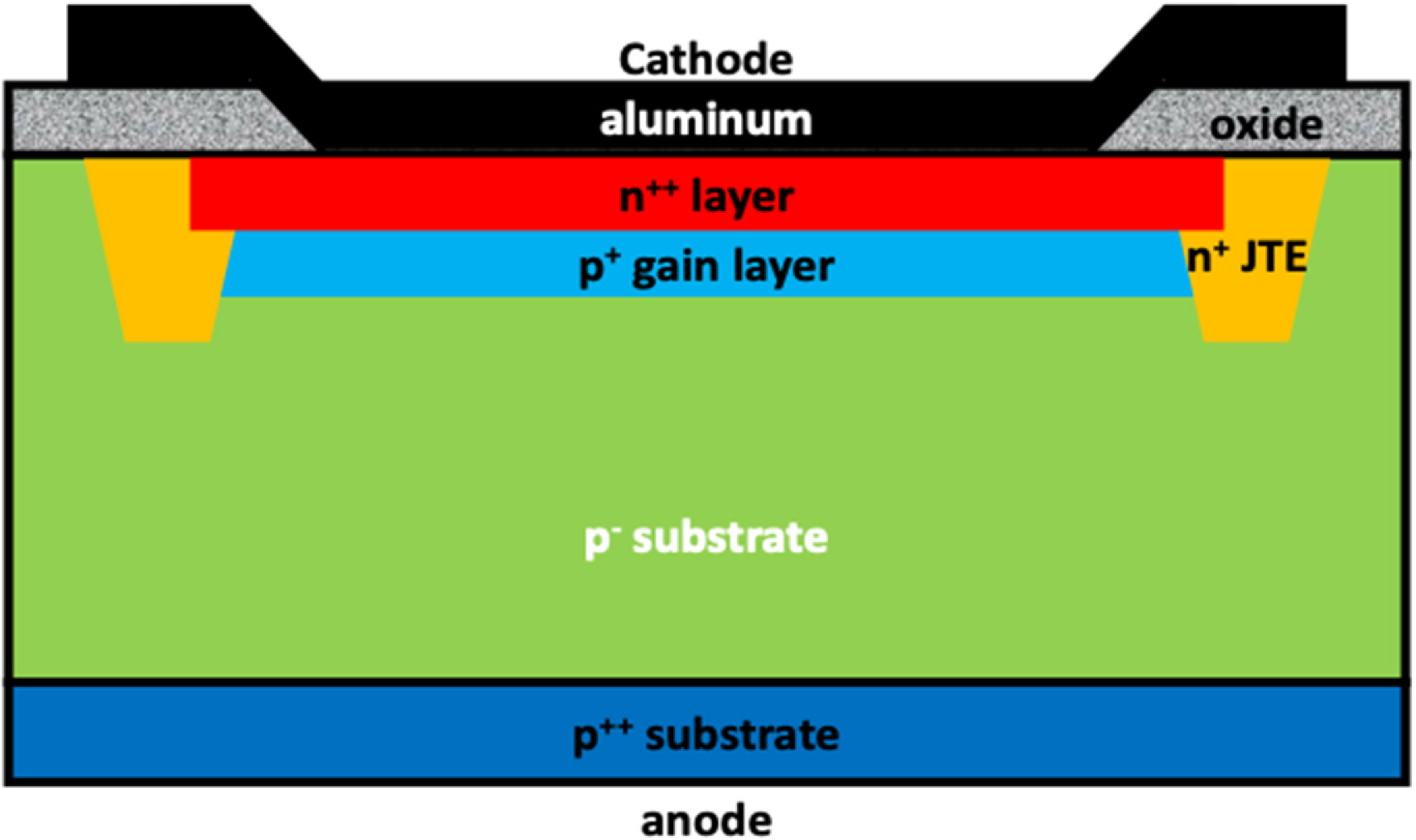}
    \caption{Schematic cross-section of an LGAD \cite{LGADs_IHEP-IME}, modified from \cite{IHEP_400keV}. Dimensions are not to scale.}
    \label{fig:LGAD_scheme}
\end{figure}

The HGTD sensors are based on the Low-Gain Avalanche Diode (LGAD) technology \cite{LGAD_CNM}. The n-in-p diode structure with the additional boron-doped p-type gain layer (\cref{fig:LGAD_scheme}) provides a moderate charge multiplication by a factor between 10 and 100. The gain enhances the signal-to-noise ratio and allows for thinner detectors, down to tens of $\upmu$m, reducing the rise time of the signal. Large signal to noise ratio and low rise time result in the reduction of the jitter and timewalk contributions and therefore in excellent temporal resolution. The active thickness of the HGTD sensors is $50 \, \mathrm{\upmu m}$. In addition, the small detector thickness mitigates the Landau contribution to the time resolution, which originates from statistical fluctuations of the ionization profile along the depth of the sensor, and contributes about $30\unit{ps}$ in $50\unit{\upmu m}$ thick sensors \cite{RIEGLER2025170808}.

HGTD LGADs require a hit efficiency in the central region of the pad $> 97 \, \%$ at the beginning of their lifetime, down to $> 95 \, \%$ at the end. The most probable value of the delivered charge signal should be at least $10 \, \mathrm{fC}$ down to $4 \, \mathrm{fC}$ at the start and at the end of the detector operation respectively. In order to enhance radiation hardness, the gain layer of the LGADs is carbon-enriched \cite{Ferrero:2018fen, Padilla:2020sau}, as it was established in a series of test beam campaigns \cite{Agapopoulou:2022vxk, HPK, Garcia:2021ujp} that this reduces the acceptor removal constant. In this way, the sensors can withstand a fluence of up to $2.5 \cdot 10^{15}\unit{n_{eq}/cm^2}$ \cite{CERN-LHCC-2020-007}. The maximum electric field to protect the sensor from destructive single event breakdown, was determined to be $11 \, \mathrm{V/\upmu m}$ \cite{SEB} corresponding to an operating voltage of $550 \, \mathrm{V}$ for $50\unit{\mu m}$ thick sensors.

The sensors are fabricated on $200\unit{mm}$ wafers by the Institute of Micro-Electronics (IME) of the Chinese Academy of Sciences \cite{IME:CAS_overview}. Each wafer can accommodate 52 main sensors and test-structures. Two designs have been selected; the IHEP-IME design of the Institute of High Energy Physics (IHEP) \cite{LGADs_IHEP-IME} and the USTC-IME design of the University of Science and Technology of China (USTC) \cite{LGADs_USTC-IME}. Both designs follow the same specifications. Approximately 90\% of the produced sensors will be of the IHEP-IME design, while about 10\% will be of the USTC-IME design. For HGTD 16064 sensors are needed. During module assembly a yield of $75\%$ is estimated, thus around 22000 good sensors need to be delivered to HGTD by the vendors. Assuming a production yield for sensors of about $40\%$, the HGTD sensor production will consist of about 1000 wafers.

Before launching the full sensor production, an intermediate step called pre-production was initiated. In this process, 32 wafers of both designs were produced and tested. This corresponds to approximately $5 \%$ of the total sensor production volume. The aim of the pre-production is to test the final wafer and sensor design in various testing campaigns and establish procedures in preparation for all steps of production, quality control and module assembly. The only difference between pre-production and production sensors is the total thickness of the sensors. For pre-production, wafers were thinned to $300 \, \mathrm{\upmu m}$, while the native wafer thickness of $775 \, \mathrm{\upmu m}$ is used for production, to increase robustness of ASIC and sensor assemblies \cite{Thermal_cycling}. The active thickness of $50\, \mathrm{\upmu m}$ is retained.

\subsection{Quality Control of the HGTD Sensors}
To ensure good and uniform sensor performance, quality control measurements are performed in several stages of the production. These include \textit{Company Quality Control} (CQC), \textit{Sensor Quality Control} (SQC), \textit{Process Quality Control} (PQC) and \textit{Irradiation Tests} (IT). The vendor perform the Company Quality Control on all HGTD main sensors, while the HGTD collaboration performs the Sensor Quality Control (SQC) on a selected fraction of sensors to verify the consistency with the CQC. In both CQC and SQC, only current-voltage (IV) characteristics of the LGAD sensors are studied. Good sensors are selected based on the breakdown voltage of the sensor and on the uniformity of breakdown voltage and leakage current across the 225 pads. More information on the CQC and the SQC can be found in \cite{SQC}. 

\subsection{Quality-Control Test-Structures}
\label{subsec:QC-TS}
\begin{figure}[htbp]
    \centering
    \includegraphics[width=\linewidth]{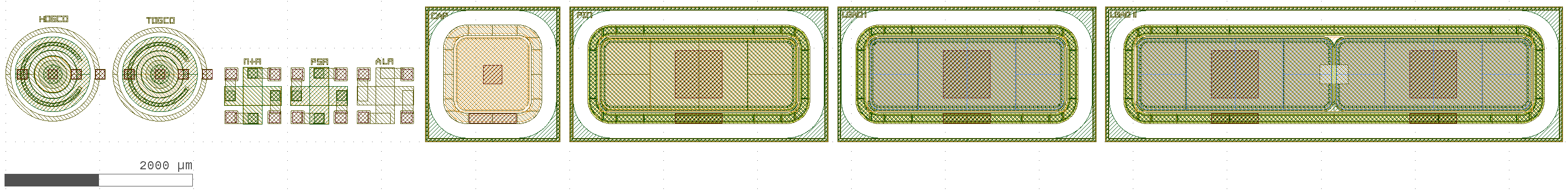}
    \caption{Test-structure of the IHEP-IME design. The devices on the structure are, from left to right, two Gated-Controlled Diodes (GCD), three Van-der-Pauw (VDP) structures, a Metal-Oxide-Semiconductor (MOS) capacitor a P-in-N (PIN) diode, a single LGAD and a double LGAD. The top-layer layout of USTC-IME design is identical.}
    \label{fig:layout}
\end{figure}

While CQC and SQC are performed on main sensors, Process Quality Control and Irradiation Tests are performed on \textit{Quality-Control Test-Structures} (QC-TS). For every main sensor, there is a corresponding test-structure produced directly alongside it, as seen in \cref{fig:wafer_photo}. The test-structures consist of several sub-devices, including a $1\times2$ LGAD, a single LGAD pad, a PIN diode, a Metal-Oxide-Semiconductor (MOS) capacitor and Van-der-Pauw (VDP) resistance structures (see \cref{fig:layout}). Due to geometrical constraints, the LGAD pads on the test-structures do not have the same aspect ratio as the pads on the main sensors, however their area is identical to the main sensor pads. In this way, the measured electrical properties of the test-structure LGADs can be directly compared with the main sensor LGADs.

For radiation-hardness tests, one test-structure per wafer is irradiated to the end-of-life fluence of $2.5 \cdot 10^{15}\unit{n_{eq}/cm^2}$ to confirm the effectiveness of carbon implantation. The $1\times2$ LGAD is tested with the transient current technique (TCT), so that the gain-layer depletion voltage and the gain at $100 \, \mathrm{V}$ before and after irradiation are extracted. More information on irradiation tests can be found in \cite{IT}.

\subsection{Process Quality Control}
\label{subsec:PQC}
The Process Quality Control (PQC) campaign consists of measurements of devices on the test-structures, that give access to a series of wafer-level technology parameters related to wafer fabrication. These parameters are used to ensure wafer quality and uniformity. Furthermore, they will be monitored during the whole production phase in order to flag deviations occurring in different production batches.

The electrical parameters extracted in the PQC process include the LGAD breakdown voltage ($V_{\mathrm{bd}}$), the gain-layer depletion voltage and the full-depletion voltage, as well as the capacitance at full depletion and the leakage current of the single LGAD device at $80\% \times V_{\mathrm{bd}}$. Moreover, the oxide thickness and the flat-band voltage are extracted by measuring the capacitance-voltage curve of the MOS capacitor. The sheet resistances of the implantations ($\mathrm{n^+}$ and p-stop) as well as of the aluminium layer are measured on the respective Van-der-Pauw (VDP) structures. Gate Controlled Diodes (GCD) are included in the test-structure to measure surface currents. Initial tests with GCDs have shown, however, that the setup is not sensitive enough to measure surface currents. Therefore measurements of GCDs were not systematically conducted during pre-production.

\begin{figure}[h]
    \centering
    \includegraphics[width=0.8\linewidth]{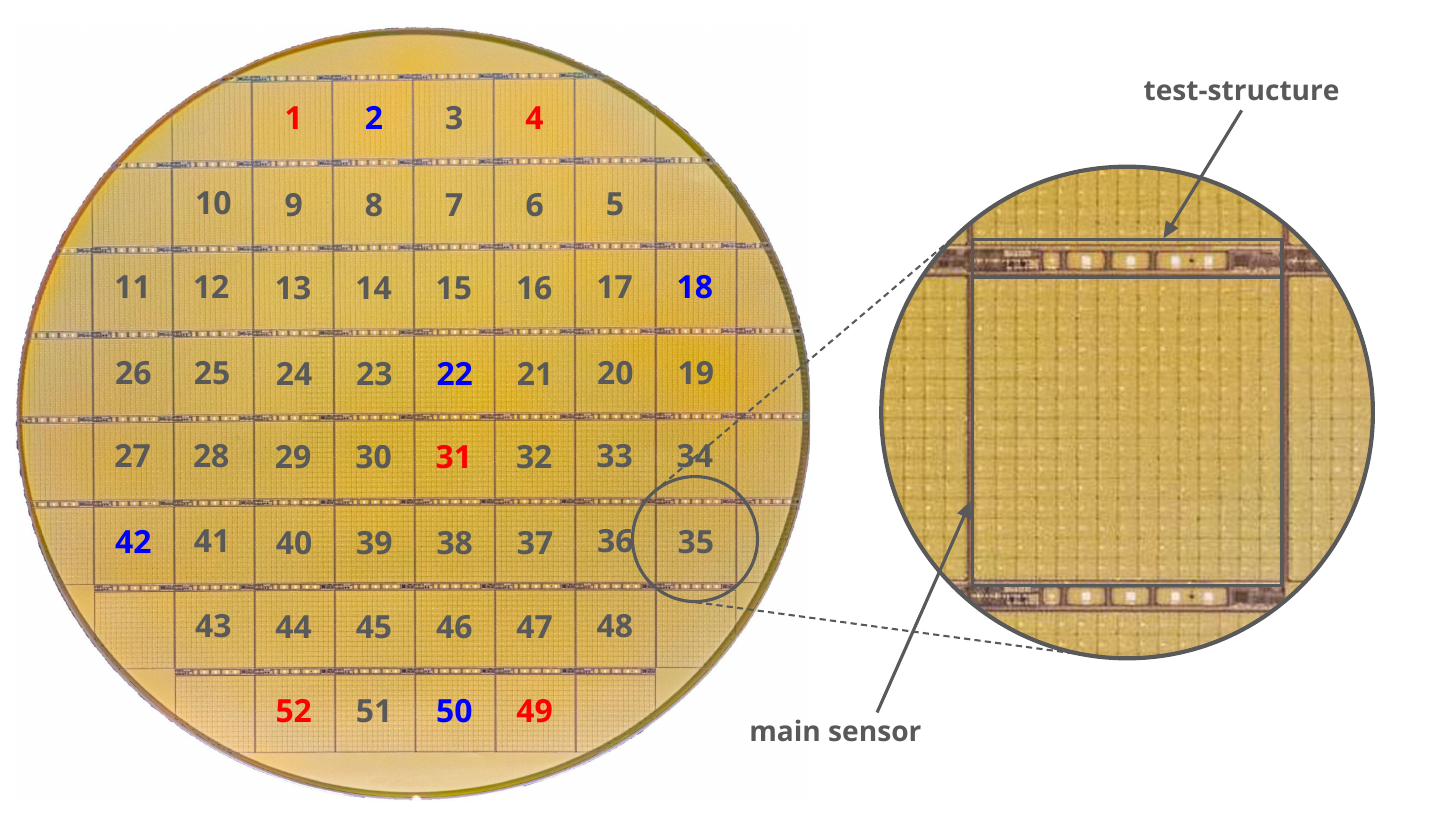}
    \caption{A picture of an IHEP-IME pre-production wafer showing the position numbering adopted for HGTD. Positions 1, 4, 31, 49 and 52 are distributed to USP and positions 2, 18, 22, 42 and 50 to CERN. The test-structure corresponding to the respective position is the one above the main sensor. The USTC-IME wafer design has a similar layout/numbering scheme. The main difference is that the corresponding test-structure is located on the left side of the main sensor.}
    \label{fig:wafer_photo}
\end{figure}

The only hard acceptance criterion applied in the PQC is the relative root-mean-square (RMS) per wafer of the gain-layer depletion voltage, as it should be below 2\% per wafer. Other parameters are monitored and significant deviations trigger further actions in multiple stages. In the first stage, the measurement is repeated to exclude contact issues between the structure pads and the probe card needles and an optical inspection of the structure is performed. If the deviations persist, correlations with measurements from the same wafer at other PQC sites or with the corresponding main sensor are studied. Finally, correlations with high-level performance measurements from the same production batch are studied. In case a serious issue with the wafer is confirmed, the wafer may be rejected. For PQC, the main testing sites are CERN and University of S\~ao Paulo (USP). Each main site receives five structures per wafer during pre-production and ten structures per wafer during production. Each institute receives structures from the same positions on all wafers (see \cref{fig:wafer_photo}). Sharing structures in this consistent way rules out any positional dependence on measurements of different wafers.

In this paper, the results of the PQC of the sensor pre-production will be presented. The HGTD sensor pre-production consists of 23 IHEP-IME wafers and 9 USTC-IME wafers. For the PQC, 19 IHEP-IME and 5 USTC-IME pre-production wafers were measured. In total, 10 test-structures per wafer were measured by the two main sites, resulting in 240 measured structures.

%% file: sections/setup.tex
\section{Experimental Technique}
\label{sec:setup}
In this section, an overview of the experimental setup used for the PQC of the HGTD sensors in the main testing sites, CERN and USP, is presented, along with a detailed description of the measurement procedures, the data acquisition software and the parameter extraction techniques.

\subsection{The Setup}
\begin{figure}[htbp]
    \centering
    \subfloat[]{
    \includegraphics[height=0.35\linewidth]{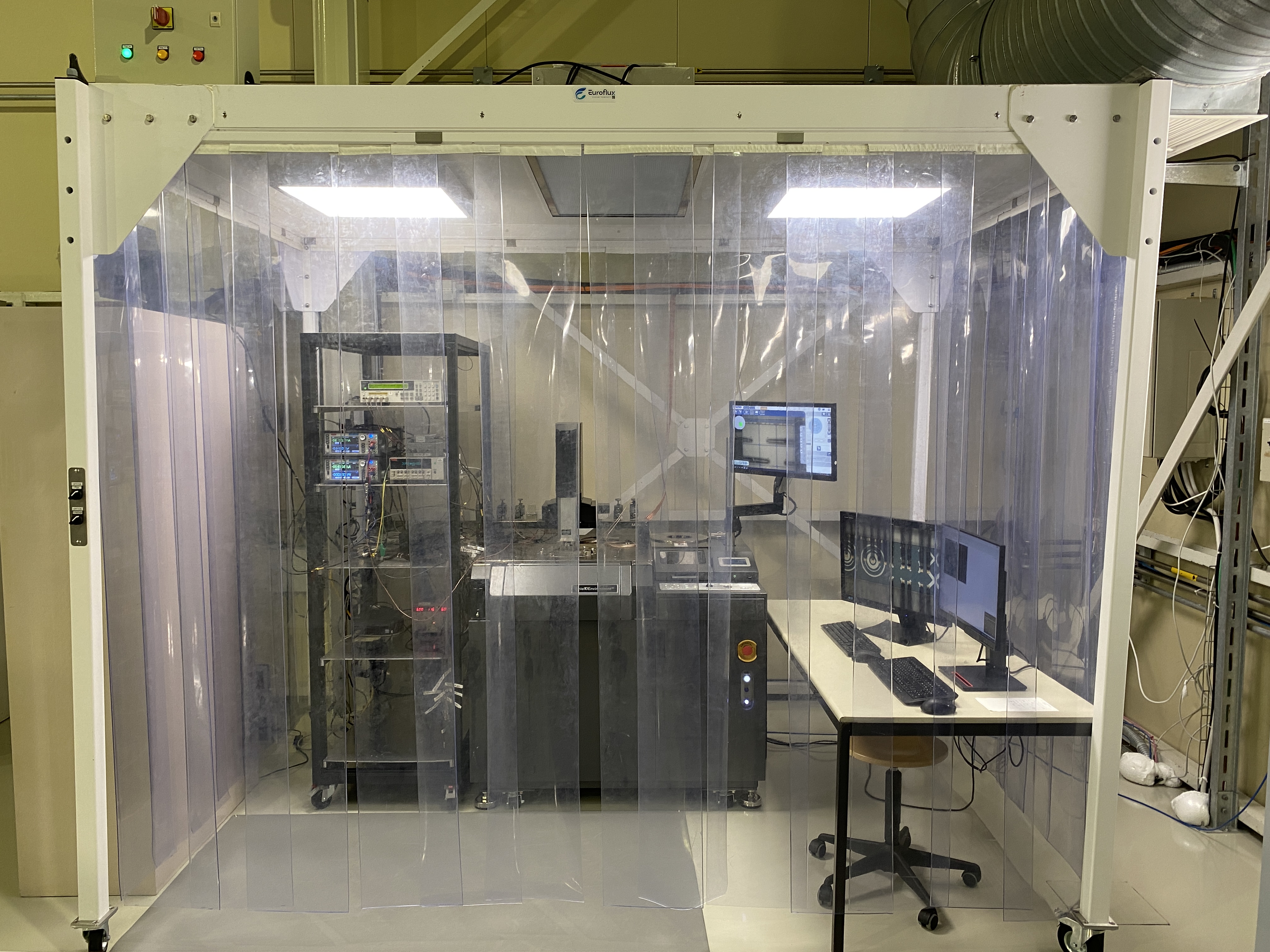}
    }
    \hspace{10pt}
    \subfloat[]{
    \includegraphics[height=0.35\linewidth]{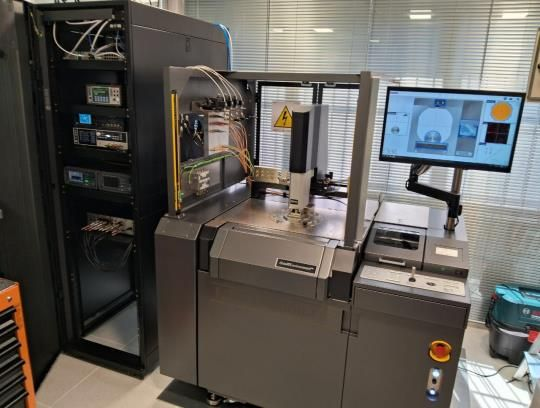}
    }
    \caption{PQC dedicated setups at CERN (a) and USP (b).}
    \label{fig:probe_station}
\end{figure}

Two experimental setups have been designed, implementing a test procedure that minimizes human intervention. The measurements are performed in a semi-automatic probe station located in a clean room of at least ISO-7 to prevent contamination.
The probe-stations at the 2 main testing sites are shown in \cref{fig:probe_station}. The temperature measurement is set at \SI{20}{\celsius} at both sites, with the probe station chamber ensuring a closed environment that stabilizes the temperature. At CERN the probe station controls the chuck temperature in a sub-\SI{0.1}{\celsius} level and at  USP the temperature is controlled via the air conditioning of the clean room and the chuck temperature is measured to be at \SI{20.1\pm0.1}{\celsius}. 

\begin{figure}
    \centering
    \sbox\pcboxA{\includegraphics[height=1cm]{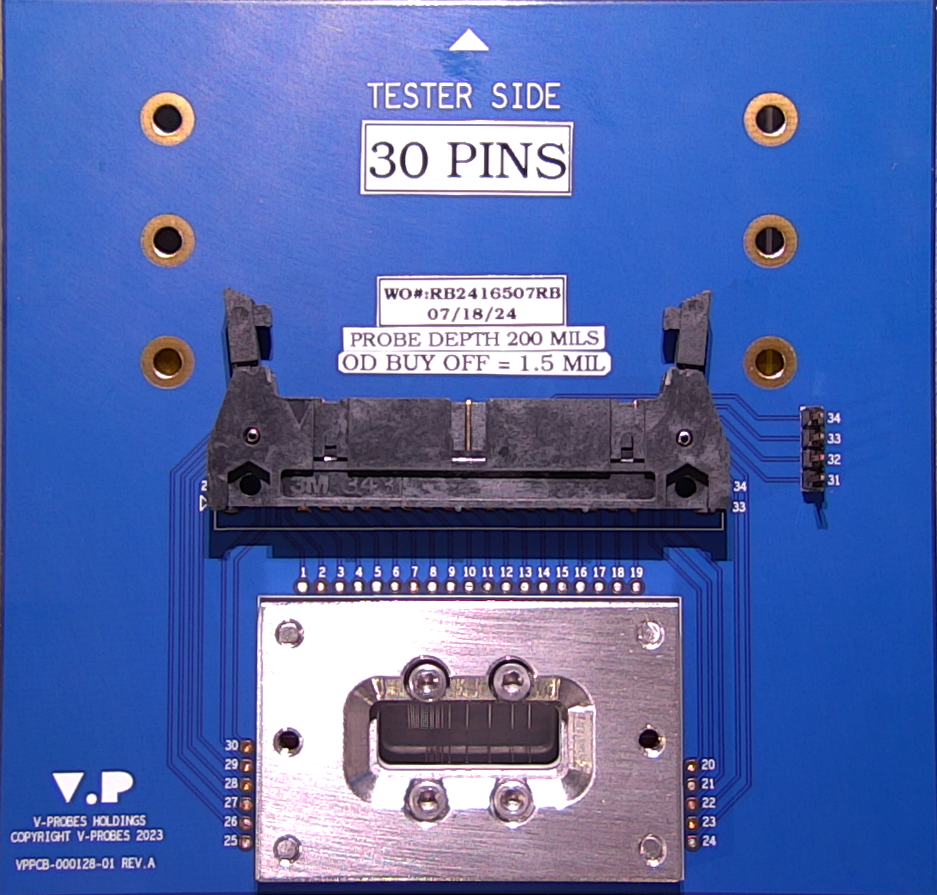}}%
    \sbox\pcboxB{\includegraphics[height=1cm]{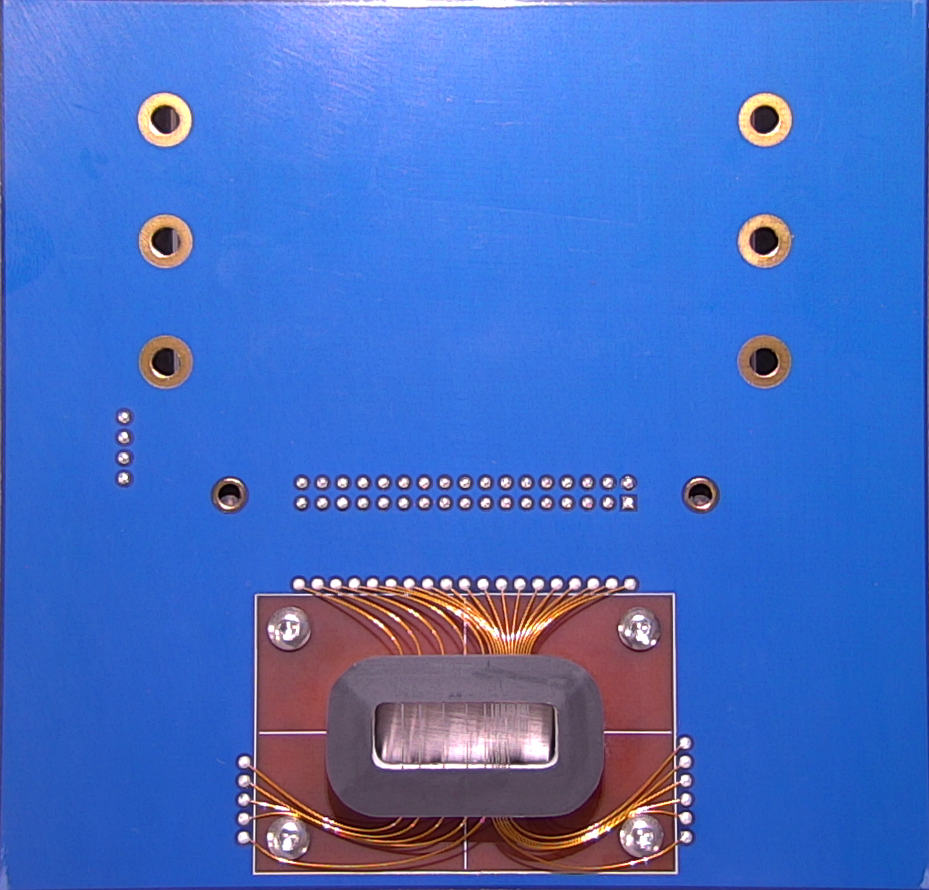}}%
    \sbox\pcboxC{\includegraphics[trim={2cm 9cm 0 9cm}, clip, height=1cm]{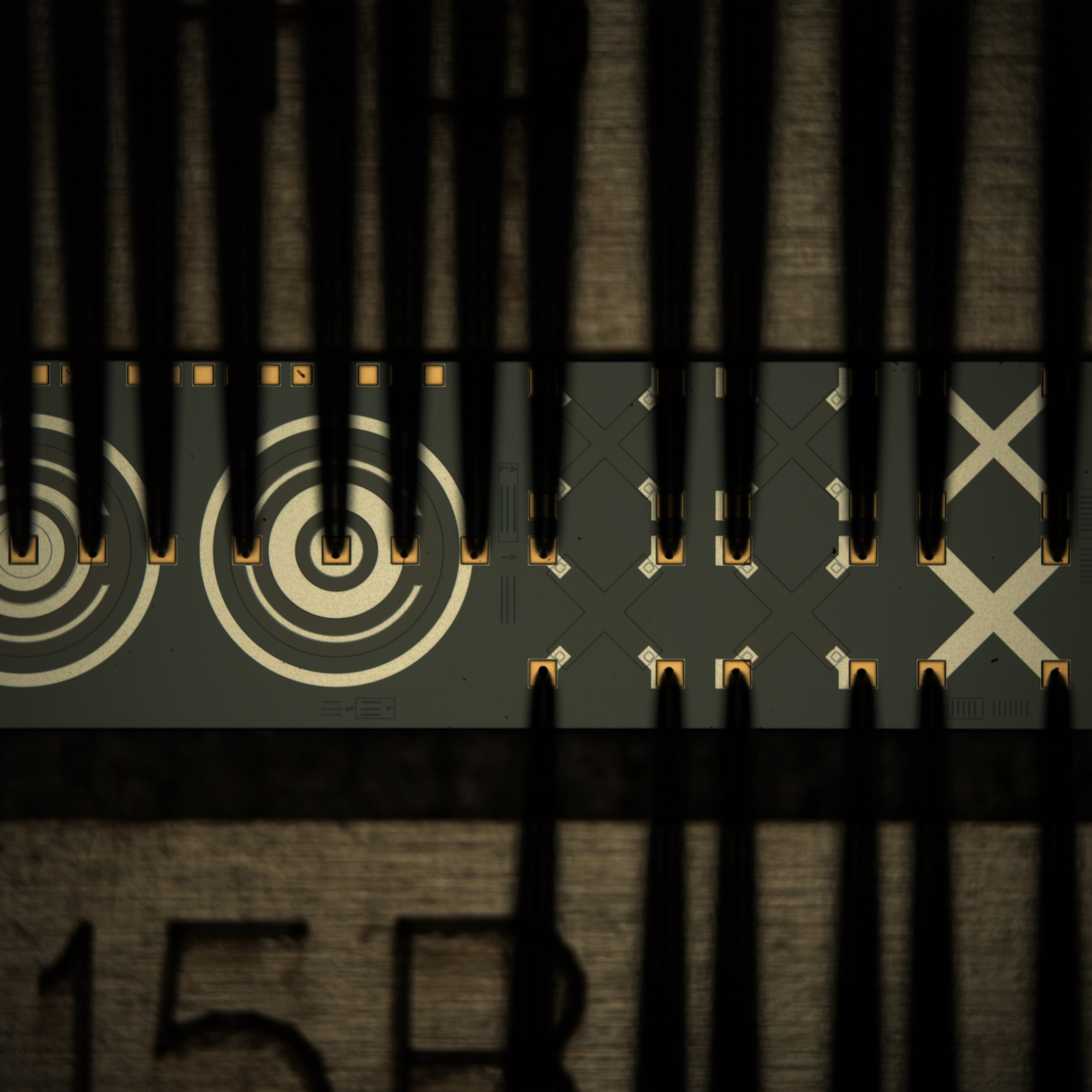}}%
    \sbox\pcboxD{\includegraphics[height=1cm]{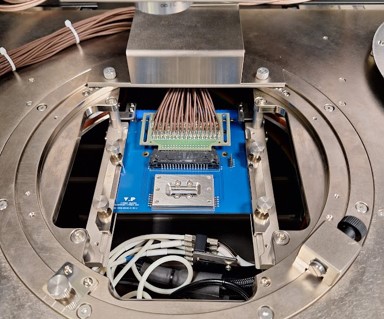}}%
    \setlength\pcH{\dimexpr\linewidth-12pt\relax}%
    \setlength\pcH{\dimexpr 1cm*\pcH/\numexpr\wd\pcboxA+\wd\pcboxB+\wd\pcboxC+\wd\pcboxD\relax\relax}%
    \makebox[\linewidth]{%
        \subfloat[]{\resizebox{!}{\pcH}{\usebox\pcboxA}}\hfill
        \subfloat[]{\resizebox{!}{\pcH}{\usebox\pcboxB}}\hfill
        \subfloat[]{\resizebox{!}{\pcH}{\usebox\pcboxC}}\hfill
        \subfloat[]{\resizebox{!}{\pcH}{\usebox\pcboxD}}%
    }
    \caption{\textit{From left to right:} (a) Top view of the test-structure probe card. (b) Bottom view of the probe card with the 30-needle-spider. (c) Probe card needles contacting a test-structure. (d) Probe card with cable adapter card installed in the probe station.}
    \label{fig:probe_card}
\end{figure}

A custom 30-pin probe card (see \cref{fig:probe_card}) that matches the pad layout on the test-structures has been developed. All 30 pins contact the corresponding pads of the test structures. An adapter card (see \cref{fig:probe_card}) is used to interface between the probe card and 30 individual shielded cables connected to a custom automatic 32-channel switch matrix. The matrix (see \cref{fig:cabling_scheme}) switches the electrical connections to instruments between different test structures during automated measurements. It consists of 8 output channels and 4 rows. When an output channel is activated, each input connects to the output of the respective row. The shields of the coaxial cables connected to the probe card is grounded though the front panel of the switch matrix which is connected to the earth through the power line. The probe station and the rack are individually connected to the common ground of building, so that no ground loop is formed that could induce noise in the system.

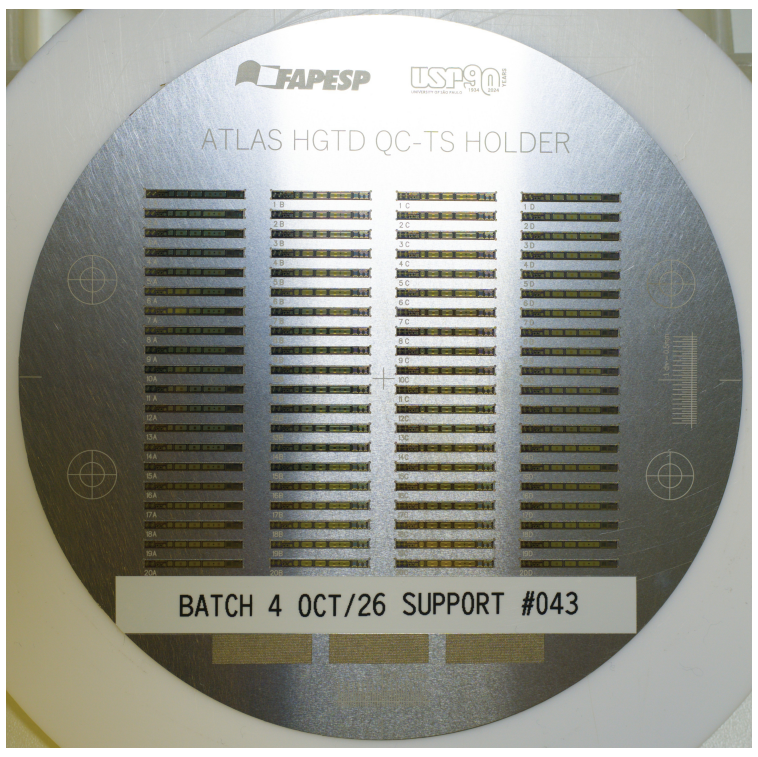
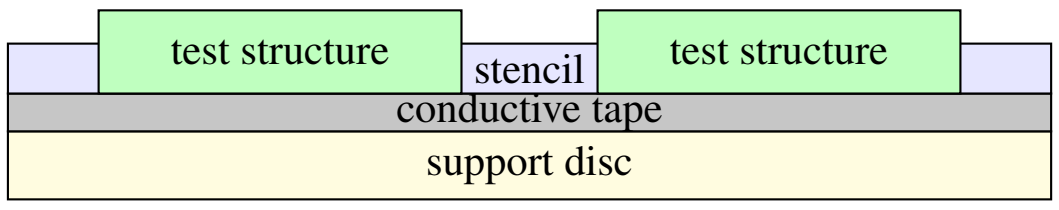
\begin{figure}[h]
    \centering
    \subfloat[]{
        \includegraphics[width=0.3\linewidth]{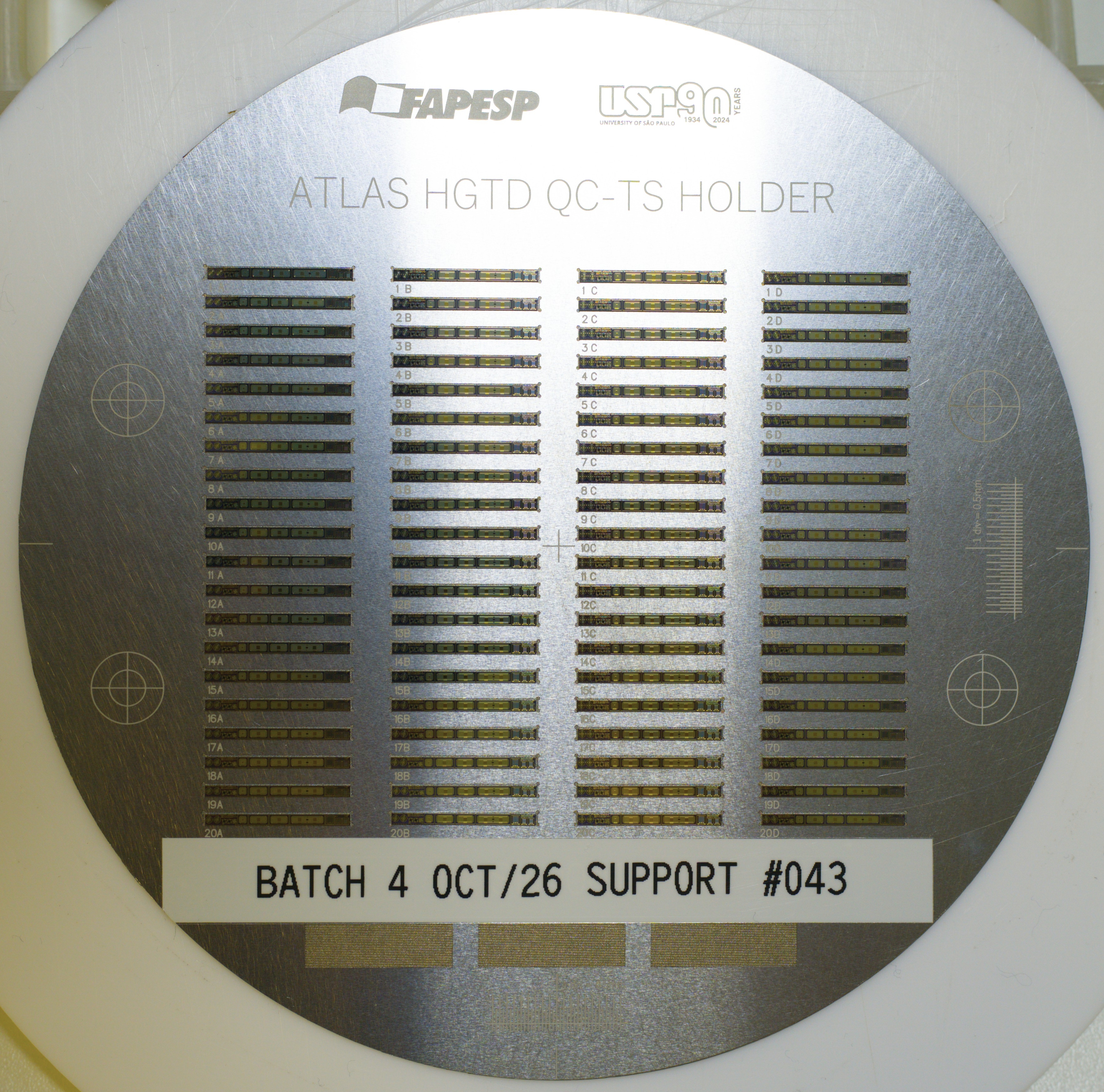}
    }\hspace{25pt}
    \subfloat[]{
        \begin{tikzpicture}[scale=1, font=\footnotesize]
        \colorlet{substrate}{yellow!15}
        \colorlet{thin}{gray!45}
        \colorlet{oxide}{blue!10}
        \colorlet{metal}{green!25}
        
        \def\W{6.9}    
        \draw[fill=substrate] (0,0)    rectangle (\W,0.45)
        node[midway] {support disc};
        \draw[fill=thin]      (0,0.45) rectangle (\W,0.7)
        node[midway, inner sep=0pt] {conductive tape};
        \draw[fill=oxide]     (0,0.7) rectangle (\W,1.03);
        
        \draw[fill=metal] (0.6,0.7) rectangle (3.0,1.25) node[midway] {test structure};
        \draw[fill=metal] (3.9,0.7) rectangle (6.3,1.25) node[midway] {test structure};
        
        \node at (\W/2,0.865) {stencil};
        \end{tikzpicture}
    }
    \caption{(a) Stencil with support disc loaded with test-structures. The stencil is made of aluminium and has $100 \; \mathrm{\upmu  m}$ thickness. The support disc is made of stainless steel and has a thickness of $400 \unit{\upmu m}$. Each stencil can fit up 80 structures, allowing for large-scale automated measurements. (b) Schematic cross section of the stencil with the support disc and the structures. Not to scale.}
    \label{fig:stencil}
\end{figure}

The elements described above enable automatic testing of a single test-structure by automatically measuring its devices serially. However, for the measurement of another structure the operator would still need to unload the old structure, load the new one, align the structure with the probe card and start the new measurement. This would require a substantial manual input and large-scale measurements would be impossible. For this reason, a custom stencil has been developed that can accommodate up to 80 test-structures. The stencil is attached to a $150\unit{mm}$-support-disc made of stainless steel using double-sided conductive tape and the test-structures are inserted into the stencil slots with their back side conductively connected to the support disc (see \cref{fig:stencil}), which is in direct contact with the chuck of the probe station. Therefore, the manual input is reduced in loading the structures in the stencil and the stencil in the probe station. The probe station is remotely operated and the chuck is moved to a position where the first die of the stencil is underneath the probe needles and visible through the microscope of the probe station. With image-recognition software, the structure is automatically aligned with the probe card and contact can be established by lifting the chuck. The test-structures also include scratch pads with the structure ID that is readable by the software to automatically obtain the production batch, the wafer and the position number as well as the ATLAS ID of the structure. The various measurements on the test-structure devices are conducted sequentially and independently. After the measurement is completed, the probe station moves to the next die and the alignment starts over. The full measurement of one structure takes approximately ten minutes, while alignment takes one additional minute. During the early stage of the pre-production, a small subset of structures has been measured directly on the probe-station chuck as well as with the stencil. No difference has been observed between the two measurements. Thus, the setup with the stencil does not introduce any bias or increased uncertainties to the measurements. 

\subsection{Measurement Procedure}
\label{subsec::meas}
In this subsection, the connection schemes for the three measurement categories will be presented, namely for capacitance over voltage (CV), current over voltage (IV) and Van-der-Pauw (VDP) sheet resistance measurements.

\paragraph{Guard Ring}
The LGADs, PIN and MOS structures have a guard ring which sinks edge and surface currents that may occur from outside the structures, thereby restricting the measurement volume to the geometric shape of the respective structure. The guard rings are connected through a resistance in the decoupling box to the source return path of the SMU which is the ground of the system.

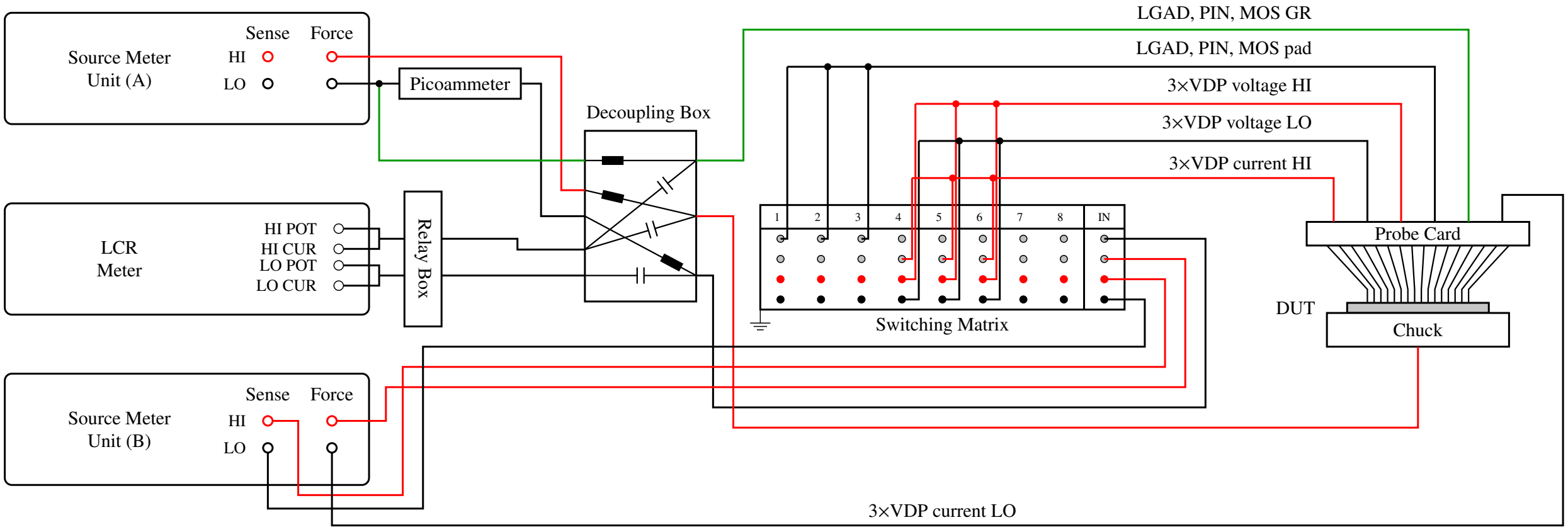
\begin{figure}
    \centering
    \resizebox{\linewidth}{!}{%
        \begin{tikzpicture}[
        font=\footnotesize,
        inst/.style  = {draw, thick, rounded corners=3pt, fill=white},
        box/.style   = {draw, thick, fill=white, inner sep=2pt},
        term/.style  = {circle, draw, fill=white, inner sep=0pt, minimum size=4pt},
        hi/.style    = {thick, red},
        lo/.style    = {thick, black},
        gr/.style    = {thick, green!60!black},
        dot/.style   = {circle, fill, inner sep=0pt, minimum size=3pt},
        res/.style   = {sloped, draw, fill=black, minimum width=3mm, minimum height=1.1mm, inner sep=0pt},
        capacitor/.style = {sloped, fill=white, minimum width=0.8mm, minimum height=2.2mm, inner sep=0pt,
                    append after command={(\tikzlastnode.north west) edge (\tikzlastnode.south west)
                                          (\tikzlastnode.north east) edge (\tikzlastnode.south east)}},
        ]
        
        \draw[inst] (-1.4,7.8) rectangle (4.0,9.45);
        \node[align=center] at (0.3,8.6) {Source Meter\\Unit (A)};
        \node at (2.5,9.15) {Sense};  \node at (3.45,9.15) {Force};
        \node[left, font=\scriptsize] at (2.3,8.8) {HI};  \node[left, font=\scriptsize] at (2.3,8.4) {LO};
        \coordinate (A-SHI) at (2.5,8.8);  \coordinate (A-FHI) at (3.45,8.8);
        \coordinate (A-SLO) at (2.5,8.4);  \coordinate (A-FLO) at (3.45,8.4);
        
        \draw[inst] (-1.4,4.975) rectangle (4.0,6.625);
        \node[align=center] at (0.3,5.8) {LCR\\Meter};
        \foreach \y/\t in {6.25/HI POT, 5.95/HI CUR, 5.705/LO POT, 5.405/LO CUR}
        \node[left, font=\scriptsize] at (3.35,\y) {\t};
        
        \draw[inst] (-1.4,2.45) rectangle (4.0,4.1);
        \node[align=center] at (0.3,3.25) {Source Meter\\Unit (B)};
        \node at (2.5,3.8) {Sense};  \node at (3.45,3.8) {Force};
        \node[left, font=\scriptsize] at (2.3,3.4) {HI};  \node[left, font=\scriptsize] at (2.3,3.0) {LO};
        \coordinate (B-SHI) at (2.5,3.4);  \coordinate (B-FHI) at (3.45,3.4);
        \coordinate (B-SLO) at (2.5,3.0);  \coordinate (B-FLO) at (3.45,3.0);
        
        \begin{scope}[shift={(7.2,4.95)}, scale=0.55, semithick]
        \draw[thick, fill=white] (0,0.4) rectangle (3,5);
        \coordinate (L1) at (0,4.2);  \coordinate (R1) at (3,4.2);
        \coordinate (L2) at (0,3.4);  \coordinate (R2) at (3,2.7);
        \coordinate (L3) at (0,2.7);  \coordinate (R3) at (3,1.1);
        \coordinate (L4) at (0,1.8);
        \coordinate (L5) at (0,1.1);
        \draw (L1) -- node[res, pos=0.25] {} (R1);
        \draw (L2) -- node[res, pos=0.25] {} (R2);
        \draw (L3) -- node[res, pos=0.78] {} (R3);
        \draw (L4) -- node[capacitor, pos=0.72] {} (R1);
        \draw (L4) -- node[capacitor, pos=0.6]  {} (R2);
        \draw (L5) -- node[capacitor, pos=0.5]  {} (R3);
        \end{scope}
        \node[above] at (8.15,7.7) {Decoupling Box};
        
        \def\w{0.6} \def\h{0.3} \def\hh{0.35}
        \def\mx#1{9.8+(#1-0.5)*\w}            
        \def\my#1{6.6-\hh-(#1-0.5)*\h}        
        \begin{scope}[shift={(9.8,6.6)}, font=\tiny]
        \draw[thick, fill=white] (0,0) rectangle (9*\w,-\hh-4*\h);
        \draw[thick] (0,-\hh) -- (9*\w,-\hh);
        \draw[thick] (8*\w,0) -- (8*\w,-\hh-4*\h);
        \foreach \i in {1,...,8}
        \node at ({(\i-0.5)*\w-0.05},-\hh/2) {\i};
        \node at (8.5*\w,-\hh/2) {IN};
        \foreach \x in {0.5,1.5,...,8.5}
        \foreach \c [count=\r] in {gray!50,gray!50,red,black}
          \node[circle, inner sep=0pt, minimum size=3pt, fill=\c,
                draw=\ifnum\r<3 black\else\c\fi] at (\x*\w,{-\hh-(\r-0.5)*\h}) {};
        \coordinate (g) at (0,-\hh-4*\h);
        \draw (g) -- ++(0,-0.2);
        \draw (g) ++(-0.15,-0.2) -- ++(0.3,0)
            (g) ++(-0.1,-0.25) -- ++(0.2,0)
            (g) ++(-0.05,-0.3) -- ++(0.1,0);
        \end{scope}
        \node[below] at (12.5,5.05) {Switching Matrix};
        
        \node[box, minimum width=3.3cm, minimum height=0.35cm] (card) at (19.55,6.175) {Probe Card};
        \foreach \i in {0,...,15} {
        \pgfmathsetmacro\xa{18.2+\i*2.7/15}
        \pgfmathsetmacro\xt{18.8+\i*1.5/15}
        \draw[semithick] (\xa,6.0) -- (\xt,5.35) -- (\xt,5.15);
        }
        \draw[thick, fill=gray!45] (18.5,5.0) rectangle (20.6,5.15);
        \node[left] at (18.15,5.075) {DUT};
        \draw[thick, fill=white] (18.2,4.5) rectangle (20.9,5.0);
        \node at (19.55,4.75) {Chuck};
        
        \draw[hi] (A-FHI) -| (6.85,6.82) -- (L2);
        \draw[lo] (A-FLO) -- (4.45,8.4);
        \node[box, minimum width=1.8cm, minimum height=0.45cm] (pico) at (5.35,8.4) {Picoammeter};
        \draw[lo] (pico.east) -| (6.55,6.435) -- (L3);
        \draw[gr] (4.15,8.4) |- (L1);
        \node[dot] at (4.15,8.4) {};
        
        \draw[lo] (3.55,6.25) -| (4.15,5.95) -- (3.55,5.95);
        \draw[lo] (3.55,5.705) -| (4.15,5.405) -- (3.55,5.405);
        \draw[lo] (4.15,6.1) -- (6.2,6.1) |- (L4);
        \draw[lo] (4.15,5.555) -- (L5);
        \node[box, rotate=-90, minimum width=2cm, minimum height=0.55cm] at (4.8,5.8) {Relay Box};
        
        \draw[gr] (R1) -| (9.55,9.2) -| (20.3,6.35);                   
        \draw[lo] (R3) -| (9.1,3.6) -| (16.4,{\my1}) -- ({\mx9},{\my1}); 
        \draw[hi] (R2) -| (9.4,3.3) -| (19.55,4.5);                     
        
        \draw[hi] (B-FHI) -| (4.25,3.9) -| (16.1,{\my2}) -- ({\mx9},{\my2});
        \draw[hi] (B-SHI) -- (2.95,3.4) |- (4.5,2.3) |- (15.8,4.2) |- ({\mx9},{\my3});
        \draw[lo] (B-SLO) |- (4.8,2.1) |- (15.5,4.5) |- ({\mx9},{\my4});
        \draw[lo] (B-FLO) |- (21.7,1.85) |- (20.8,6.75) -- (20.8,6.35);
        
        \def\yI{7.0} \def\yVL{7.55} \def\yVH{8.1} \def\yP{8.65}  
        \foreach \c in {1,2,3}
        \draw[lo] ({\mx\c},{\my1}) -- ++(0.10,0) -- ({\mx\c+0.10},\yP);
        \draw[lo] ({\mx1+0.10},\yP) -- (19.8,\yP) -- (19.8,6.35);
        \foreach \c in {4,5,6} {
        \draw[hi] ({\mx\c},{\my2}) -- ++(0.15,0) -- ({\mx\c+0.15},\yI);
        \draw[hi] ({\mx\c},{\my3}) -- ++(0.20,0) -- ({\mx\c+0.20},\yVH);
        \draw[lo] ({\mx\c},{\my4}) -- ++(0.25,0) -- ({\mx\c+0.25},\yVL);
        }
        \draw[hi] ({\mx4+0.15},\yI)  -- (18.3,\yI)  -- (18.3,6.35);
        \draw[lo] ({\mx4+0.25},\yVL) -- (18.8,\yVL) -- (18.8,6.35);
        \draw[hi] ({\mx4+0.20},\yVH) -- (19.3,\yVH) -- (19.3,6.35);
        \foreach \c in {2,3}   \node[dot] at ({\mx\c+0.10},\yP) {};
        \foreach \c in {5,6} {
        \node[dot, red] at ({\mx\c+0.15},\yI)  {};
        \node[dot, red] at ({\mx\c+0.20},\yVH) {};
        \node[dot]      at ({\mx\c+0.25},\yVL) {};
        }
        
        \node[above left] at (18.1,9.2)  {LGAD, PIN, MOS GR};
        \node[above left] at (18.1,\yP)  {LGAD, PIN, MOS pad};
        \node[above left] at (18.1,\yVH) {3$\times$VDP voltage HI};
        \node[above left] at (18.1,\yVL) {3$\times$VDP voltage LO};
        \node[above left] at (18.1,\yI)  {3$\times$VDP current HI};
        \node[above]      at (12.5,1.85)  {3$\times$VDP current LO};
        
        \foreach \p in {(A-SHI),(A-FHI),(B-SHI),(B-FHI)}
        \node[term, draw=red, thick] at \p {};
        \foreach \p in {(A-SLO),(A-FLO),(B-SLO),(B-FLO)}
        \node[term, thick] at \p {};
        \foreach \y in {6.25,5.95,5.705,5.405}
        \node[term] at (3.55,\y) {};
        
        \end{tikzpicture}
    }
    \caption{The full cabling scheme of the PQC setups with the connections of the probe card, the switch matrix, the decoupling box, the source meters (SMU), the LCR meter and the picoammeter. The lines marked as LGAD, PIN, MOS and 3xVDP are drawn with one single line but in reality the represent three diffconnectionserent cables respectively; they are presented with a single line here for the sake of simplicity.}
    \label{fig:cabling_scheme}
\end{figure}

\paragraph{Capacitance-Voltage (CV) Measurements}
During Capacitance-Voltage (CV) measurements, the capacitance of the device-under-test (DUT) is measured as a function of the bias voltage applied to it. The bias voltage is applied on the back of the device (bulk) through the chuck by a Source Meter Unit (SMU). The probe card needle that contacts the selected structure pad is connected to the source return path of the SMU. The capacitance is measured with an LCR meter that measures impedances by applying an AC voltage on the Device-Under-Test (DUT). By measuring the amplitude of the resulting AC current and the phase difference between the AC voltage and the AC current, the capacitance of the DUT is deduced, assuming an equivalent circuit of a capacitor in parallel with a resistor. The LCR connections and the DC voltage sourced by the SMU must be decoupled to protect the LCR meter from the DC offset exceeding its operational range. For this, a custom-made decoupling box (bias tee) is used that separates the LCR meter from the DC offset. It is shown and described on \cref{fig:cabling_scheme}. The amplitude of the AC signal was chosen to be $500 \; \mathrm{mV}$, while the frequency was $10 \; \mathrm{kHz}$, resulting in stable results for all measured device types. The capacitances inside the decoupling box are $100 \; \mathrm{nF}$ and the resistances are $300 \; \mathrm{k\Omega}$. The values were chosen to minimize the impact of the AC signal amplitude on the DC bias point.

\paragraph{Open Correction}
Before launching a sequence of CV measurements, an open correction measurement is carried out. In this measurement, the needles are separated from the sample and the LCR meter measures the parasitic capacitance of the setup, which is automatically subtracted from the measured value in subsequent measurements. This measurement is particularly important, since the parasitic capacitance is up to two orders of magnitude larger than the capacitance of the device-under-test. Thus, even minor setup changes have a significant impact on the capacitance measurements, therefore making open correction measurements essential for extracting the correct value.

\paragraph{Current-Voltage (IV) Measurements}
In IV measurements, the current through a DUT is measured as a function of the applied voltage. As for CV measurements, the voltage is applied on the back side. The leakage current is measured via the needle, where a picoammeter is connected in series between the needle and the low of the SMU. In addition, a relay box is integrated in the setup, in order to disconnect the LCR meter during the IV measurement and thereby avoid any interference with the permanently enabled AC voltage from the LCR to the SMU.

\paragraph{Van-der-Pauw Structures}
Van-der-Pauw (VDP) structures are used to determine the sheet resistance of the surface substrates, $\mathrm{n^+}$ and p-stop, and of the aluminium lines. The resistance is measured with the Van-der-Pauw (VDP) method \cite{VDP}, in which the samples are placed in the centre of four contact pads. A current is forced between two neighbouring contacts and the voltage is measured between the two opposite contacts. The measurement is conducted with the four-wire-measurement method of the SMU, where the pads at which the current is forced are connected to the force channels and the pads at which the voltage drop is measured are connected to the sense channels of the SMU. The measurement is always conducted in the same orientation; a rotation over the pads would be technically challenging with the current probe card design. Since wafers of the same design are processed at the factory with the same orientation, there will be no systematic offset due to orientation-related effects during the fabrication of the structures. This was confirmed by conducting measurements on a small sample of structures with individual needles in different orientations.

\begin{figure}[h]
    \centering
    \begin{tikzpicture}[thick, scale=0.5, transform shape]
    \def\d{2.2}    
    \def\m{3.6}    
    \def\cw{9mm}   
    
    \draw[line width=\cw, black!25] (-\d,\d) -- (\d,-\d)  (-\d,-\d) -- (\d,\d);
    
    \draw (-\m-0.7,-0.7) -- (-\m+0.7,0.7);
    
    \foreach \p/\x/\y in {A/-1/1, B/1/1, C/1/-1, D/-1/-1}
    \node[draw, fill=white, minimum size=12mm] (\p) at (\x*\d,\y*\d) {};
    
    \node[draw, circle, fill=white, minimum size=12mm, font=\Large\bfseries] (V) at (-\m,0) {V};
    \node[draw, circle, fill=white, minimum size=12mm, font=\Large\bfseries] (I) at ( \m,0) {I};
    
    \draw (A.west) -| (V.north)  (D.west) -| (V.south);
    \draw (B.east) -| (I.north)  (C.east) -| (I.south);
    \end{tikzpicture}
    \caption{Resistance measurement with the VDP method. A current is forced between two neighbour pads and the voltage drop is measured between the other two. The resistance is the voltage drop over the current applied.}
    \label{fig:VDP_method}
\end{figure}
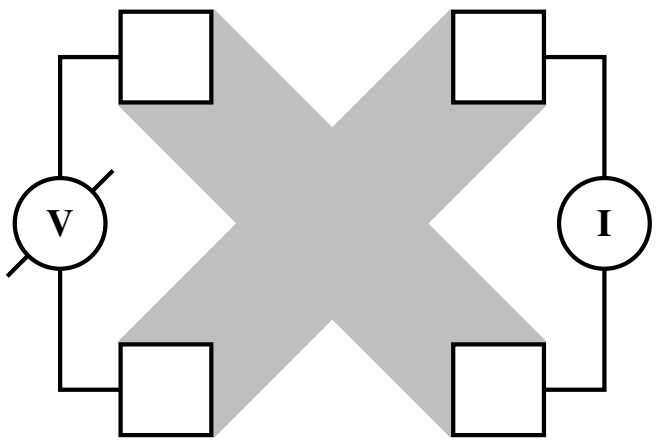

%% file: sections/daq_software.tex
\subsection{Data Acquisition Software}
Most of the instruments used for the data acquisition are commercial off-the-shelf test and measurement equipment.
For the data acquisition, alongside frameworks for data processing and visualization (numpy and ROOT \cite{rene_brun_2020_3895860}), a Python implemented VISA \cite{visa} library (pyvisa) is used for the low-level communication with the measurement instruments. 

By being fully automated, the software does not expect any user input. The program starts with its execution from a command-line interface and after loading the configuration file, it automatically starts a connection to the needed instruments followed by their configuration and a self-calibration of the relevant instruments (electrometer and sourcemeter). The offset correction of the LCR is not part of the program automated loop and should be executed by the user before starting any sequence of measurements. After the connection and configuration of the instruments, the main measurement loop of the devices on the test-structure is started. After each electrical measurement is performed, the parameter extraction method is called for each different structure. With the main measurement finished, the electrometer and sourcemeters are calibrated again, with these offsets also being stored on the database.
The software optionally asks for any user comments if configured to do so. Finally, the data is uploaded to the central database and the program ends.  Additionally, if any error or exception occurs, the program does not end abruptly. Instead, the voltage is first ramped down and then the program ends.

%% file: sections/parameters.tex
\subsection{Parameter Extraction}
In this subsection, the methods used for the extraction of the technology parameters will be presented. They are extracted via IV or CV curves or via voltage over current curves in the case of the resistance measurements. For every current, capacitance or voltage point that is measured by the meters, two values are recorded and averaged, to make the measurement more reliable. The settling times of the measurements, described below, have been chosen in a way that no systematic deviations are observed between the two measured values. The Number of Power-Line-Cycles (NPLC), (the integration time of one measurement), is set to 1 for all measurements, so that all structures on a support disc are characterized in under 24 hours, while a higher NPLC does not improve the measurements and only increases the measurement time, balancing  precision and measurement duration. The measurement ranges that are presented have been determined empirically during the very early stage of the pre-production.

\subsubsection{LGAD IV Measurement}

For the IV measurement of the LGAD, a reverse bias is applied, that ranges from $-3\unit{V}$ to $-230\unit{V}$. The measurement does not start from zero since some residual positive voltage can forward bias the device. Since a reverse bias is applied on the LGAD and the PIN, voltages and currents are negative numbers. However, for simplicity, in the plots as well as in the text where results on the LGAD and the PIN diode are presented, voltages and currents will be given as positive numbers. Measurements are performed in $4\unit{V}$ steps, while finer steps of $0.5\unit{V}$ are applied around the gain-layer depletion region ($22\unit{V}$ - $26\unit{V}$) and in the breakdown region, for currents between $20\unit{nA}$ and $1.2\unit{\upmu A}$. The ammeter is internally zero-corrected before the IV sweep and the configured settling at every new voltage point is $0.5\unit{s}$. A typical IV curve of an HGTD LGAD pad is shown in \cref{fig:IV_extraction}. From the IV measurement, the extracted parameters are the breakdown voltage ($V_{\mathrm{bd}}$) and the leakage current at the operation voltage $V_{\mathrm{op}} = 80 \, \% \times V_{\mathrm{bd}}$ ($I_{\mathrm{leak}}^{\mathrm{LGAD}}$). The breakdown voltage is defined as the voltage at which the leakage current of a single pad at $+20^{\circ} \mathrm{C}$ reaches $500\unit{nA}$. This value has been determined empirically, based on IV measurements of prototype LGADs \cite{LGADs_IHEP-IME}. The safe operation voltage lies at about $80 \, \%$ of the breakdown, as a sufficient gain is provided, while it is still below the breakdown region.

\subsubsection{PIN IV Measurement}

\begin{figure}[htbp]
    \centering
    \includegraphics[width=0.7\linewidth]{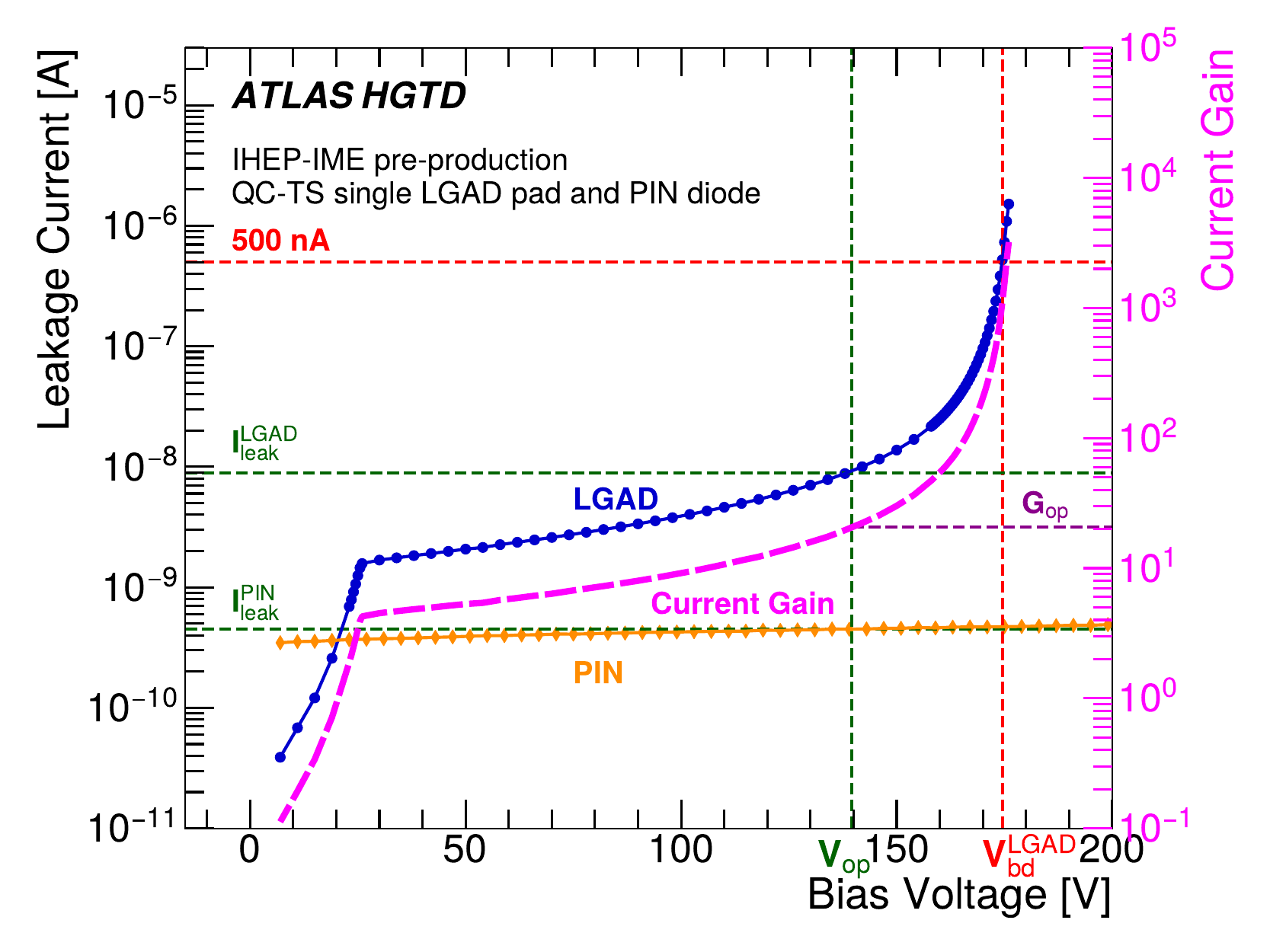}
    \caption{Example of a typical IV curve of a pre-production LGAD pad (blue) and a PIN diode (gold) for HGTD. The breakdown voltage of the LGAD ($V_{\mathrm{bd}}$) is defined as the voltage at which the leakage current reaches $500\unit{nA}$. The operation voltage of the LGAD is defined at $80\% \cdot V_{\mathrm{bd}}$ and the leakage current at the operation voltage is marked as $I_{\mathrm{leak}}^{\mathrm{LGAD}}$. The leakage current of the PIN diode at the operational volatge of the LGAD is marked as $I_{\mathrm{leak}}^{\mathrm{PIN}}$. The gain in current, i.e. the leakage current of the LGAD over the leakage current of the PIN diode is shown in the magenta line. The current gain at the operation voltage of the LGAD, $G_{\mathrm{op}} = I_{\mathrm{leak}}^{\mathrm{LGAD}}/I_{\mathrm{leak}}^{\mathrm{PIN}}$, is shown in the dark violet line.}
    \label{fig:IV_extraction}
\end{figure}

PIN diodes are geometrically identical to LGADs but without a gain layer. They are used as calibration devices on test-structures to estimate the gain of the LGAD. An IV curve is performed on PIN diodes in a similar way to the LGADs, in $4\unit{V}$ steps in a bias range between $-3\unit{V}$ and $-230\unit{V}$. Due to the absence of the gain layer, no breakdown is observed within this voltage range. The leakage current, $I_{\mathrm{leak}}^{\mathrm{PIN}}$ is monitored (see \cref{fig:IV_extraction}), which is the current at the operation voltage $V_{\mathrm{op}}$ of the neighbouring LGAD on the same structure. By dividing the leakage current of the LGAD pad with the leakage current of the PIN diode, the current gain of the LGAD at its operation voltage ($G_{\mathrm{op}}$) is extracted.

\FloatBarrier

\subsubsection{LGAD CV Measurement}

\begin{figure}
    \centering
    \subfloat[]{
         \includegraphics[width=0.49\textwidth]{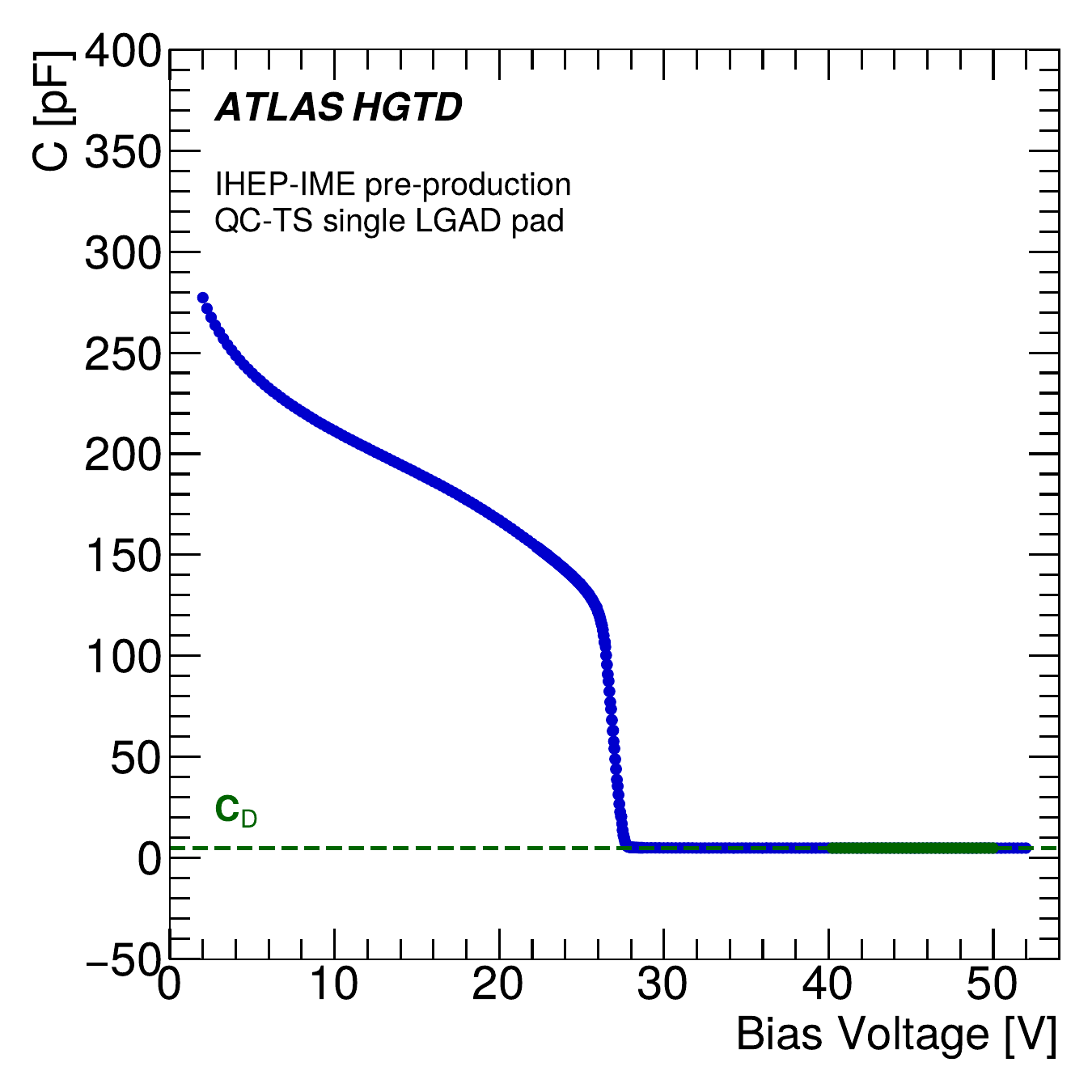}
         }
    \subfloat[]{
         \includegraphics[width=0.498\textwidth]{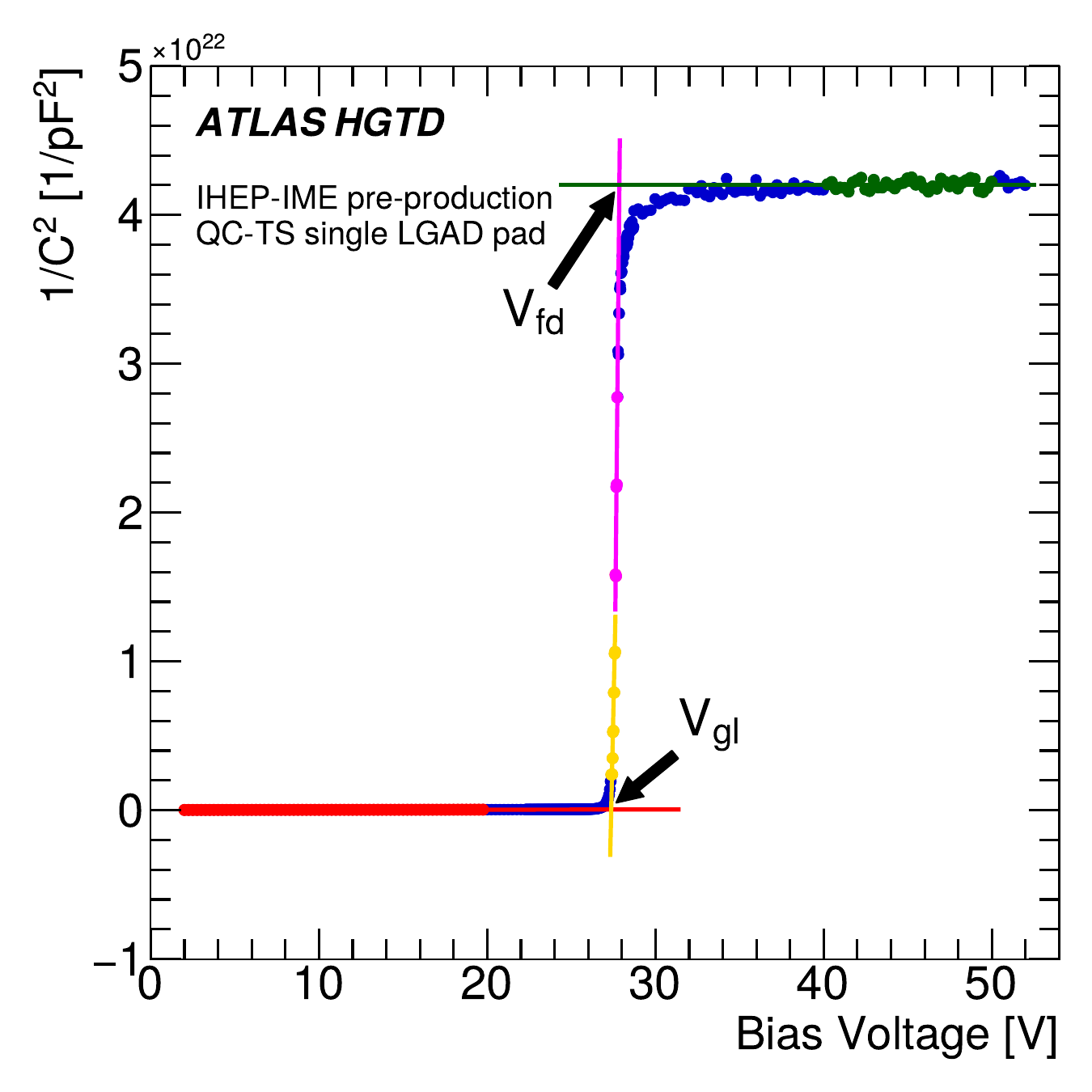}
        }
    \caption{(a) Example of a typical CV curve of a pre-production single LGAD pad for HGTD. The detector capacitance at full depletion, $C_{\mathrm{d}}$, is defined as the average capacitance of the measurements in the $[40\unit{V}, 50\unit{V}]$ interval. (b) The capacitance curve of the left side plotted as $1/C^2$, along with the four lines that are used for the extraction of the parameters. The coloured dots represent the actual measurement points considered for each fit. The gain-layer depletion voltage ($V_{\mathrm{gl}}$) is defined as the intersect between the red and golden lines and the full-depletion voltage ($V_{\mathrm{fd}}$) as the intersect between the magenta and green lines.}
    \label{fig:CV_extraction}
\end{figure}

Similar to the IV measurement, for the CV measurement a reverse bias is applied to the LGAD sensor, which ranges from $-2\unit{V}$ to $-52\unit{V}$. Measurements are performed in $0.25\unit{V}$ steps, while finer steps of $50\unit{mV}$ are applied in the region of the steep capacitance drop, for capacitances between $190\unit{pF}$ and $5\unit{pF}$. The settling time is $0.2\unit{s}$. Using the CV measurement, three parameters are deduced: the gain-layer depletion voltage, the full-depletion voltage and the geometrical capacitance at full depletion. A characteristic CV curve of an LGAD can be found in \cref{fig:CV_extraction}, left. From this curve, the detector capacitance at full depletion, $C_{\mathrm{D}}$, is extracted. It is defined as the mean value of all capacitance points within the $\left[ 40\unit{V}, 50\unit{V} \right]$ interval. The plain minimal value, $C_{\mathrm{min}}$, is not considered, so that the algorithm is resilient to potential outliers.

To extract the two depletion voltages, the $\frac{1}{C^2}$ curve is used (\cref{fig:CV_extraction}, right). The curve can be roughly divided into three regions; a high-capacitance region, while the gain layer is being depleted, then a very steep capacitance drop, between the gain-layer depletion and the full-depletion voltages, which is typically less than $1\unit{V}$ wide, and a low-capacitance region, when the detector is fully depleted. In the $\frac{1}{C^2}$ plot four linear fits are performed to extract these parameters. For the lower fit (red line in \cref{fig:CV_extraction}, right), points in the interval between $0\unit{V}$ and $20\unit{V}$ are considered. For the fit for the gain-layer depletion voltage extraction (golden line) points within the $\left[ 0.05, 0.40  \right]C_{\mathrm{max}}^{-2}$ interval are considered, where $C_{\mathrm{max}}^{-2} = 1/C_{\mathrm{D}}^2$. The $V_{\mathrm{gl}}$ is then the intersecting point of these two lines. The fit for the full-depletion voltage extraction (magenta line) is carried out for the points in the $\left[0.33, 0.66\right]C_{\mathrm{max}}^{-2}$ interval. The upper line (green) is a flat line with its y-axis value being $C_{\mathrm{max}}^{-2}$. Thus, the $V_{\mathrm{fd}}$ is the intersecting point of the turquoise and the green lines.

\FloatBarrier

\subsubsection{MOS Capacitor}
In the Metal-Oxide-Semiconductor (MOS) capacitor of the test-structures, a CV measurement is performed in the range between $-10\unit{V}$ and $40\unit{V}$ in $0.5\unit{V}$ steps. The settling time is $0.2\unit{s}$. The thickness of the silicon oxide layer of the wafers $t_{\mathrm{ox}}$ and the flat-band voltage of silicon $V_{\mathrm{fb}}$ are extracted from this measurement. The oxide thickness is extracted by measuring the capacitance in the accumulation region, i.e. the maximum measured capacitance $C_{\mathrm{max}}$:

\begin{equation}
    t_{\mathrm{ox}} = \frac{\varepsilon_0 \varepsilon_{\mathrm{ox}} A}{C_{\mathrm{max}}}
\end{equation}

\noindent where $A = 0.49\unit{mm^2}$ is the area of the capacitor, $\varepsilon_0$ the vacuum permittivity and $\varepsilon_{\mathrm{ox}}$ the relative permittivity of the $\mathrm{SiO_{2}}$ layer. For the flat-band voltage the following set of equations is used, as described in \cite{martino2003caracterizacao}:

\begin{align}
    d_{\mathrm{max}} &= A \varepsilon_0 \varepsilon_{\mathrm{Si}} \cdot \frac{C_{\mathrm{max}}-C_{\mathrm{min}}}{C_{\mathrm{max}}C_{\mathrm{min}}} \\
    N &= \frac{4\varepsilon_0 \varepsilon_{\mathrm{Si}}}{e d^2_{\mathrm{max}}}\frac{k_{\mathrm{B}} T}{e} \cdot \ln{\left(\frac{N}{n_i}\right)} \label{eq:recursive} \\
    C_{\mathrm{fb}} &= \frac{\varepsilon_0 \varepsilon_{\mathrm{ox}}}{t_{\mathrm{ox}} + \frac{\varepsilon_{\mathrm{ox}}}{\varepsilon_{\mathrm{Si}}}\sqrt{\frac{k_B T \varepsilon_0 \varepsilon_{\mathrm{Si}}}{e^2 N}}}
\end{align}

\noindent with $d_{\mathrm{max}}$ the maximum depletion depth in the MOS, $\varepsilon_{\mathrm{Si}}$ the relative permittivity of silicon, $e$ the elementary charge, $n_i = 1.01 \times 10^{10}\unit{cm^{-3}}$ the density of charges for intrinsic silicon at $300\unit{K}$, $k_{\mathrm{B}}$ the Boltzmann constant and $T$ the temperature. \Cref{eq:recursive} is a recursive equation with the initial density value being $N = 1 \times 10^{10}\unit{cm^{-3}}$. The flat-band voltage is then interpolated from the CV measurement as $V_{\mathrm{fb}} = V\left( C_{\mathrm{fb}} \right)$.

\subsubsection{Van-der-Pauw Resistors}
The sheet resistance of the $\mathrm{n^{+}}$ and the the p-stop implants and of the aluminium lines are measured via Van-der-Pauw (VDP) structures (see \cref{subsec::meas}). The resistance is determined as the voltage drop $V$ over the applied current $I$. However, the fundamental quantity is the bulk resistivity $\rho$, since it does not depend on the geometry of the resistor, but only the sheet resistance can be measured, which is given by the normalization $R_{\mathrm{SH}} = \frac{\pi}{\ln 2} \cdot \frac{V}{I}$.

\FloatBarrier

\subsubsection{Statistical Uncertainties}
For the extraction of the parameters, statistical uncertainties were quantitatively considered based on the resolution and the accuracy of the power supplies and the meters. The uncertainties are computed for each measured physical quantity via the methods described below. The actual numbers assumed for each uncertainty contribution are site depended and are presented in \ref{tab:errors}. A systematic check by continuously remeasuring the same LGAD device uncovered a \SI{0.1}{\volt} spread on the $V_{\mathrm{bd}}$ estimation and \SI{16}{\milli\volt} for the $V_{\mathrm{gl}}$, in agreement with the statistical uncertainties calculated for the 240 devices analysed in this work.

\paragraph{Voltage}
The uncertainty of the voltage set by the SMUs depends on the resolution and the noise reported at the manual. The statistical uncertainty is then $\sigma_V^2 = ( \sigma_V^{\mathrm{res}} / \sqrt{12} )^2 + (\sigma_V^{\mathrm{noise}})^2$. The accuracy quoted in the manuals is assumed to be a global offset of the SMU, thus it is not contributing in the per-measurement uncertainty but it is rather a global offset related to the SMU. This could explain minor differences between the measurement sites.

\paragraph{Current}
The uncertainty of the measured current is composed by the resolution and the noise quoted in the manuals of the picoammeters and by the RMS of the two measurements recorded by the meters at every point: $\sigma_I^2 = ( \sigma_I^{\mathrm{res}} / \sqrt{12} )^2 + (\sigma_I^{\mathrm{noise}})^2 + \mathrm{RMS}_I^2$. As for the set voltage uncertainty, the accuracy is perceived as a global offset related to the particular instrument.

\paragraph{Capacitance}
The uncertainty of the measured capacitance is computed by the measurement uncertainty computed based on the LCR meter manuals and of the noise, thus: $\sigma_C^2 = (\sigma_C^{\mathrm{LCR}})^2 + (\sigma_C^{\mathrm{noise}})^2$. Apart from the LCR meter itself, $\sigma_C^{\mathrm{LCR}}$ depends on many external factors, such as the length of the cables and the resistance and the capacitance of the DUT. The noise contribution is based on the average RMS of the two capacitance values that are recorded by the LCR meter for each point on the CV curves.

\begin{table}[!htbp]
    \newcolumntype{B}[1]{>{\raggedleft\arraybackslash}b{#1}}
    \begin{tabular}{|p{1.2cm}|B{2cm}|B{1.3cm}|B{2.58cm}||B{2cm}|B{1.3cm}|B{2.58cm}|} \hline
         & \multicolumn{3}{c||}{\textbf{Set Voltage}} & \multicolumn{3}{c|}{\textbf{Measured Current}} \\ \hline
         \multicolumn{1}{|c|}{\textbf{Site}} & \multicolumn{1}{c|}{\textbf{Resolution}} & \multicolumn{1}{c|}{\textbf{Noise}} & \multicolumn{1}{c||}{\textbf{Accuracy}} & \multicolumn{1}{c|}{\textbf{Resolution}} & \multicolumn{1}{c|}{\textbf{Noise}} & \multicolumn{1}{c|}{\textbf{Accuracy}} \\ \hline
         CERN & $50\unit{mV}$ & $20\unit{mV}$ & $0.02\% + 100\unit{mV}$ & $100\unit{pA}$ & $100\mathrm{pA}$ & $0.025\% + 1.5\unit{nA}$ \\ \hline
         USP & $50\unit{mV}$ & $20\unit{mV}$ & $0.02\% + 100\unit{mV}$ & $10\unit{pA}$ & $2\mathrm{nA}$ & $0.05\% + 500\unit{pA}$\\ \hline
    \end{tabular}
    
    \vspace{5pt}
    
    \begin{tabular}{|p{1.2cm}|B{1.63cm}|B{2.83cm}|B{2.67cm}|B{2.48cm}|B{1.32cm}|B{0.915cm}|} \hline
        & \multicolumn{6}{c|}{\textbf{Capacitance}} \\ \hline
        \multicolumn{1}{|c|}{\textbf{Site}} & \multicolumn{5}{c|}{\textbf{LCR Uncertainty}} & \multicolumn{1}{c|}{\textbf{Noise}} \\ \hline
        \multirow{2}{*}{CERN} & {\small $C > 200\unit{pF}$} & {\small $200\unit{pF} \geq C > 50\unit{pF}$} & {\small $50\unit{pF} \geq C > 8\unit{pF}$} & {\small $8\unit{pF} \geq C > 5\unit{pF}$} & \small{$C \geq 5\unit{pF}$} & \multirow{2}{*}{$0.5\%$} \\
        & $0.5\%$ & $1\%$ & $2\%$ & $3\%$ & $5\%$ & \\ \hline
        \multirow{2}{*}{USP} & {\small $C > 200\unit{pF}$} & {\small $200\unit{pF} \geq C > 70\unit{pF}$} & {\small $70\unit{pF} \geq C > 16\unit{pF}$} & {\small $16\unit{pF} \geq C > 5\unit{pF}$} & {\small $C \geq 5\unit{pF}$} & \multirow{2}{*}{$1\%$} \\
        & $1\%$ & $1.5\%$ & $2.5\%$ & $7\%$ & $9\%$ & \\ \hline
    \end{tabular}
    \vspace{5pt}
    \caption{A summary of the statistical uncertainties for voltage, current and capacitance for both PQC sites. The voltage is set by a Keithley 2470 SMU \cite{Keithley2470} in both sites. The SMU is operated in the $1000\unit{V}$ voltage range. The current is measured by a Keithley 6487 Picoammeter \cite{Keithley6487} at CERN and by a Keysight B2980B Electrometer \cite{KeysightB2980B} at USP. A variable range is used in both cases, however, all uncertainties are calculated based on the highest range that is reached, which is the $20\unit{\upmu A}$ one. For the capacitance measurement an Agilent 4263B LCR Meter \cite{Agilent4263B} is used at the CERN site and a R\&S LCX200 \cite{LCX200} is used at the USP site. The length of the cabling is assumed to be $2\unit{m}$ at CERN and $3.5\unit{m}$ at USP.}
    \label{tab:errors}
\end{table}
\FloatBarrier

%% file: sections/results.tex
\section{Results}
\label{sec:result}
In this section, the measurement results of the Process Quality Control for the HGTD pre-production sensors will be presented. The extracted parameters are presented in histograms for the IHEP and the USTC structures separately. For each histogram, CERN and USP measurements are shown separately. Mean values are presented as $\langle x \rangle \pm \mathrm{RMS}$, with $\langle x \rangle$ being the numerical mean of the sample, while the RMS is the root-mean-square of the distribution. Additionally, the \textit{relative RMS} is quoted as a percentage and is defined as $\mathrm{RMS}/\langle x \rangle$.

\subsection{LGAD and PIN Diode}
\label{sec:lgad}

\subsubsection{LGAD IV Results}
\label{sec:lgad_iv}
\begin{figure}[htbp]
    \centering
    \subfloat[]{
         \includegraphics[width=0.4\textwidth]{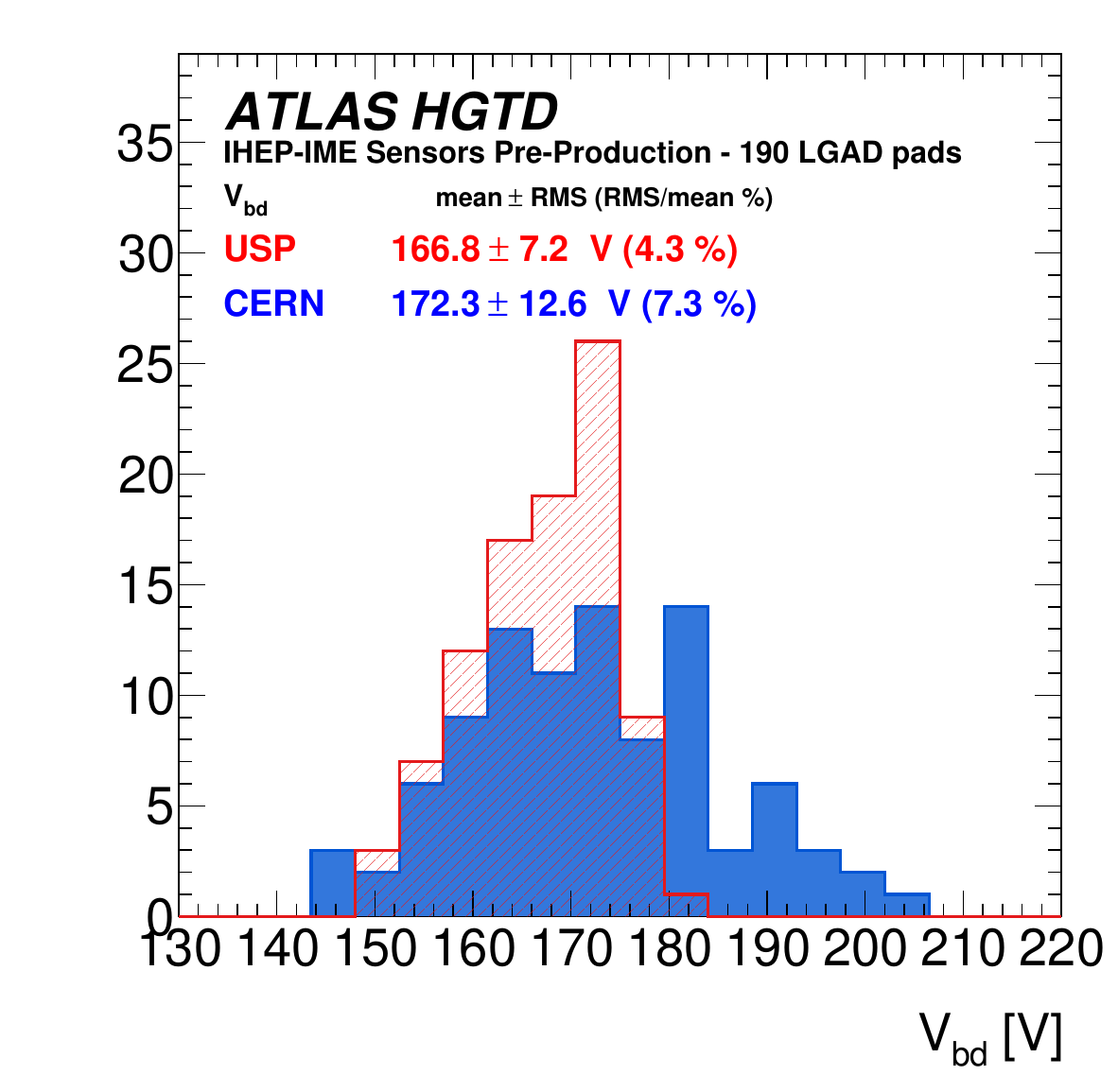}
         }
    \hspace{10pt}
    \subfloat[]{
         \includegraphics[width=0.4\textwidth]{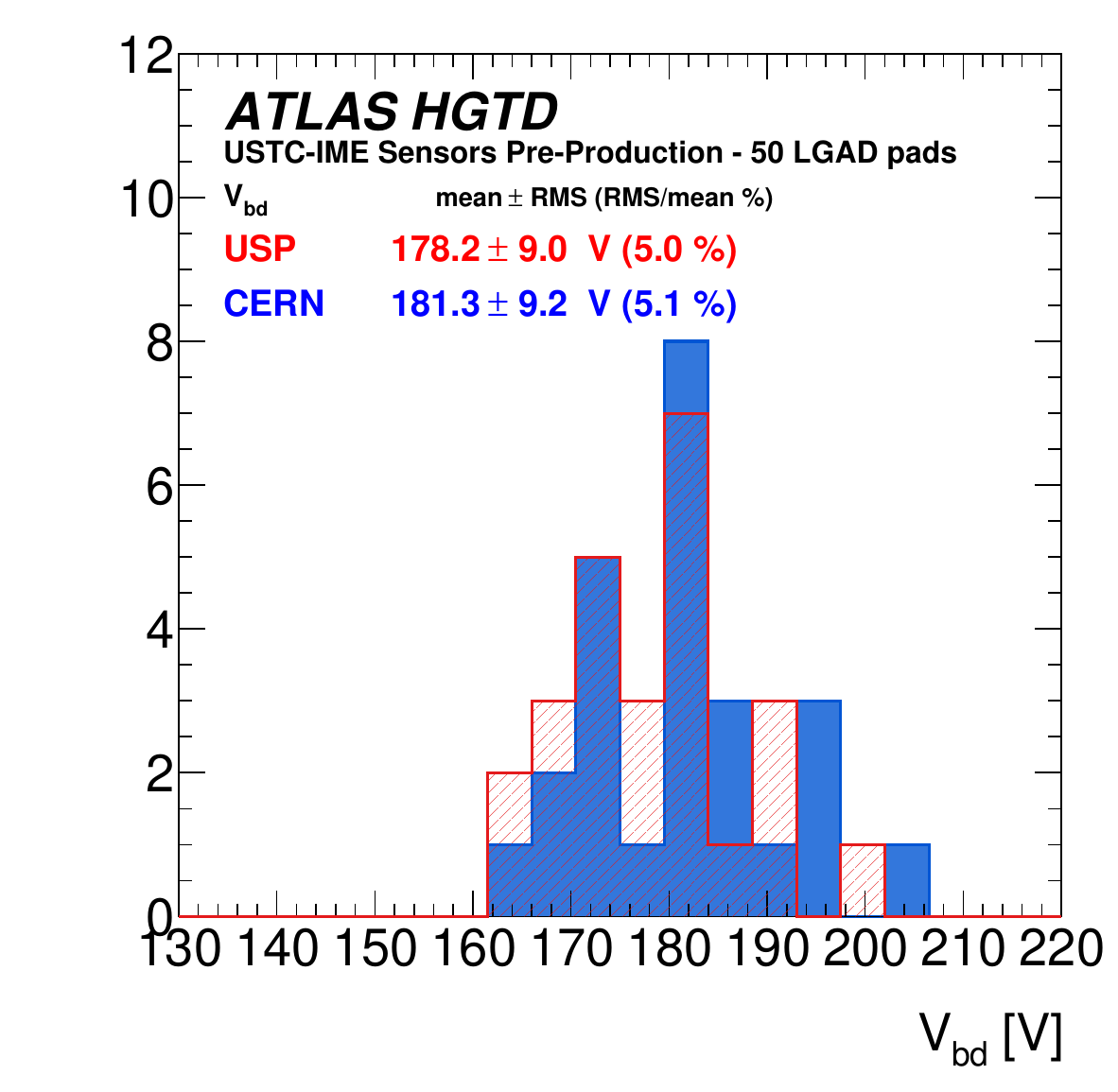}
        }
    \caption{Breakdown voltage distribution of IHEP-IME (a) and USTC-IME (b) test-structure LGADs.}
    \label{fig:LGAD_Vbd}
\end{figure}

\Cref{fig:LGAD_Vbd} shows the breakdown voltage distribution for the IHEP and the USTC test-structures. For the IHEP structures, an average breakdown voltage of $(172.3 \pm 12.6)\unit{V}$ for CERN measurements and $(166.8 \pm 7.2)\unit{V}$ for USP measurements is observed. This corresponds to a relative RMS of $7.3\%$ and $4.3\%$ respectively. For USTC structures, an average $V_{\mathrm{bd}}$ of $(181.3 \pm 9.2)\unit{V}$ ($5.1\%$) and $(178.2 \pm 9.0)\unit{V}$ ($5.0\%$) is measured at CERN and USP respectively. These results show good agreement between the two measurement sites. A narrow distribution of breakdown voltages, with a relative RMS below $8\%$ (as required in the specifications), is observed for both vendors, showing good uniformity of the produced wafers.

\begin{figure}[htbp]
    \centering
    \subfloat[]{
         \includegraphics[width=0.4\textwidth]{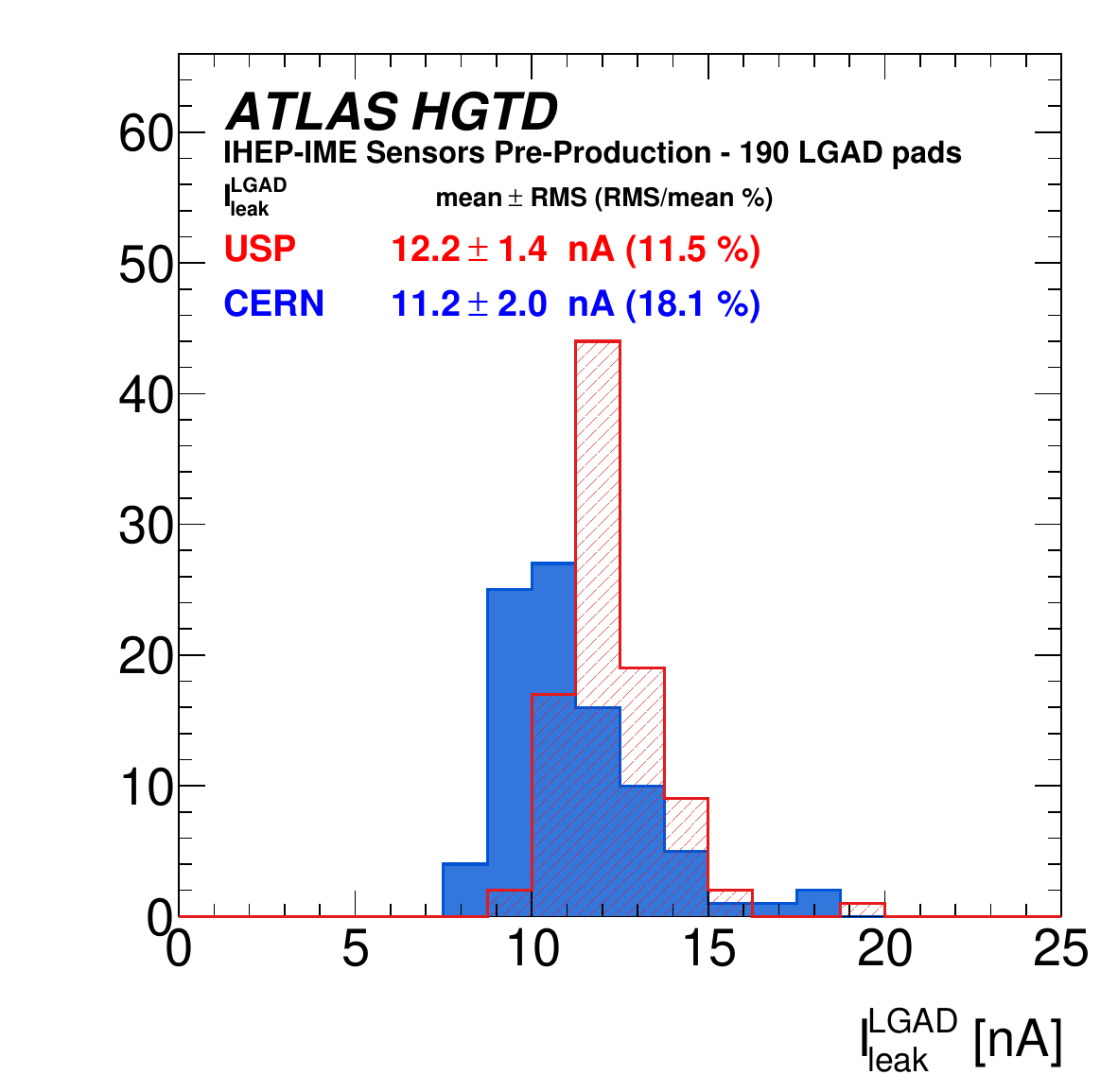}
         }
    \hspace{10pt}
    \subfloat[]{
         \includegraphics[width=0.4\textwidth]{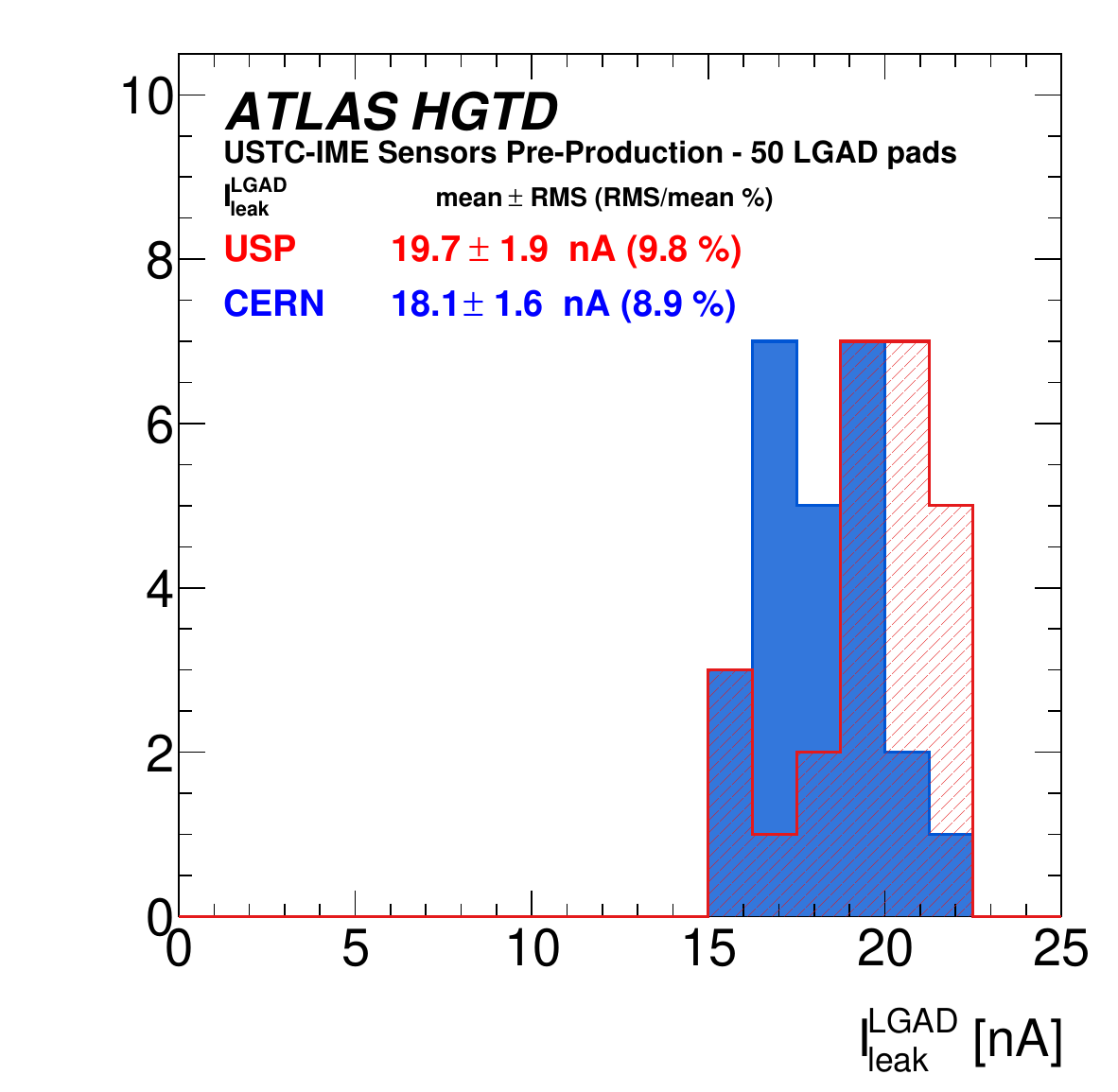}
        }
    \caption{Leakage current at operation voltage of IHEP-IME (a) and USTC-IME (b) test-structure LGADs.}
    \label{fig:LGAD_I_leak}
\end{figure}

In addition to the breakdown, the leakage current at the operation voltage ($80 \% \cdot V_{\mathrm{bd}}$) is recorded. \Cref{fig:LGAD_I_leak} shows the leakage current distribution for IHEP-IME and USTC-IME structures. USTC-IME structures show approximately the double leakage current than the IHEP-IME ones. The current distribution for the IHEP structures has several outliers, as for some structures the leakage current shown in the IV curve is significantly higher. This, however, matches measurements done at main sensors, where a similar effect is observed \cite{SQC}. 

\subsubsection{PIN IV Results and Current Gain}
\begin{figure}[h]
    \centering
    \subfloat[]{
         \includegraphics[width=0.4\textwidth]{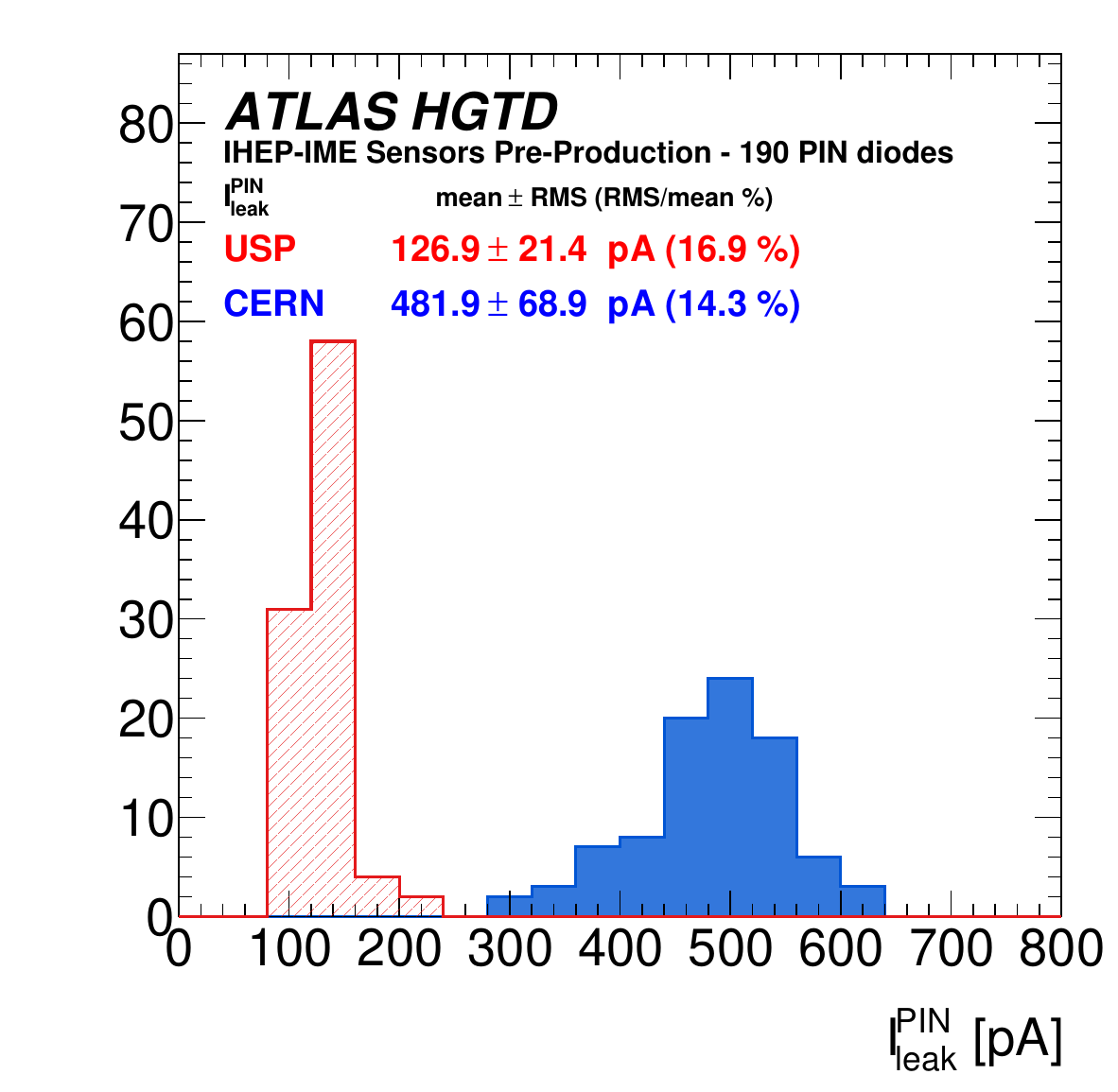}
         }
    \hspace{10pt}
    \subfloat[]{
         \includegraphics[width=0.4\textwidth]{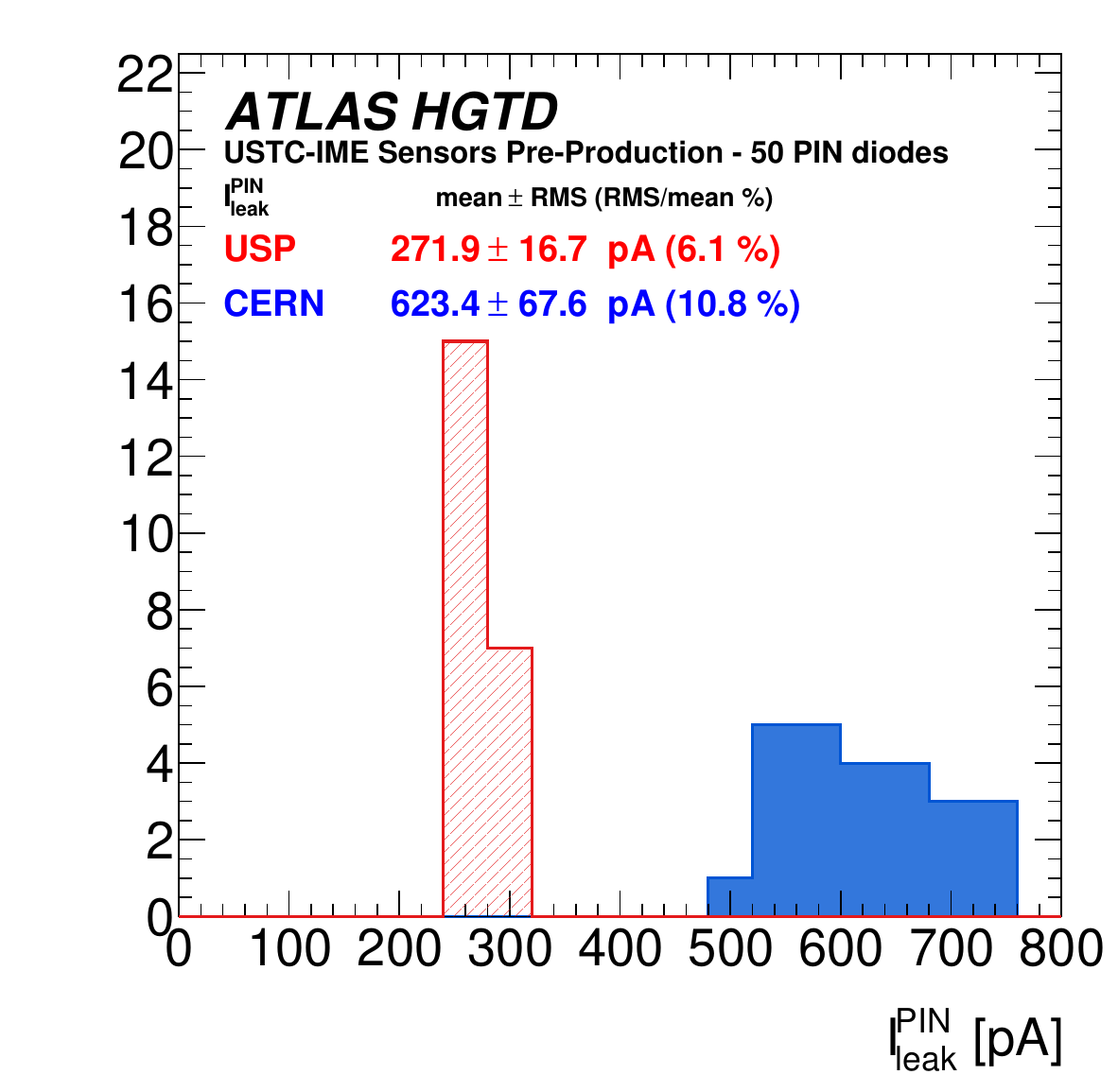}
        }
    \caption{Leakage current at operation voltage of IHEP-IME (a) and USTC-IME (b) test-structure PIN diodes}
    \label{fig:PIN_I_leak}
\end{figure}

The leakage current of the PIN diodes at the operation voltage of the corresponding LGAD of the same test-structure is shown in \cref{fig:PIN_I_leak}. As expected, the current of the PIN diodes is much lower than the one of the corresponding LGADs. There is some deviation between the testing sites, which is due to the different picoammeters used for current measurement and to minor differences in the cabling. As the current is in the pA range, even slight deviations, e.g. different intrinsic impedances of the measurement instruments, can have a large impact on the measured current. In addition, the triaxial cable used at USP for the current return line, instead of the coaxial used at CERN, results in a more precise estimation of the leakage current, as shown in \cref{fig:PIN_I_leak}.

Based on the more precise leakage current measurements in the USP site, the current gain in LGADs at the $V_{\mathrm{op}}$ is about 90 for IHEP structures and 70 for USTC structures. The current gain is obtained by dividing the leakage current of the LGAD by the leakage current of the PIN diode.

\FloatBarrier

\subsubsection{LGAD CV Results}

\begin{figure}[htbp]
    \centering
    \subfloat[]{
         \includegraphics[width=0.4\textwidth]{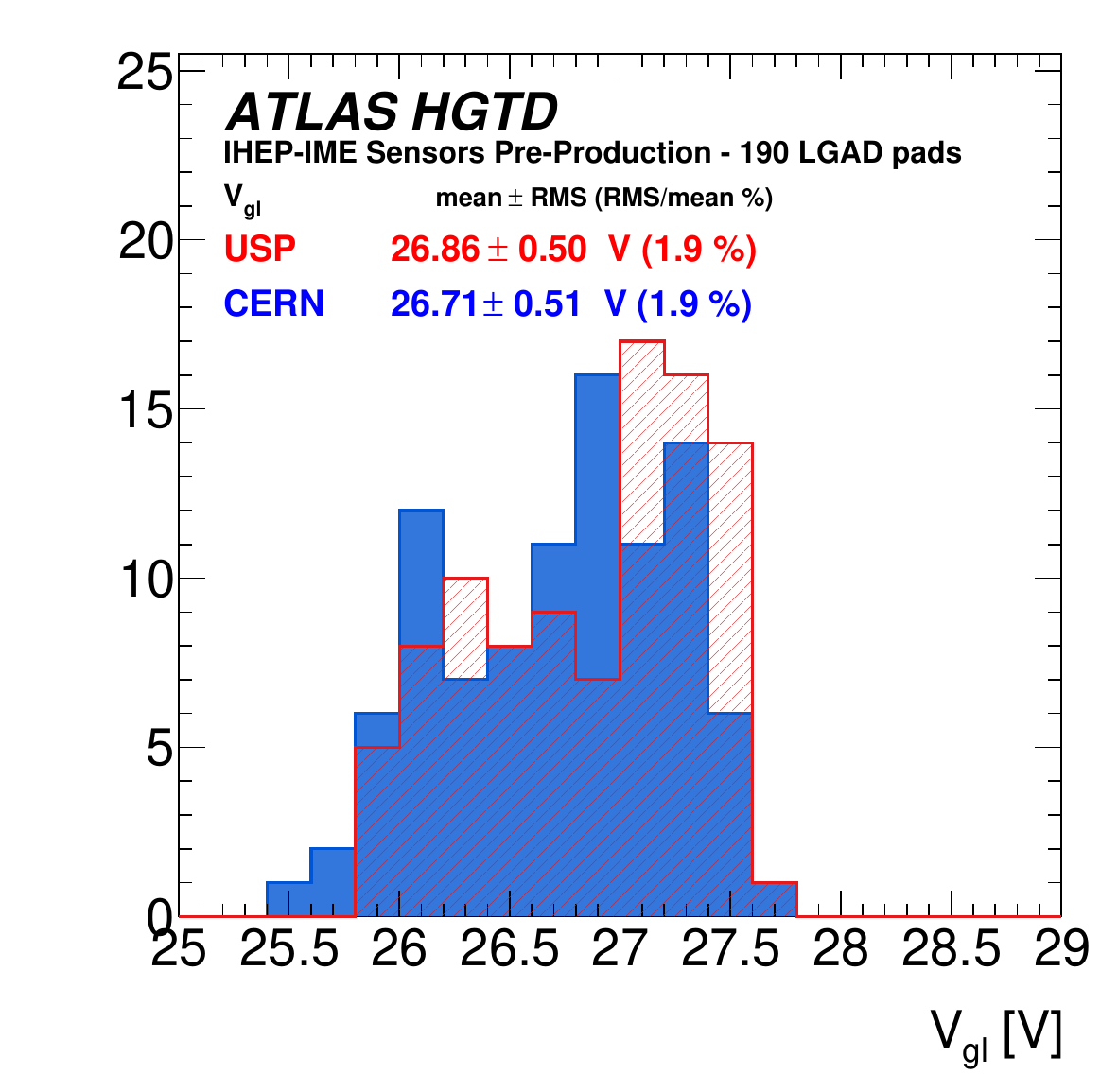}
         }
    \hspace{10pt}
    \subfloat[]{
         \includegraphics[width=0.4\textwidth]{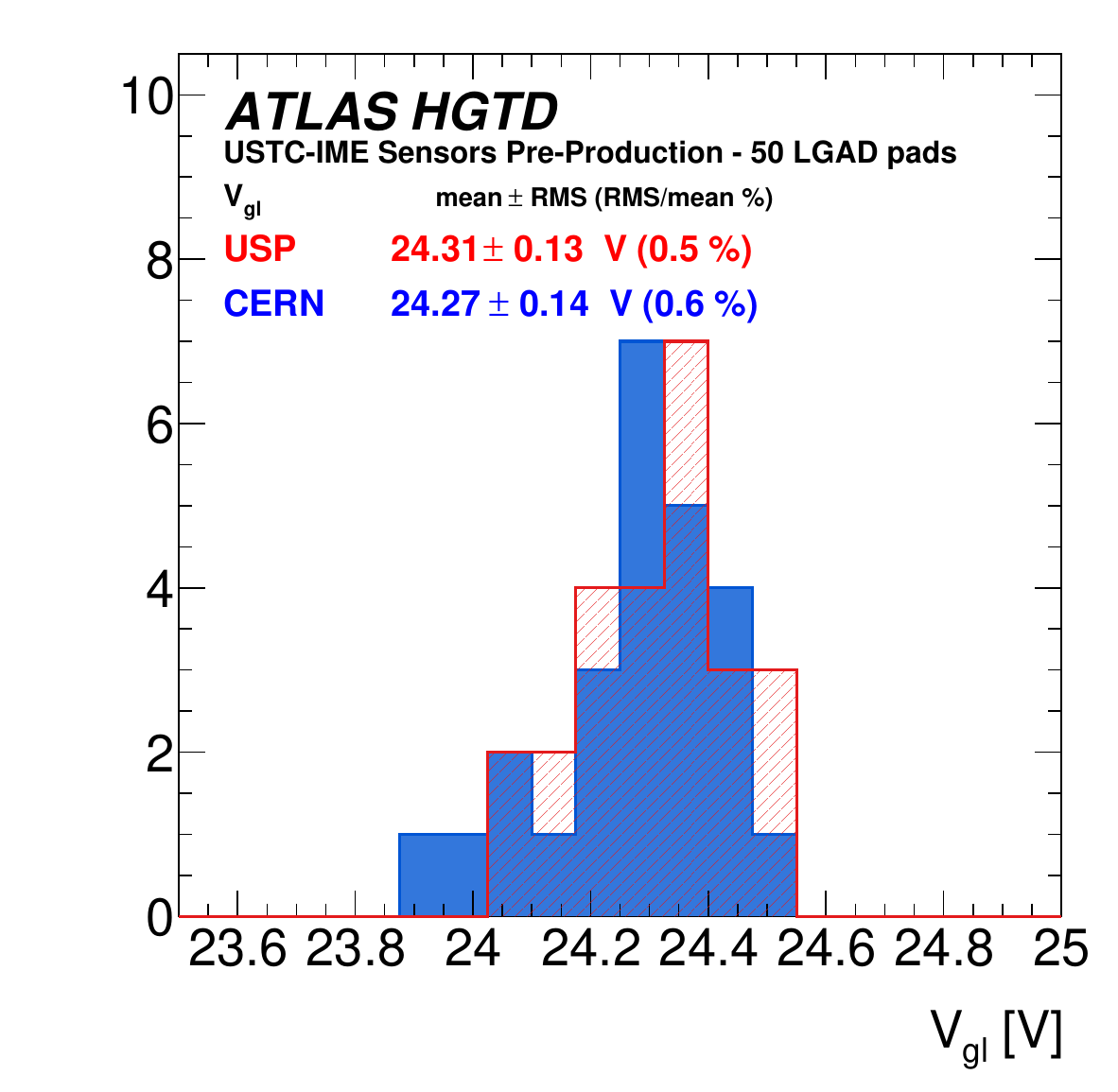}
        }
    \caption{Gain-layer depletion voltage distribution of IHEP-IME (a) and USTC-IME (b) test-structure LGADs.}
    \label{fig:LGAD_Vgl}
\end{figure}

\Cref{fig:LGAD_Vgl} shows the extracted gain-layer depletion voltage distribution for the two vendors. For IHEP structures the mean value for the $V_{\mathrm{gl}}$ is $(26.76 \pm 0.52)\unit{V}$ and $(26.82 \pm 0.56)\unit{V}$, while the relative RMS is $2.0\%$ and $2.1\%$ for CERN and USP respectively. For USTC structures the mean value is $(24.34 \pm 0.14)\unit{V}$ ($0.6\%$) for CERN and $(24.38 \pm 0.13)\unit{V}$ ($0.5\%$) for USP measurements. The $V_{\mathrm{gl}}$ is higher for IHEP than for USTC structures. There is an excellent agreement between the two sites, while the $V_{\mathrm{gl}}$ shows a narrow distribution for both vendors, as expected from the lower $V_{\mathrm{bd}}$.

\begin{figure}[htbp]
    \centering
    \subfloat[]{
         \includegraphics[width=0.4\textwidth]{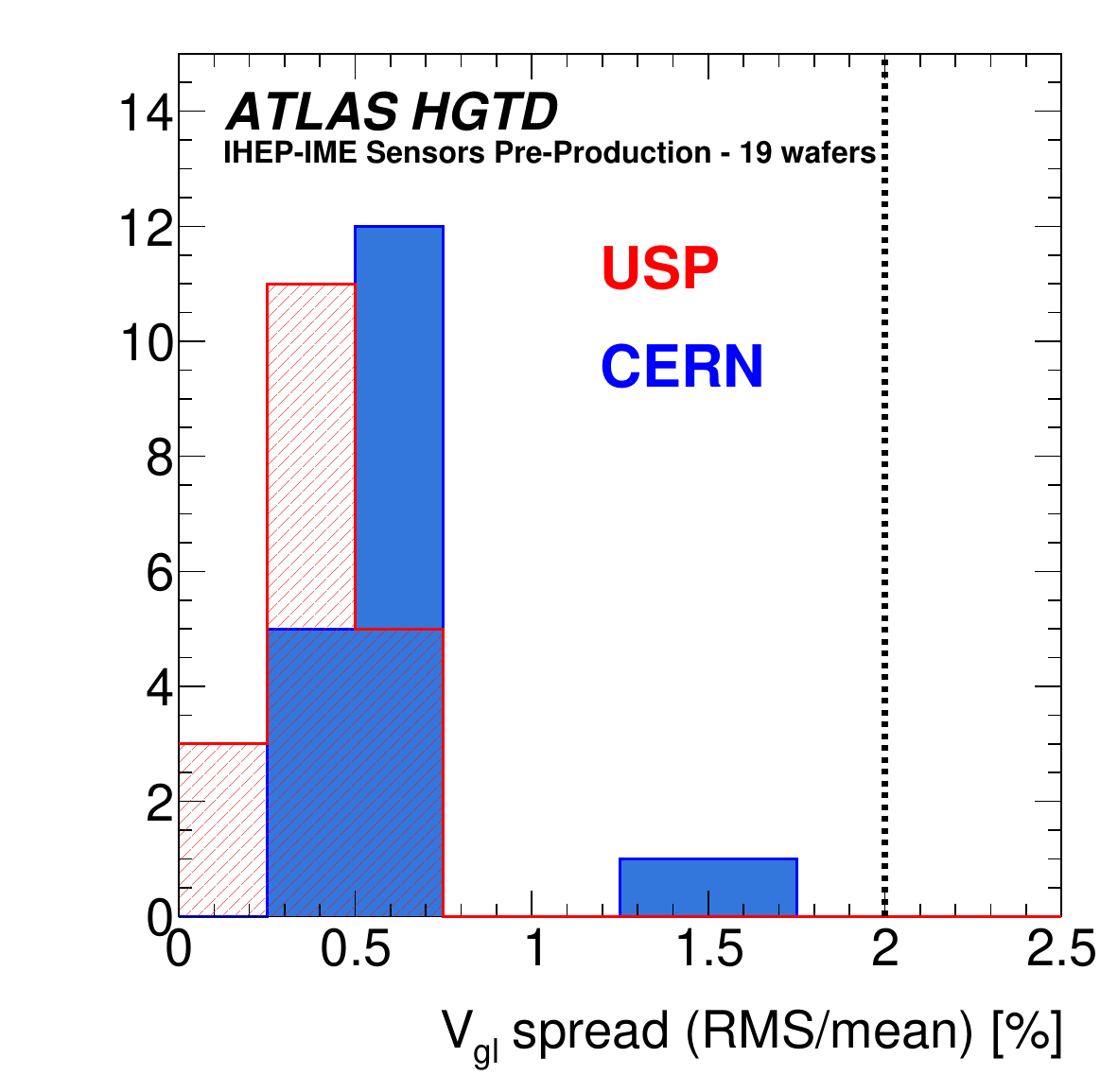}
         }
    \hspace{10pt}
    \subfloat[]{
         \includegraphics[width=0.4\textwidth]{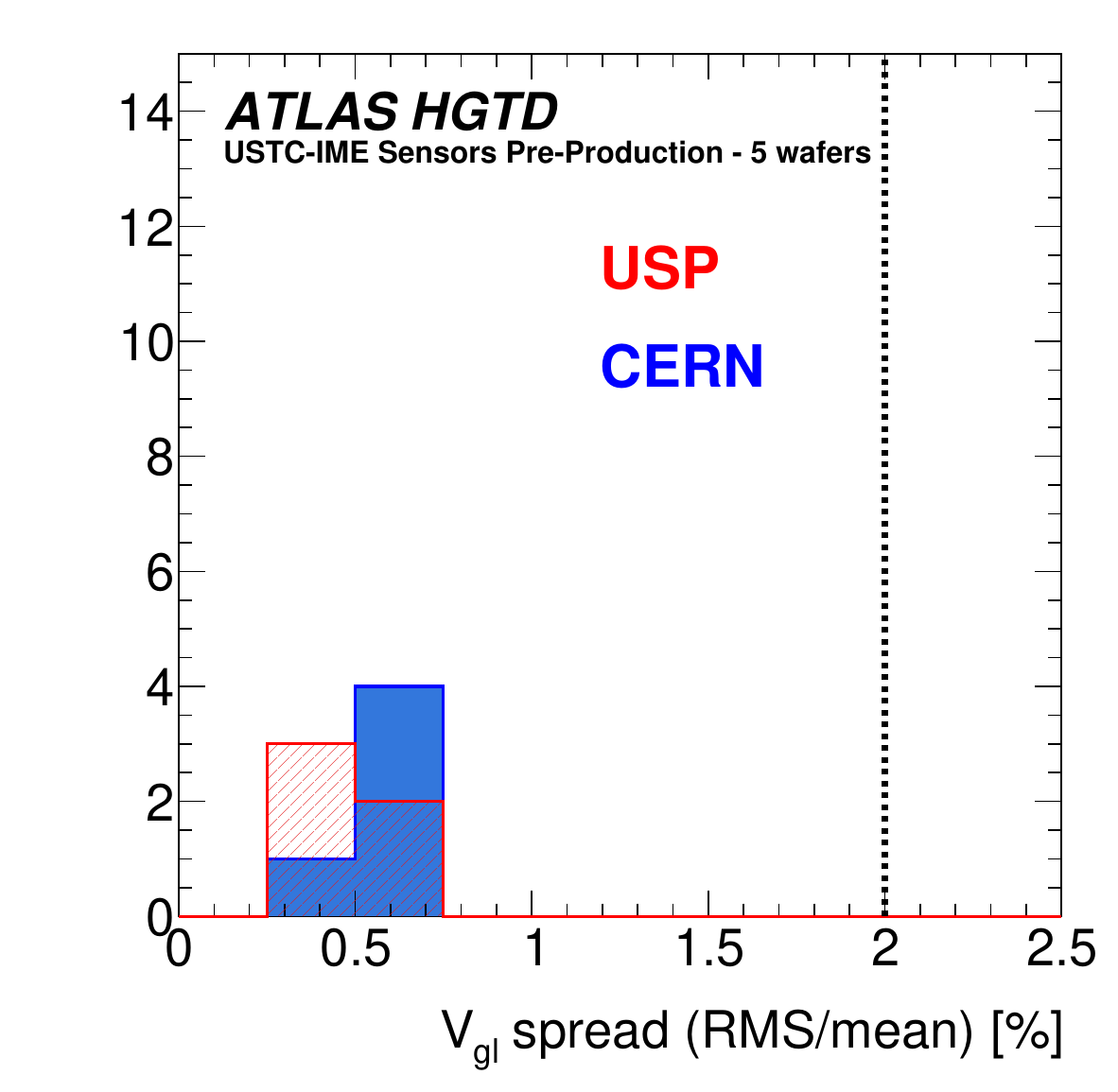}
        }
    \caption{Per-wafer gain-layer depletion voltage spread distribution of IHEP-IME (a) and USTC-IME (b) test-structure LGADs. Note that the $V_{\mathrm{gl}}$ spread is strictly less than 2\% for all wafers.}
    \label{fig:LGAD_Vgl_spread}
\end{figure}

A criterion for wafer acceptance is based on the $V_{\mathrm{gl}}$ measurement: the relative RMS of the gain-layer depletion voltage per wafer must be below $2\%$ for the wafer to be accepted. This is the only hard acceptance criterion applied to the PQC of the HGTD sensor. \Cref{fig:LGAD_Vgl_spread} shows the relative RMS of the $V_{\mathrm{gl}}$ per wafer. For every produced wafer from both vendors, the relative RMS is below $2\%$. Therefore, all tested HGTD pre-production wafers pass the PQC criteria.

\begin{figure}[htbp]
    \centering
    \subfloat[]{
         \includegraphics[width=0.4\textwidth]{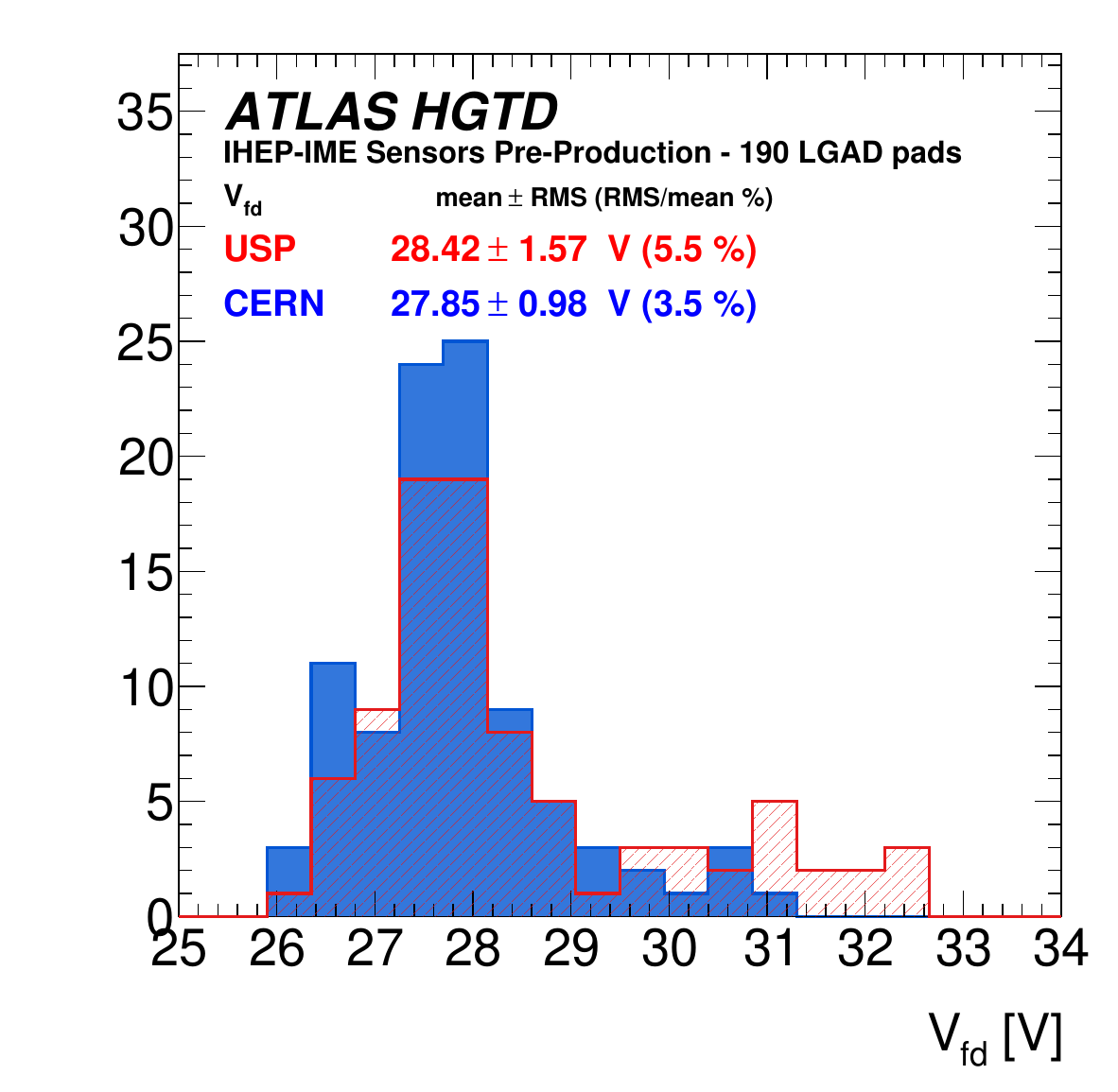}
         }
    \hspace{10pt}
    \subfloat[]{
         \includegraphics[width=0.4\textwidth]{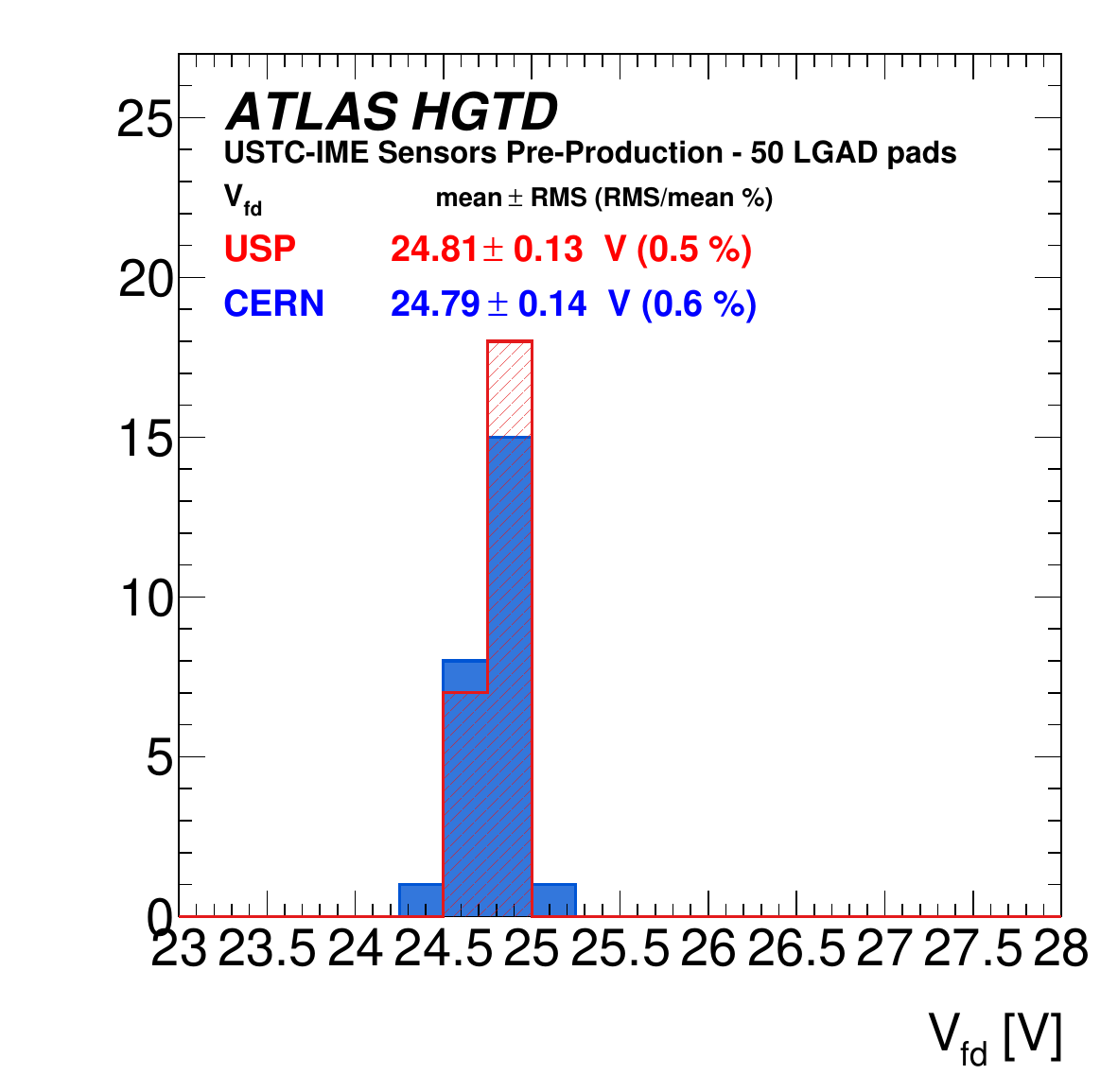}
        }
    \caption{Full-depletion voltage distribution of IHEP-IME (a) and USTC-IME (b) test-structure LGADs.}
    \label{fig:LGAD_Vfd}
\end{figure}

Apart from the $V_{\mathrm{gl}}$, also the full-depletion voltage is extracted from the CV measurement, with the results shown in \cref{fig:LGAD_Vfd}. For IHEP structures, the mean value for the full-depletion voltage is $(27.04 \pm 0.52)\unit{V}$ ($1.9\%$) and $(27.28 \pm 0.57)\unit{V}$ ($2.1\%$) for CERN and USP respectively. For USTC structures the mean value is $(24.52 \pm 0.14)\unit{V}$ ($0.6\%$) for CERN and $(24.54 \pm 0.12)\unit{V}$ ($0.5\%$) for USP measurements. As for the $V_{\mathrm{gl}}$, the $V_{\mathrm{fd}}$ is slightly higher for the IHEP-IME structures, while, again, there is an excellent agreement between the two testing sites.

\begin{figure}[htbp]
    \centering
    \subfloat[]{
         \includegraphics[width=0.4\textwidth]{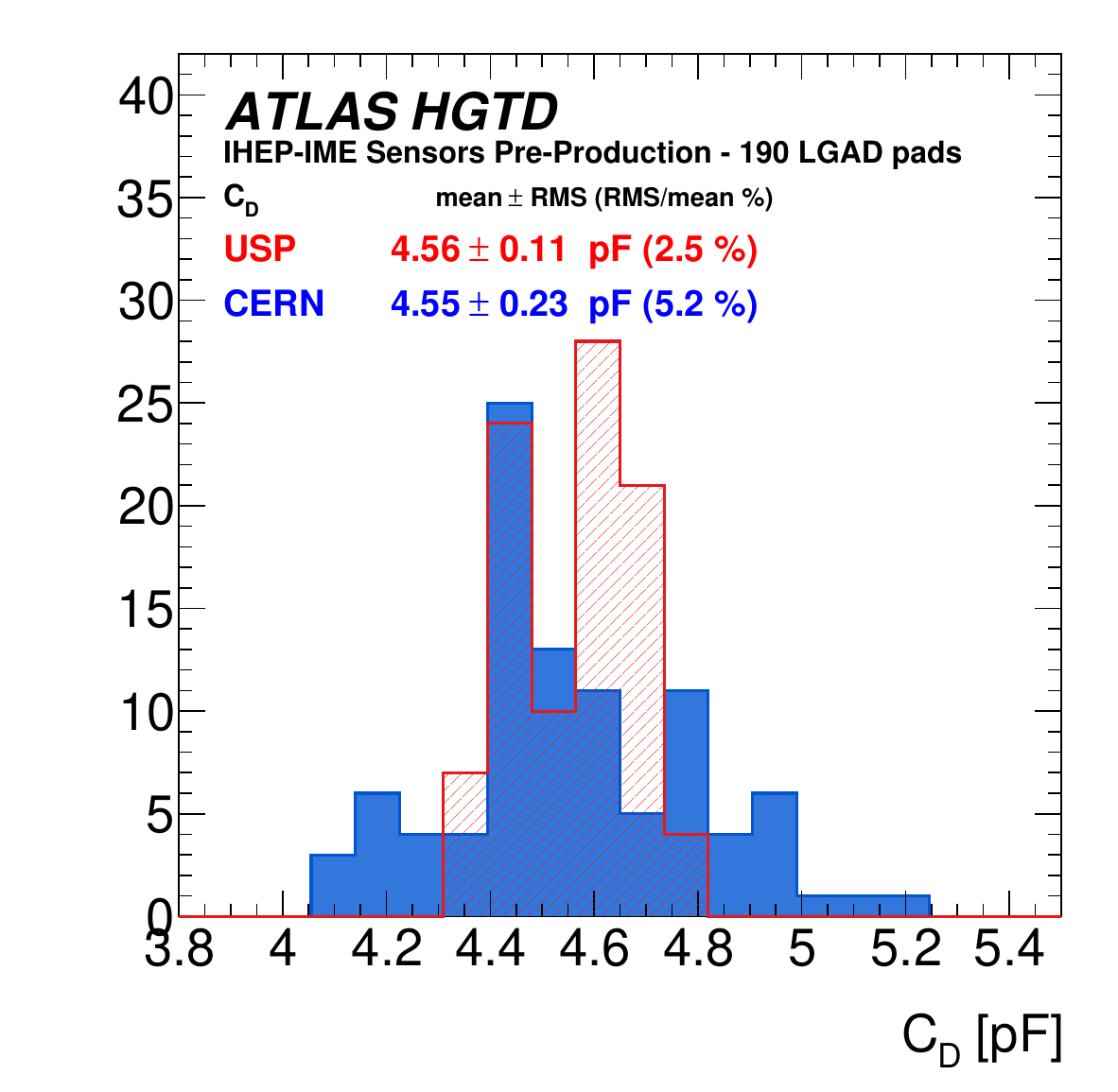}
         }
    \hspace{10pt}
    \subfloat[]{
         \includegraphics[width=0.4\textwidth]{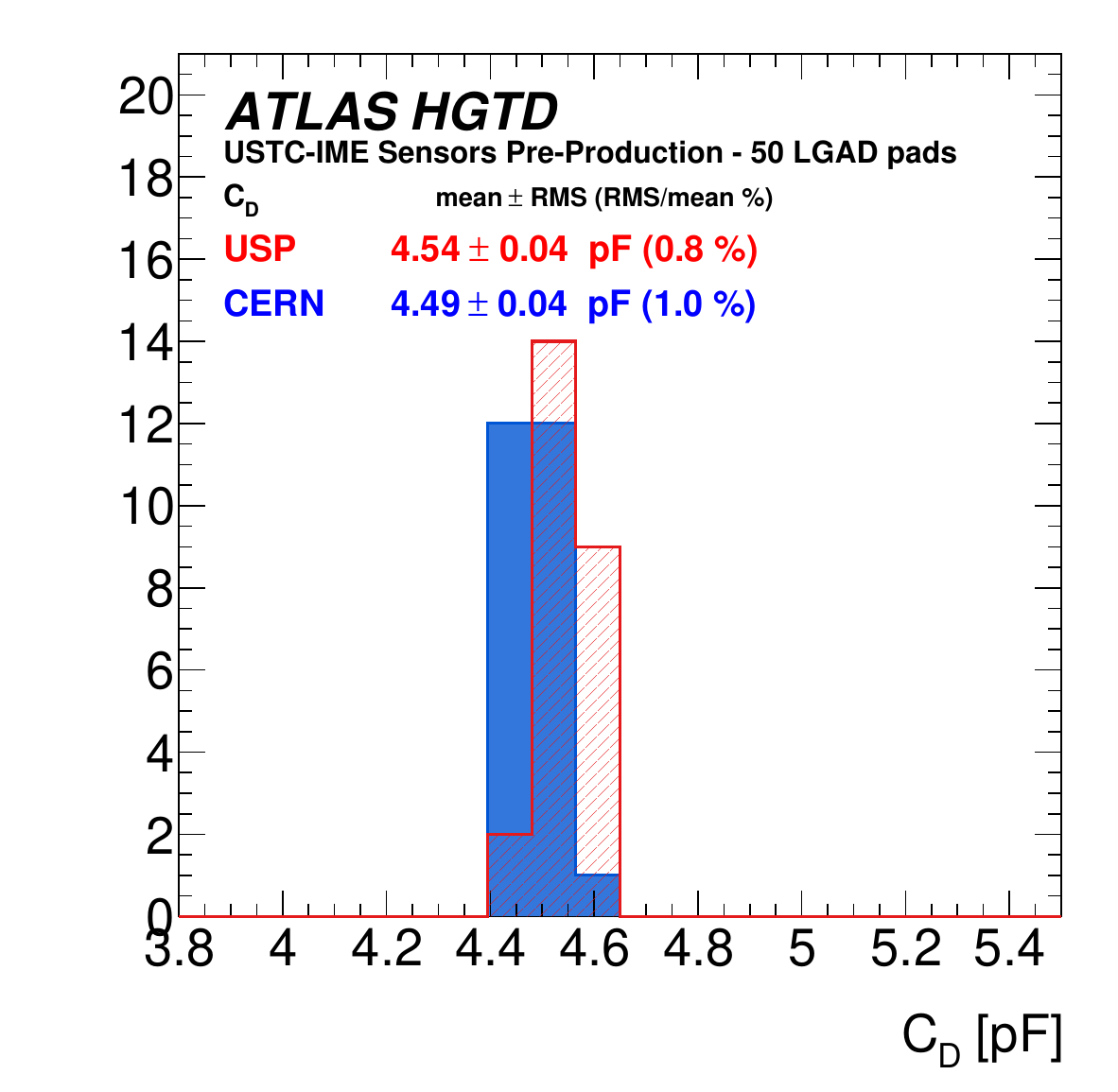}
        }
    \caption{Detector capacitance at full depletion of IHEP-IME (a) and USTC-IME (b) test-structure LGADs.}
    \label{fig:LGAD_Cd}
\end{figure}

The final extracted parameter of the CV measurement of the LGAD is the capacitance at full depletion ($C_{\mathrm{D}}$). \Cref{fig:LGAD_Cd} shows the $C_{\mathrm{D}}$ distribution for both vendors. For IHEP the mean $C_{\mathrm{D}}$ was measured to be $(4.55 \pm 0.23)\unit{pF}$ ($5.1\%$) for CERN and $(4.56 \pm 0.11)\unit{pF}$ ($2.5\%$) for USP, while for USTC it is $(4.49 \pm 0.04)\unit{pF}$ ($1.0\%$) and $(4.54 \pm 0.03)\unit{pF}$ ($0.8\%$) for CERN and USP respectively. There is good agreement between the sites and between the vendors. This measurement is particularly challenging, since the parasitic capacitance of the setup is two orders of magnitude larger than the expected capacitance of the diode, nevertheless we observe narrow distributions (approx. 5\% or below) in the resulting distribution.

\FloatBarrier

\subsubsection{Correlation between \texorpdfstring{$V_{\mathrm{bd}}$}{Vbd} and \texorpdfstring{$V_{\mathrm{gl}}$}{Vgl}}
Another important aspect to be studied is the correlation between the breakdown and the gain-layer depletion voltage of the LGAD. The $V_{\mathrm{bd}}$ decreases linearly with increasing $V_{\mathrm{gl}}$.The difference in the electric field in the gain layer for different $-\Delta V_{\mathrm{gl}}/ \Delta d_{\mathrm{gl}}$ has to be compensated by application of the higher bias voltage which increases the field also in the gain layer by $\Delta V_{\mathrm{bias}}/ \Delta x$, thus it holds:

\begin{equation}
    d_{\mathrm{gl}} \approx -d_{\mathrm{act}} \cdot \frac{\mathrm{d} V_{\mathrm{gl}}}{\mathrm{d} V_{\mathrm{bd}}}
    \label{eq:gl_thickness}
\end{equation}

\noindent with $d_{\mathrm{act}}$ the active thickness of the detector ($50 \; \mathrm{\upmu m}$) and $\frac{\mathrm{d} V_{\mathrm{gl}}}{\mathrm{d} V_{\mathrm{bd}}}$ the inverse of the slope of the linear fit.

\begin{figure}[htbp]
    \centering
    \subfloat[]{
         \includegraphics[width=0.4\textwidth]{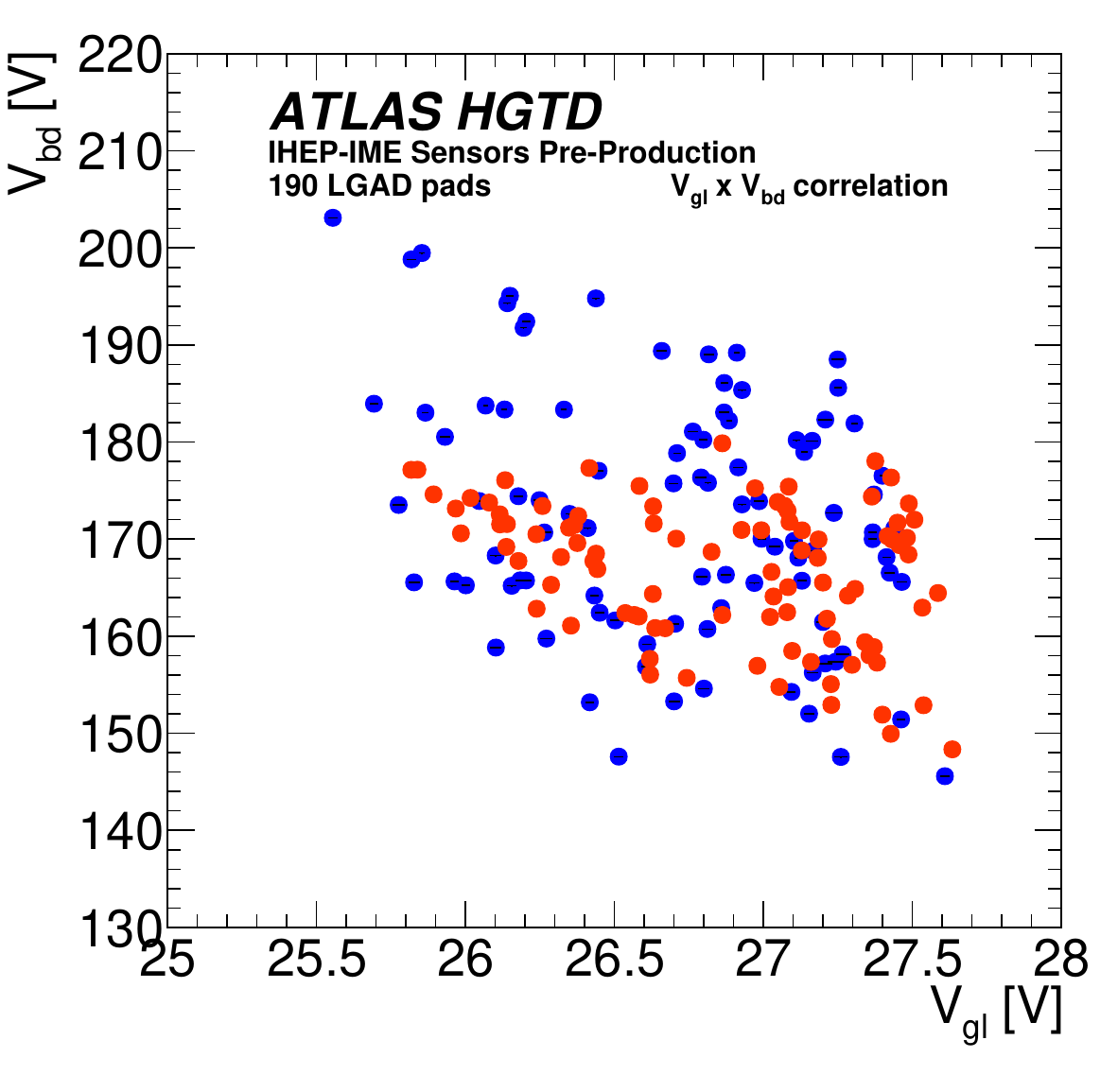}
         }
    \hspace{2pt}
    \subfloat[]{
         \includegraphics[width=0.4\textwidth]{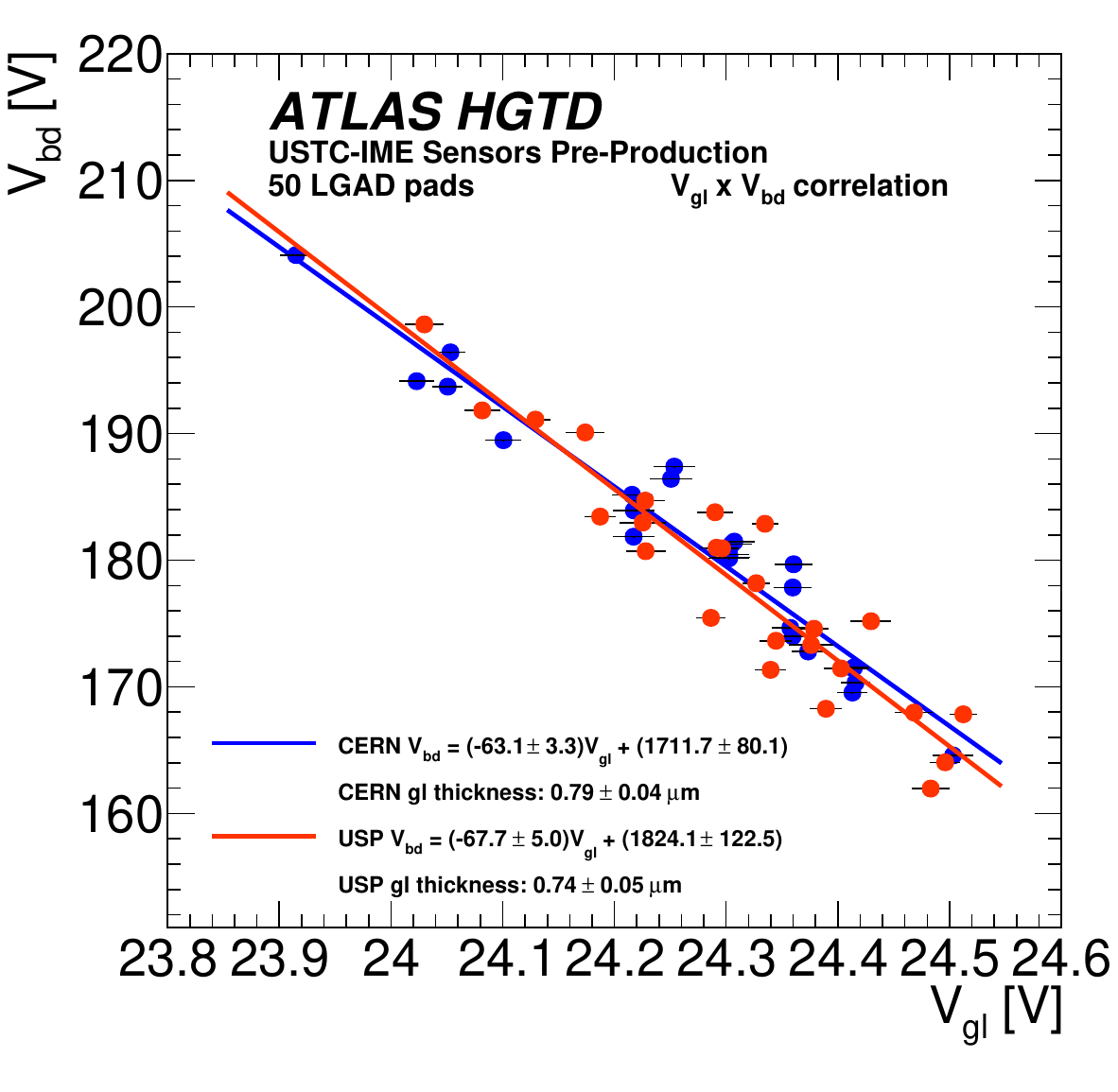}
        }
    \caption{Correlation between $V_{\mathrm{gl}}$ and $V_{\mathrm{bd}}$ for IHEP-IME (a) and USTC-IME (b) test-structure LGADs.}
    \label{fig:correlation}
\end{figure}

The correlation plots for both vendors are shown in \cref{fig:correlation}. The USTC-IME structures show a negative linear dependence between $V_{\mathrm{gl}}$ and $V_{\mathrm{bd}}$, with a correlation coefficient of $\rho = -0.89$. On the other hand, IHEP-IME structures show a weaker correlation.

For USTC-IME sensors, the thickness of the gain layer is estimated to be $(0.79 \pm 0.04)\unit{\upmu m}$ based on the CERN measurements and $(0.74 \pm 0.05 )\unit{\upmu m}$ based on the USP measurements, which agrees with the shallow gain layer design \cite{LGADs_USTC-IME}. The errors quoted for the thickness of the gain layer are based only on the error on the linear fit; the errors of the original fits of the $V_{\mathrm{gl}}$ extraction as well as the systematic error of the extraction method are not taken into account, since \cref{eq:gl_thickness} only provides an estimate of $d_{\mathrm{gl}}$ and it is not a precise extraction method. Given the weak correlation for IHEP-IME wafers, the depth of the gain layer cannot be accurately estimated.

\FloatBarrier

\subsubsection{Correlation with the structure position on the wafer}
\begin{figure}[htbp]
    \centering
    \subfloat[]{
         \includegraphics[width=0.4\textwidth]{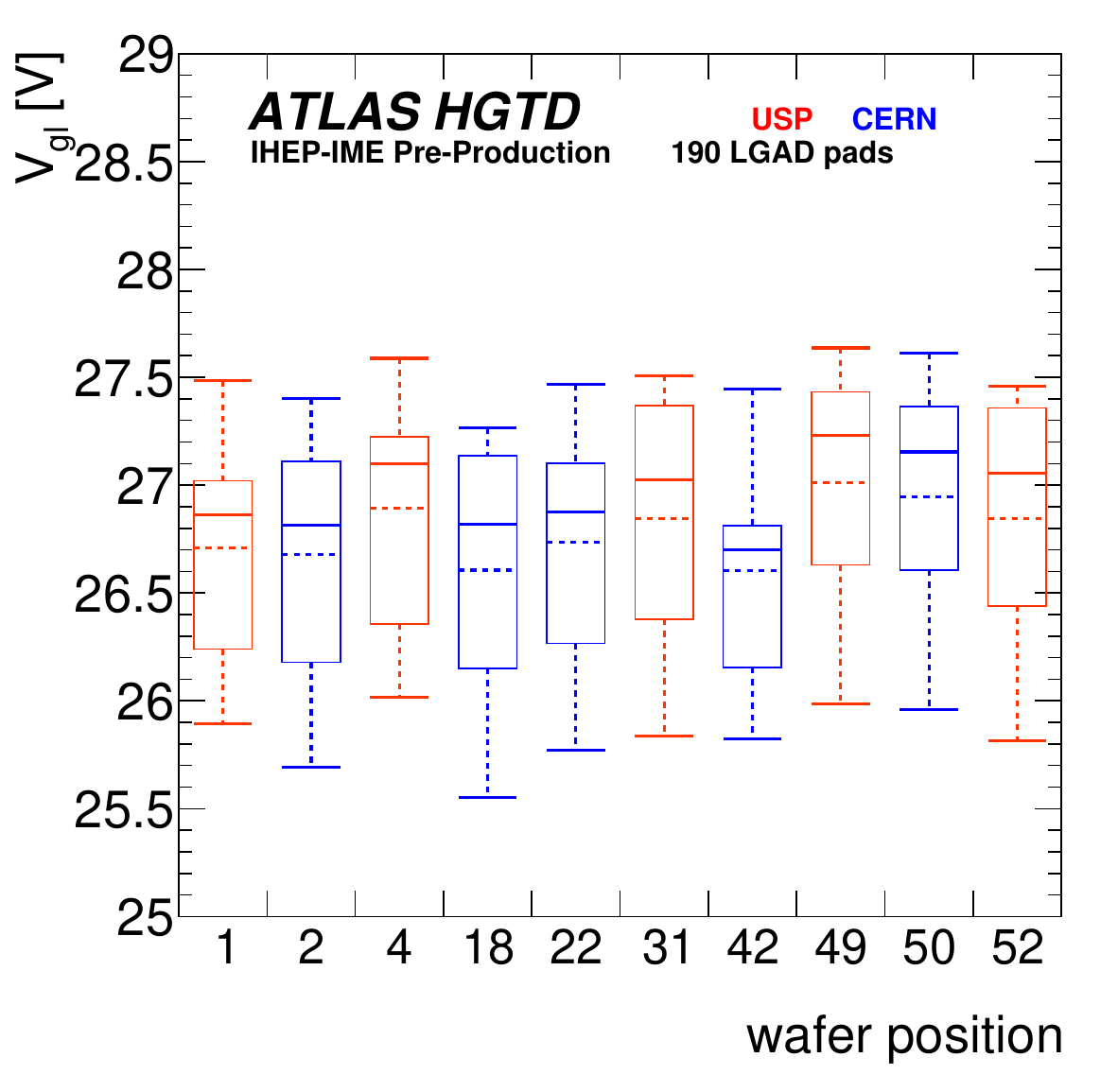}
         } \hspace{10pt}
    \subfloat[]{
         \includegraphics[width=0.4\textwidth]{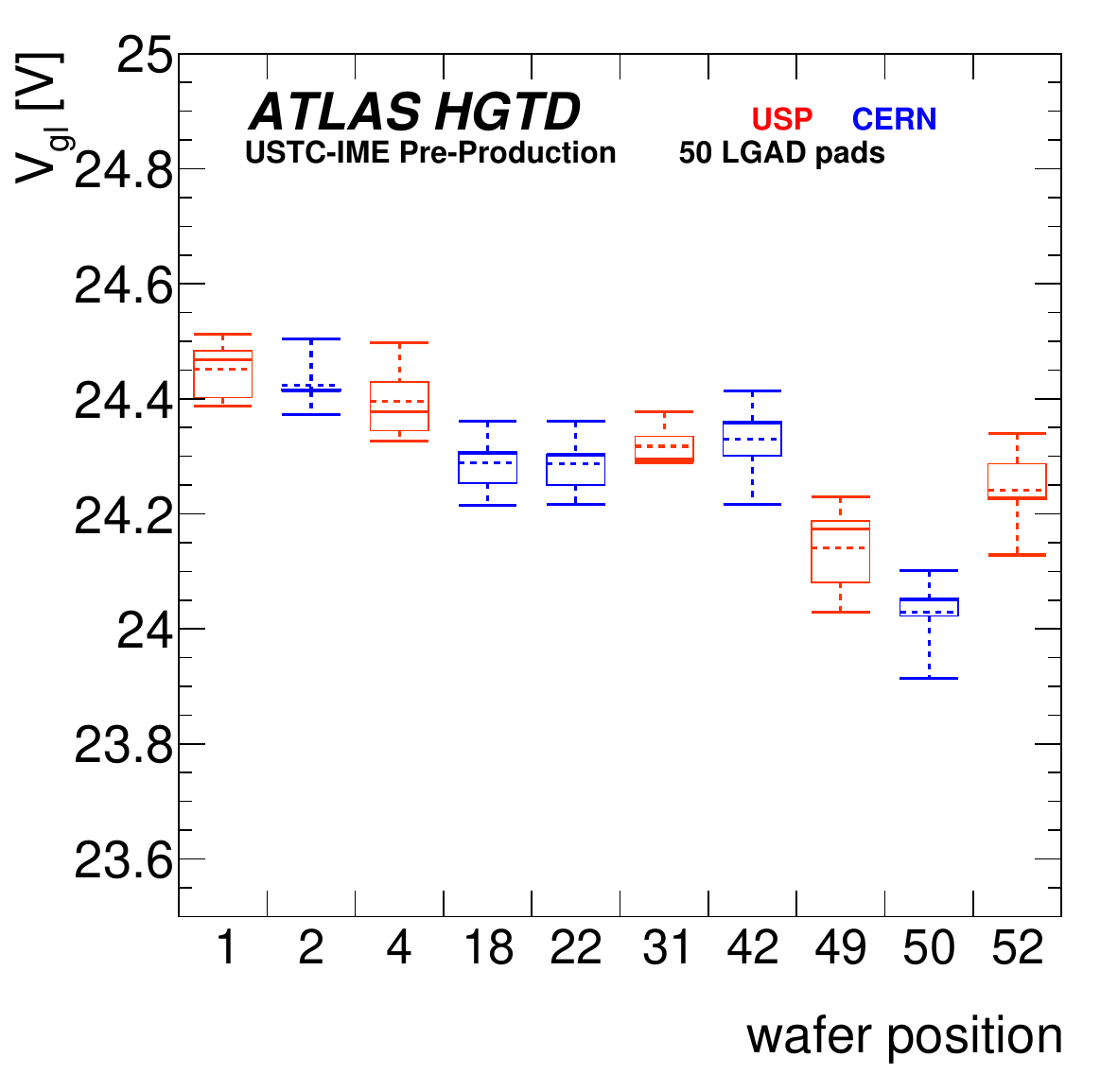}
    }
    \caption{Gain-layer depletion voltage distribution per wafer against the structure wafer position for the IHEP-IME (a) and USTC-IME (b) pre-production test-structure LGADs. The whiskers of the candles represent the minimum and maximum values of the distributions, with the dashed line being the median and the solid line the mean, while the box edges represent the first and the third quartile of the distributions.
    }
    \label{fig:pos_correlations_vgl}
\end{figure}

\begin{figure}[htbp]
    \centering
    \subfloat[]{
         \includegraphics[width=0.4\textwidth]{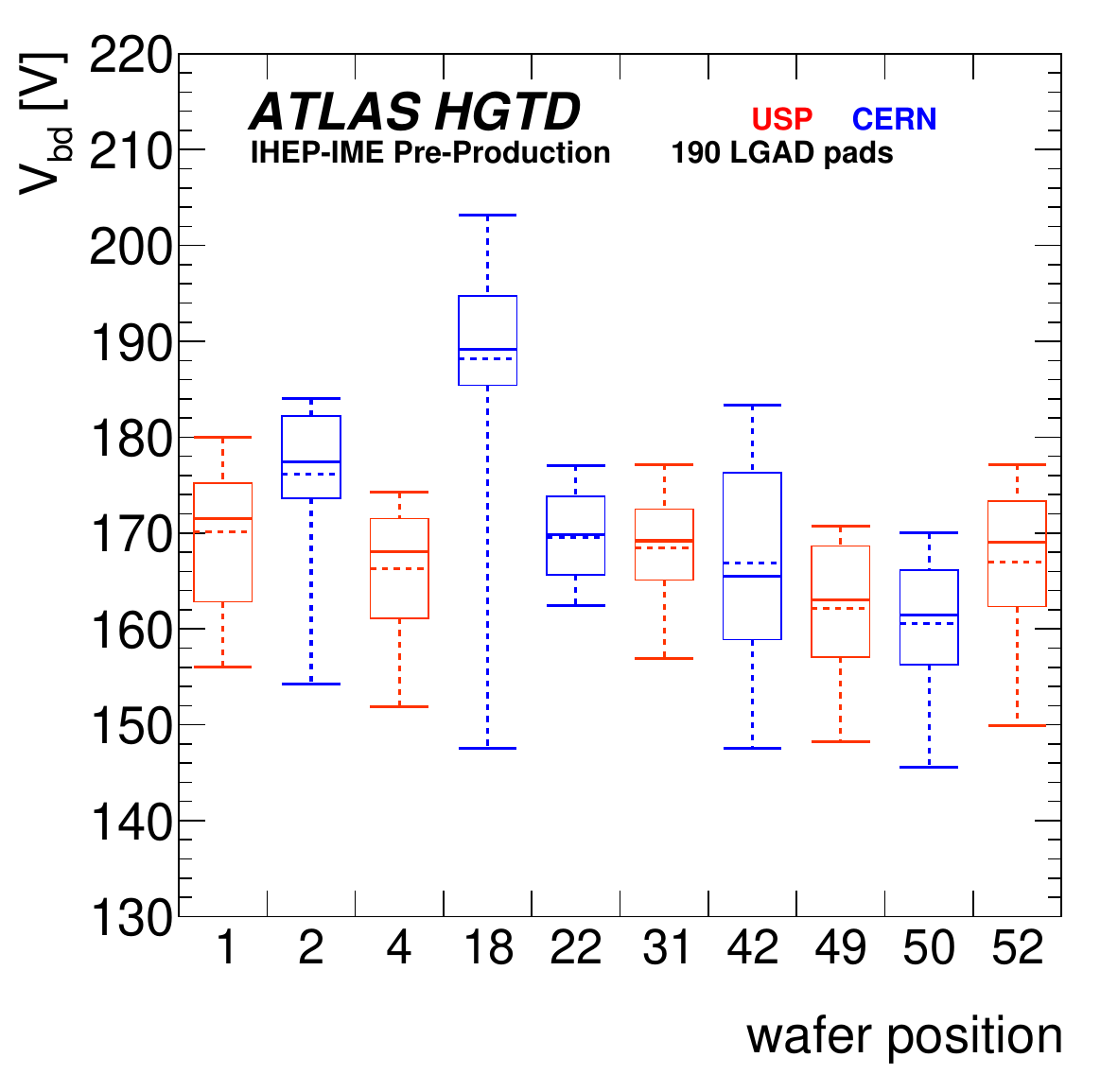}
         }  \hspace{10pt}
    \subfloat[]{
        \includegraphics[width=0.4\textwidth]{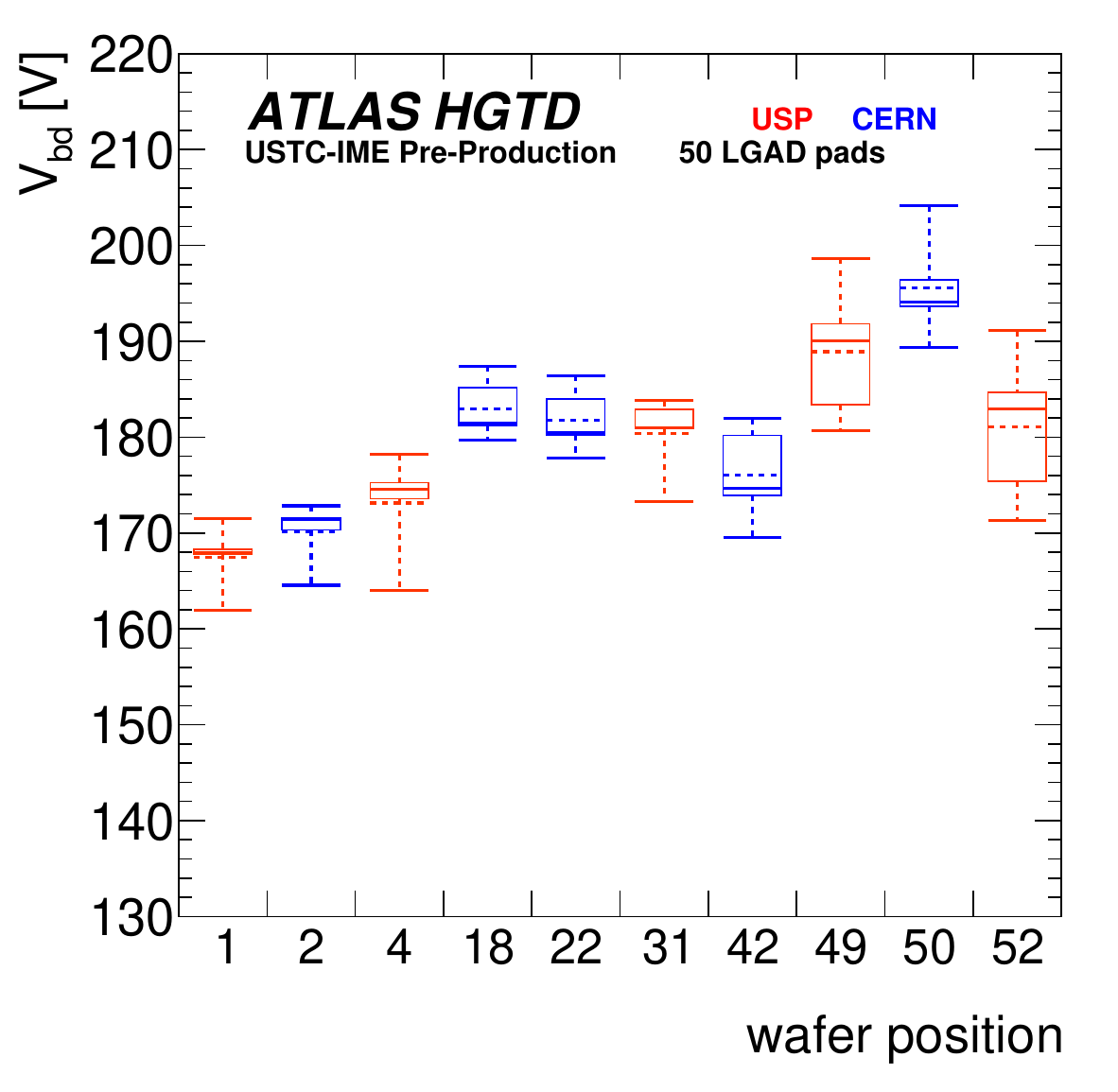}
        }
    \caption{Breakdown voltage distribution per wafer against the structure wafer position for the IHEP-IME (a) and USTC-IME (b) pre-production test-structure LGADs. The whiskers of the candles represent the minimum and maximum values of the distributions, with the dashed line being the median and the solid line the mean, while the box edges represent the first and the third quartile of the distributions.
    }
    \label{fig:pos_correlations_vbd}
\end{figure}

Besides the direct correlation between $V_{\mathrm{gl}}$ and $V_{\mathrm{bd}}$, the correlation of these parameters to the test-structure position on the wafers is studied. The results are shown in \cref{fig:pos_correlations_vgl,,fig:pos_correlations_vbd}. For the IHEP design there is no evident correlation of the two parameters with the wafer position. On the other hand, there is a correlation for the USTC design. Positions 49, 50 and 52 are neighbouring positions on the bottom edge of the wafer (see \cref{fig:wafer_photo}) with a distinct lower (higher) gain-layer depletion (breakdown) voltage. This also relates with what is seen on the direct $V_{\mathrm{gl}}$ and $V_{\mathrm{bd}}$ correlation plot (\cref{fig:correlation}), in which a strong correlation is observed.

\FloatBarrier

\subsection{MOS Capacitor}
\begin{figure}[htbp]
    \centering
    \subfloat[]{
         \includegraphics[width=0.4\textwidth]{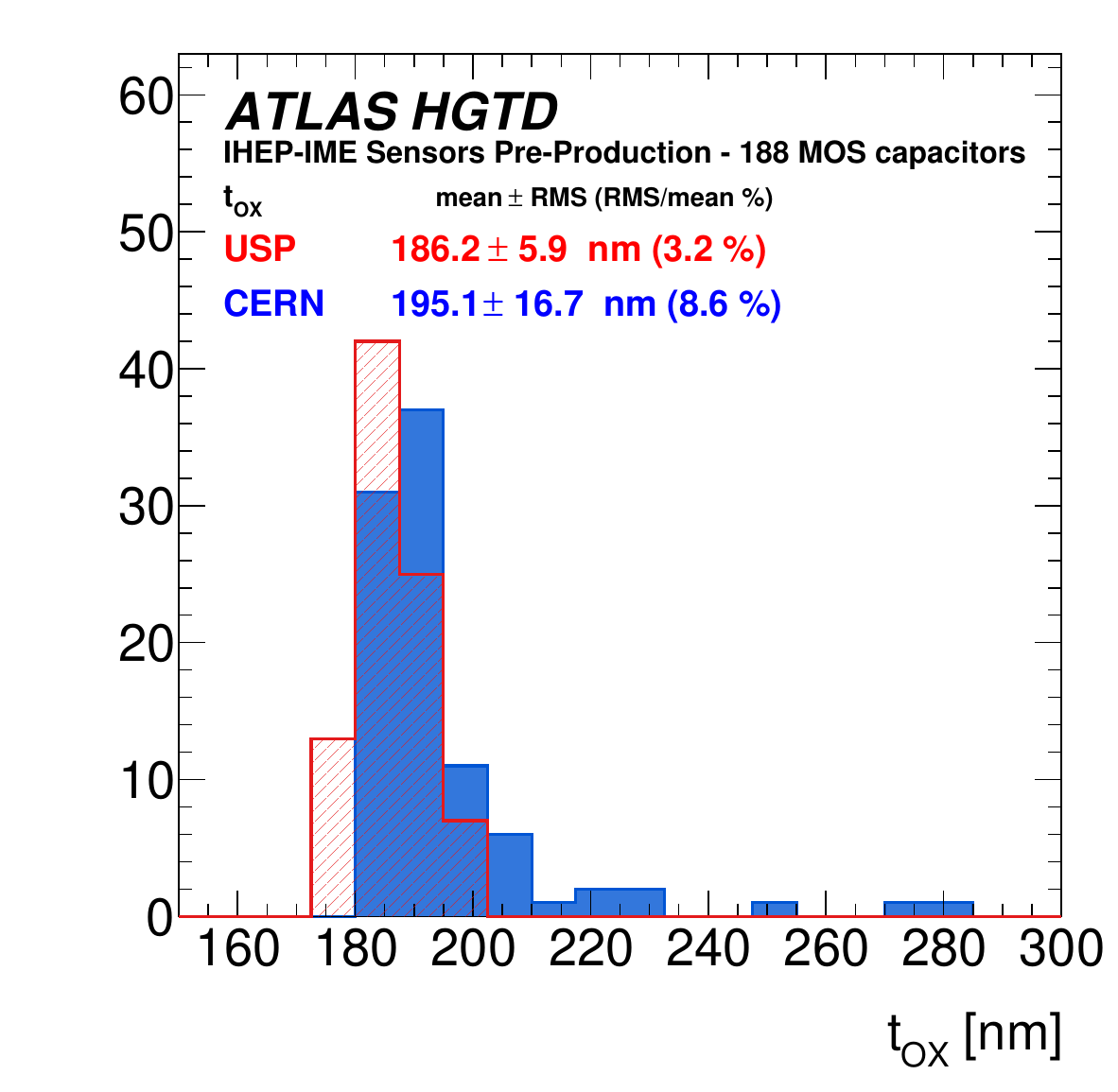}
         }
    \hspace{10pt}
    \subfloat[]{
         \includegraphics[width=0.4\textwidth]{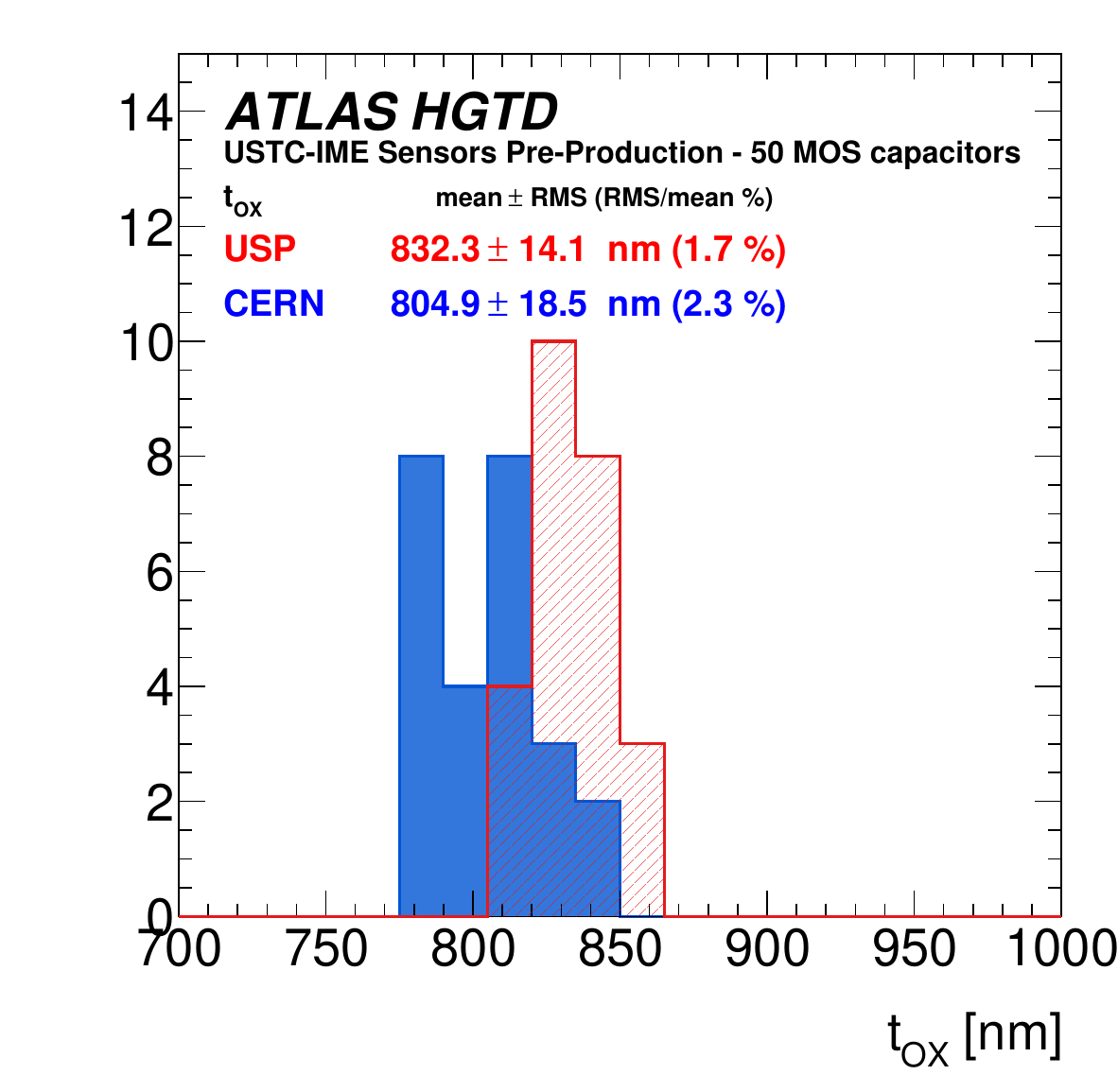}
        }
    \caption{Oxide thickness of IHEP-IME (a) and USTC-IME (b) wafers.}
    \label{fig:oxide_thickness}
\end{figure}

In the following, the results obtained for the MOS capacitor are presented. \Cref{fig:oxide_thickness} shows the extracted oxide thickness of the IHEP-IME and USTC-IME wafers using the MOS capacitor of the test-structures. For IHEP-IME wafers, the mean thickness is $(186.2 \pm 5.9)\unit{nm}$ for CERN and $(195.1 \pm 16.7)\unit{nm}$ for USP. For USTC-IME wafers the thickness of the $\mathrm{SiO_2}$ layer was measured to be $(804.9 \pm 18.5)\unit{nm}$ (CERN) and $(832.3 \pm 14.1)\unit{nm}$ (USP). There is good agreement between measurement sites. The difference between the vendors is expected by the design.

\begin{figure}[htbp]
    \centering
    \subfloat[]{
         \includegraphics[width=0.4\textwidth]{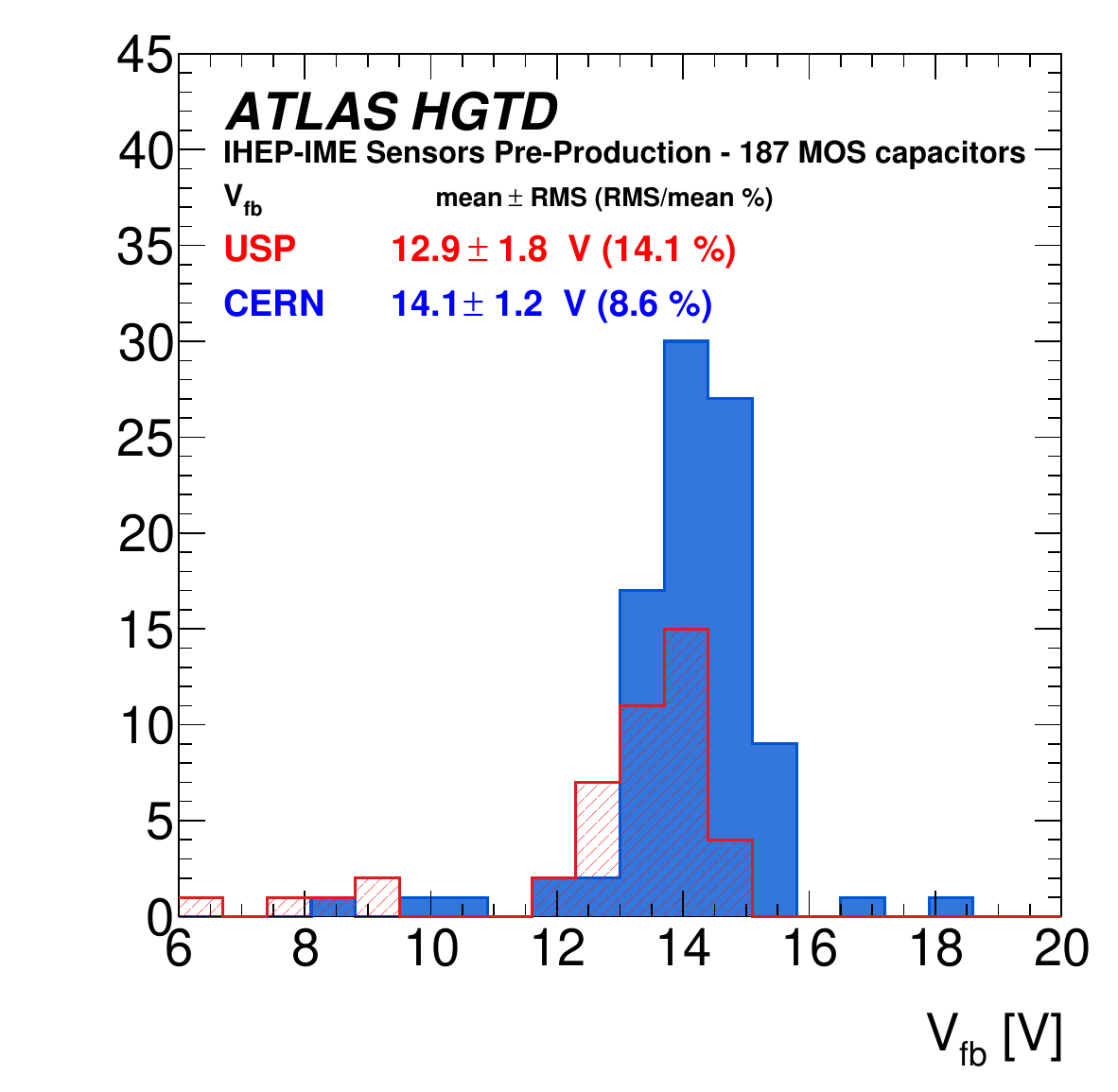}
         }
    \hspace{10pt}
    \subfloat[]{
         \includegraphics[width=0.4\textwidth]{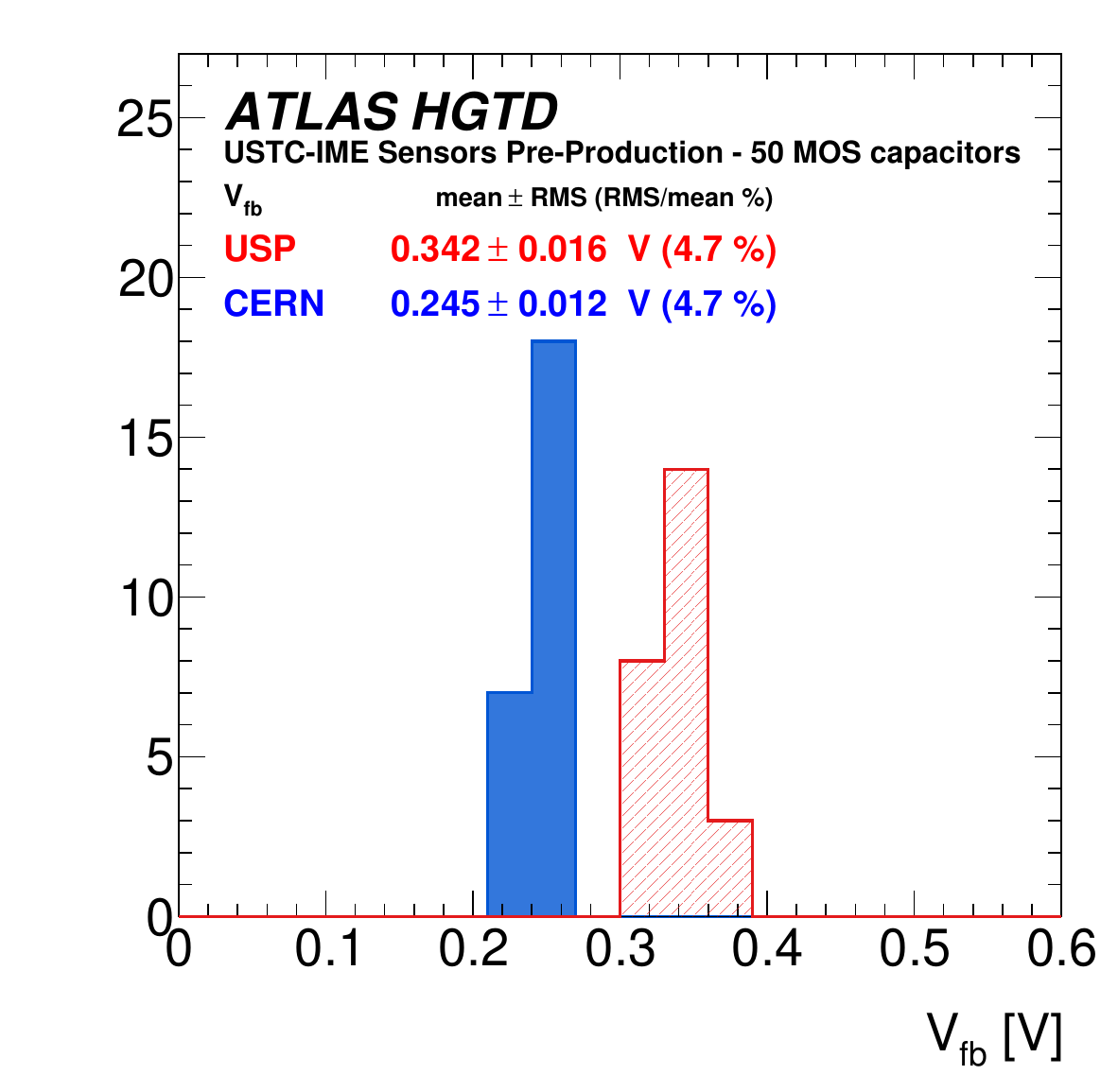}
        }
    \caption{Flat-band voltages of the MOS capacitor for IHEP-IME (a) and USTC-IME (b) structures.}
    \label{fig:V_fb}
\end{figure}

The obtained flat-band voltages are shown in \cref{fig:V_fb} for both designs. For the IHEP design, the mean flat-band voltage is $(14.1 \pm 1.2)\unit{V}$ (CERN) and $(12.9 \pm 1.8)\unit{V}$ (USP). For the USTC design, the obtained flat-band voltage is $(0.245 \pm 0.012)\unit{V}$ for CERN and $(0.342 \pm 0.016)\unit{V}$ for USP. Also in this case, the difference between the vendors is expected by the design.

\FloatBarrier

\subsection{VDP Structures}
\subsubsection{Results for \texorpdfstring{$\mathrm{n^+}$}{n+}}
\begin{figure}[htbp]
    \centering
    \subfloat[]{
         \includegraphics[width=0.4\textwidth]{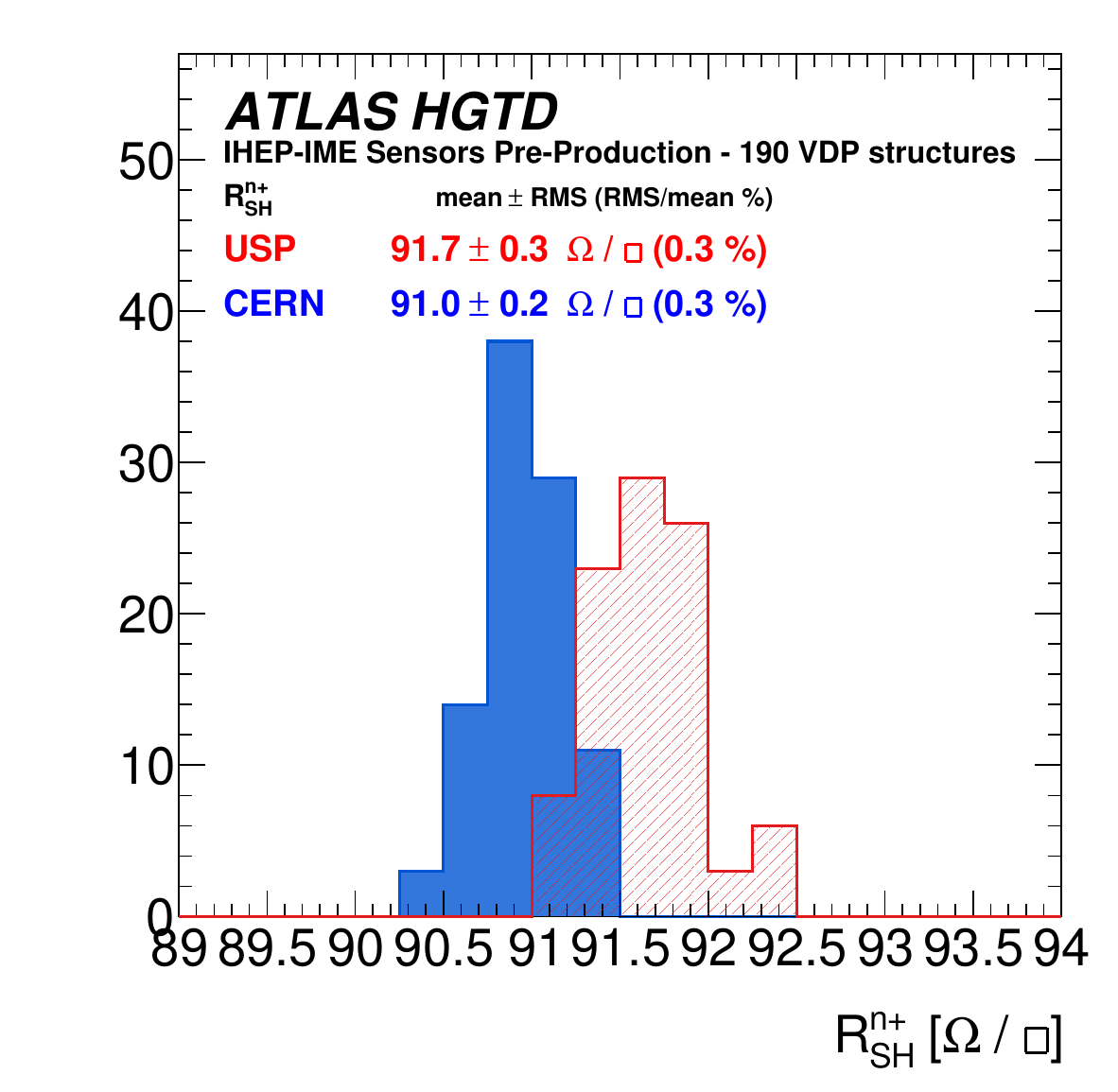}
         }
    \hspace{10pt}
    \subfloat[]{
         \includegraphics[width=0.4\textwidth]{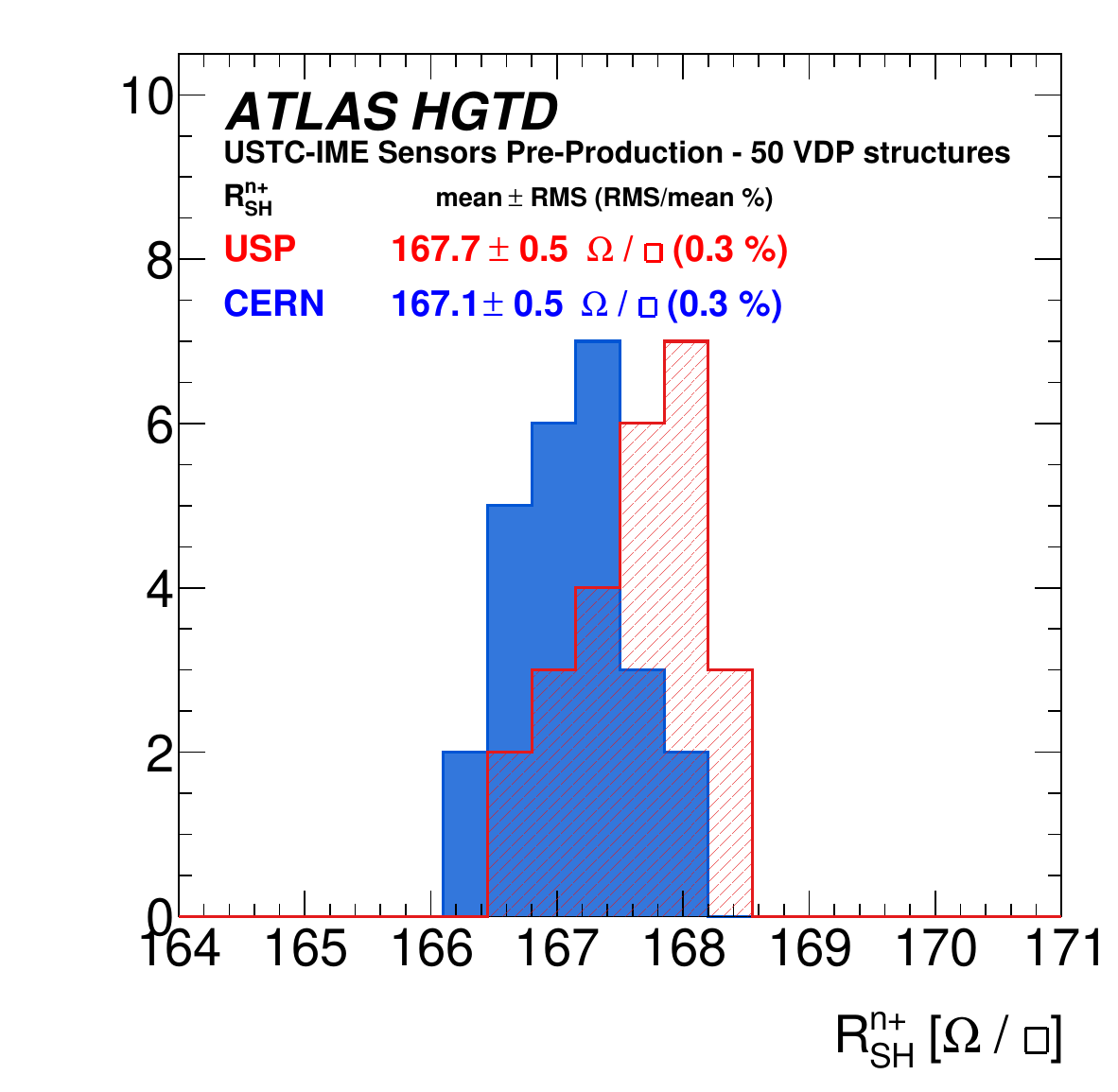}
        }
    \caption{Sheet resistances of the $\mathrm{n^+}$ substrate for IHEP-IME (a) and USTC-IME (b) structures.}
    \label{fig:n+}
\end{figure}

\Cref{fig:n+} shows the measured sheet resistance of the $\mathrm{n^+}$ implant of the IHEP-IME and the USTC-IME wafers. The resistance measured for the IHEP design is $(91.0 \pm 0.2)\unit{\Omega / \Box}$ at CERN and $(91.7 \pm 0.3)\unit{\Omega / \Box}$ at USP. For the USTC design, the resistance was measured to be $(167.1 \pm 0.5)\unit{\Omega / \Box}$ at CERN and $(167.7 \pm 0.5)\unit{\Omega / \Box}$ at USP. There is good agreement between the two testing sites. The very low relative RMS of the sheet resistance of the $\mathrm{n^+}$ layer, $0.3\%$ in all cases, indicates a very uniform doping profile.

\subsubsection{Results for p-stop}
\begin{figure}[htbp]
    \centering
    \subfloat[]{
         \includegraphics[width=0.4\textwidth]{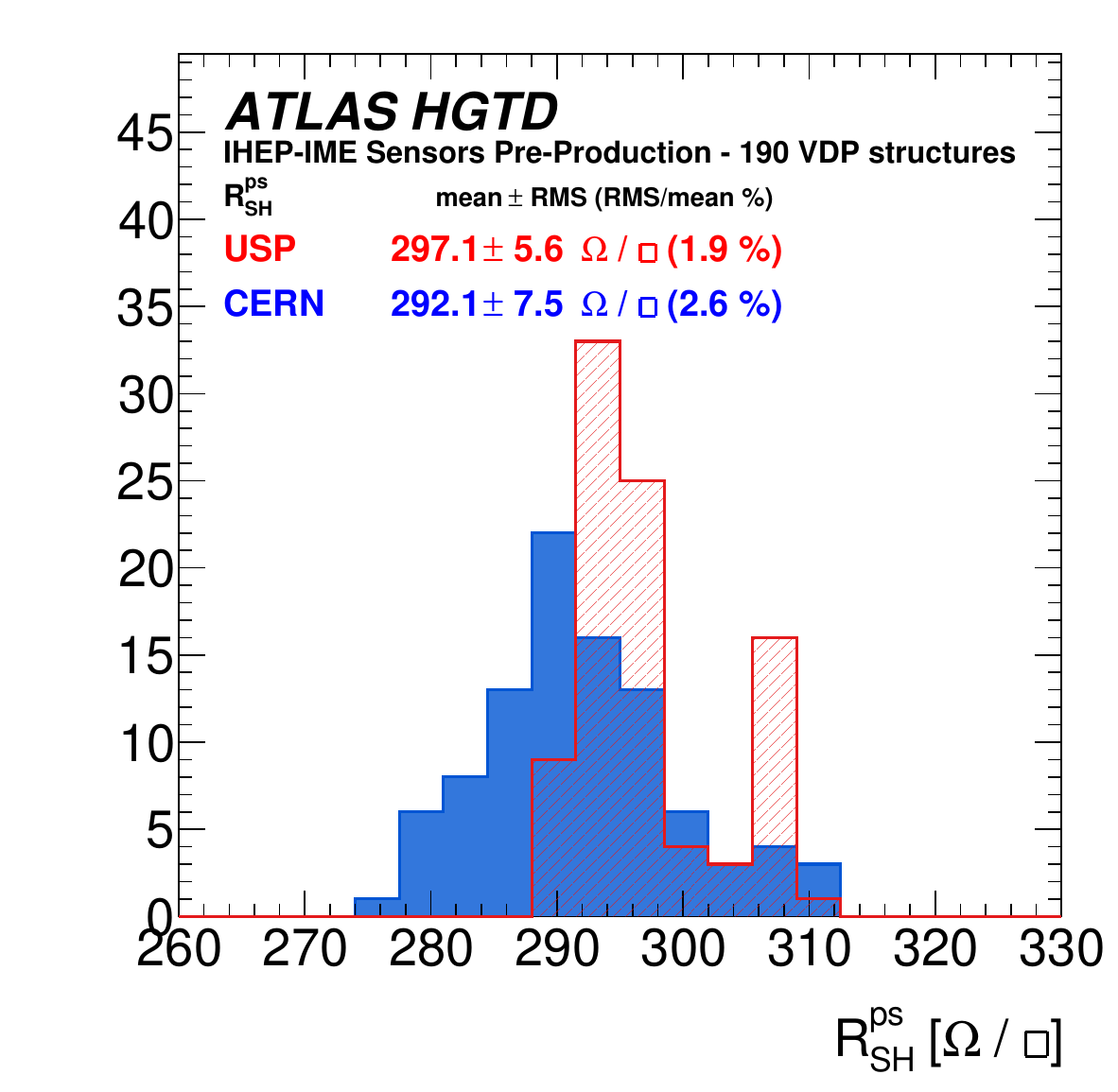}
         }
    \hspace{10pt}
    \subfloat[]{
         \includegraphics[width=0.4\textwidth]{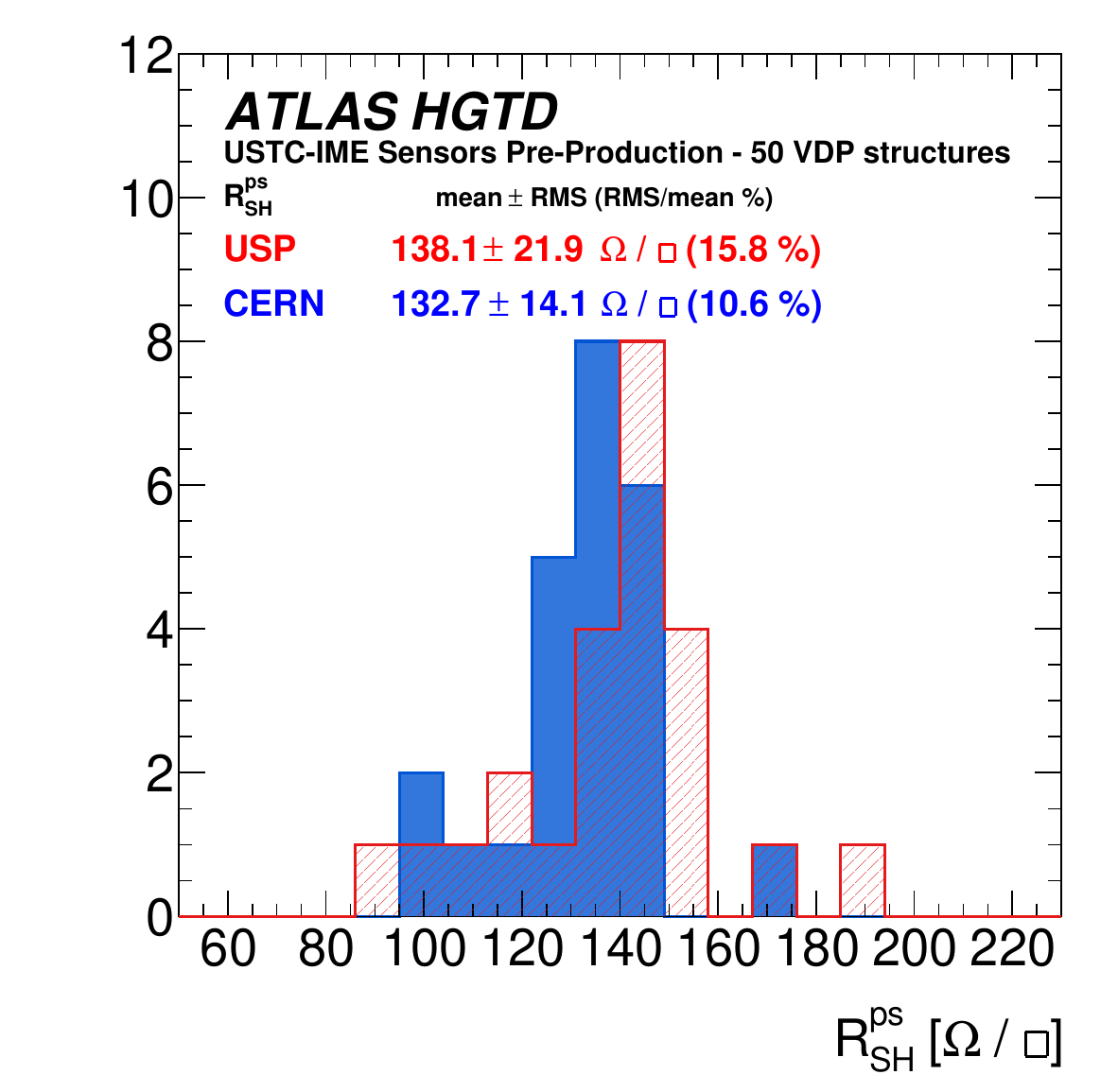}
        }
    \caption{Sheet resistance of the p-stop implant for IHEP-IME (a) and USTC-IME (b) structures.}
    \label{fig:p+}
\end{figure}

The sheet resistance of the p-stop implant is shown in \cref{fig:p+} for the IHEP and the USTC designs. For the IHEP design, the mean measured resistance is $(292.1 \pm 7.5)\unit{\Omega / \Box}$ (CERN) and $(297.1 \pm 5.6)\unit{\Omega / \Box}$ (USP), while for the USTC design the mean resistance is $(132.7 \pm 14.1)\unit{\Omega / \Box}$ (CERN) and $(138.1 \pm 21.9)\unit{\Omega / \Box}$ (USP). Again, for this measurement, there is an agreement between the two testing sites. The sheet resistance of the p-stop being the same order of magnitude as the $\mathrm{n^+}$ implant, known to be one of the diode electrode contacts (essentially a conductor). This ensures electrical isolation between the pads, as the p-stop creates superficial back-to-back semiconductor junctions with the neighbouring $\mathrm{n^+}$ electrodes.

\subsubsection{Results for Al}
\begin{figure}[htbp]
    \centering
    \subfloat[]{
         \includegraphics[width=0.4\textwidth]{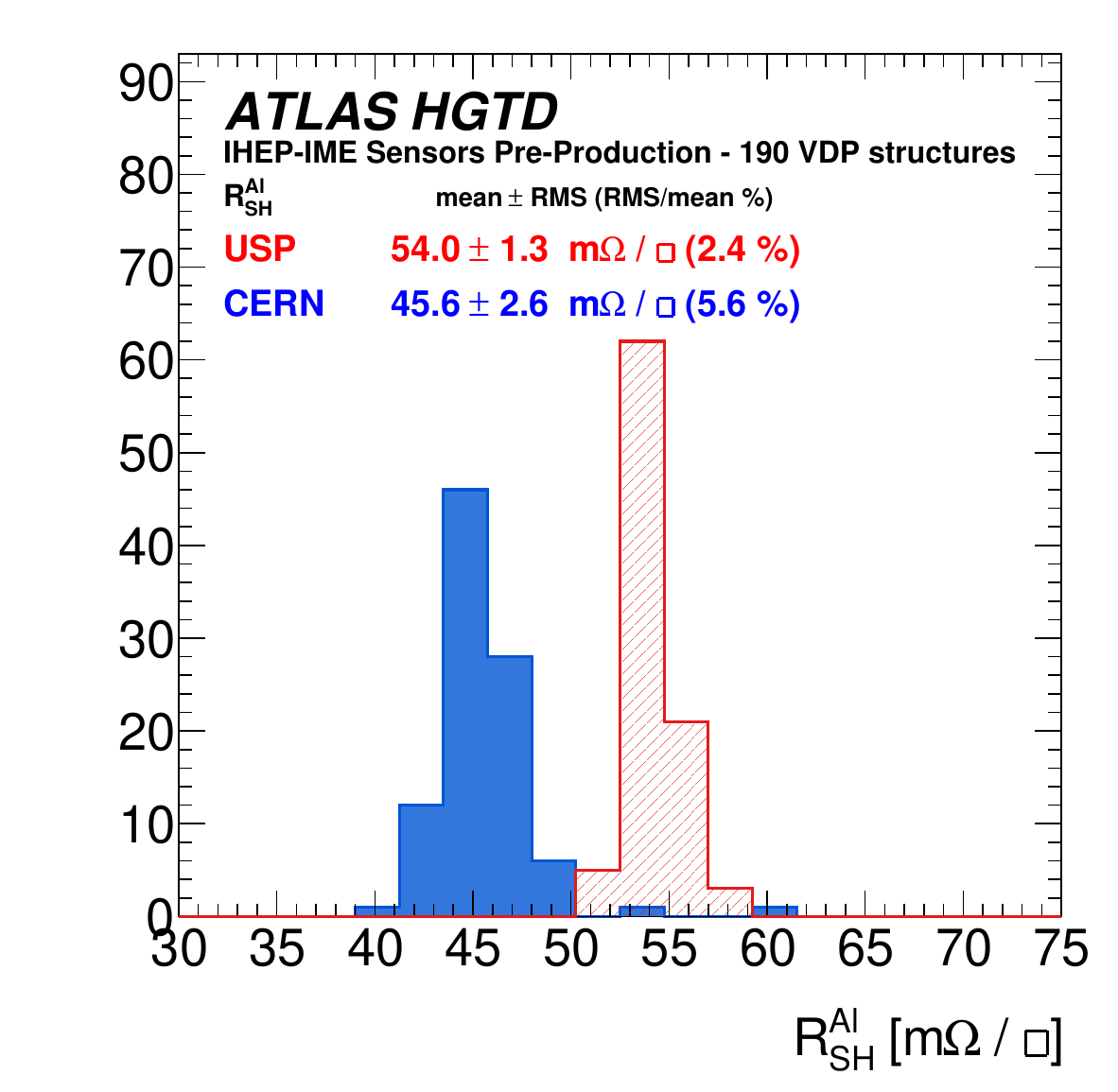}
         }
    \hspace{10pt}
    \subfloat[]{
         \includegraphics[width=0.4\textwidth]{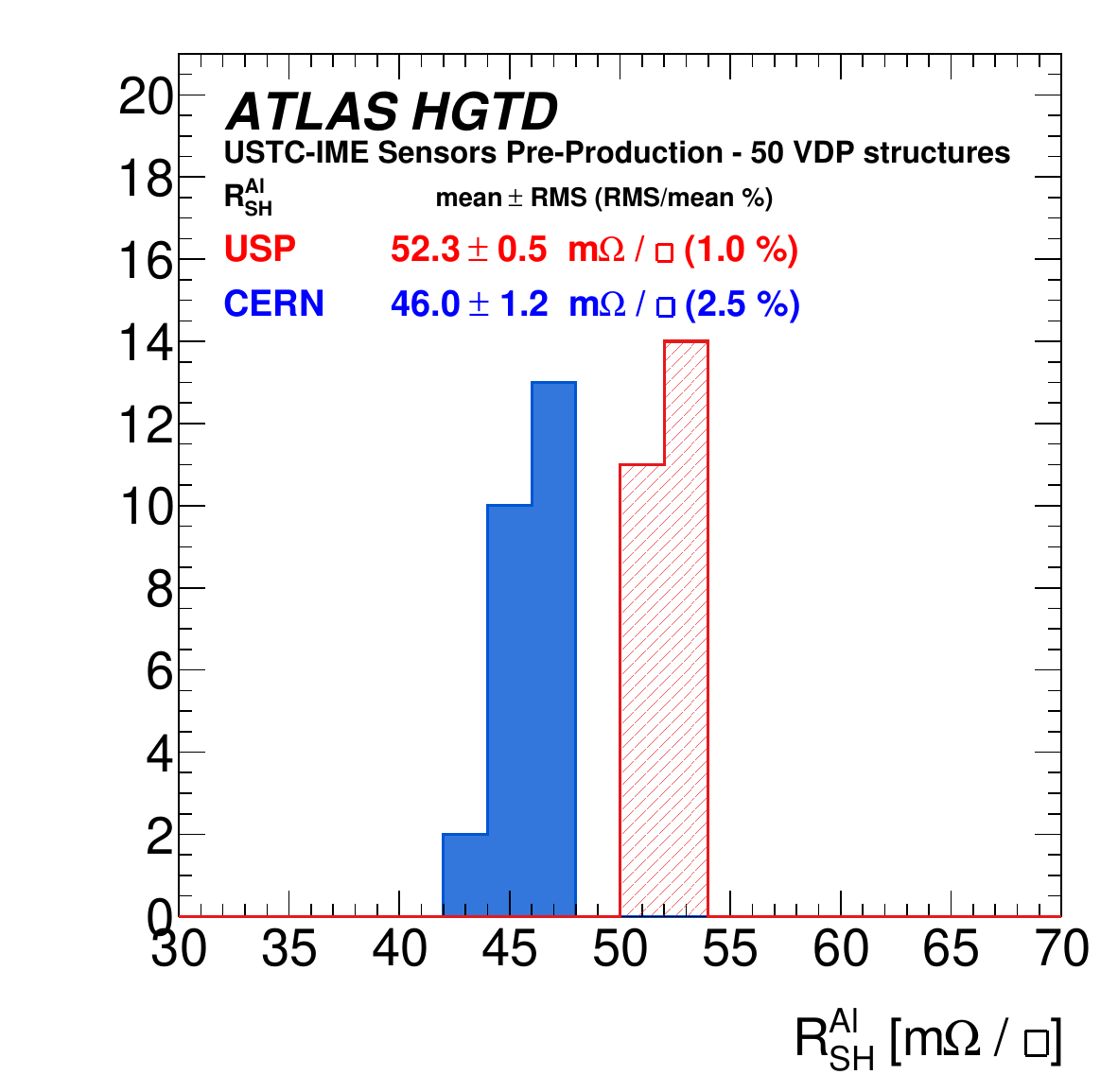}
        }
    \caption{Sheet resistance of the aluminium layer for IHEP-IME (a) and USTC-IME (b) structures.}
    \label{fig:al}
\end{figure}

\Cref{fig:al} shows the measured sheet resistance of the aluminium lines of the IHEP-IME and the USTC-IME wafers. For the IHEP design, the mean resistance was $(45.6 \pm 2.6) \unit{m\Omega / \Box}$ for CERN and $(54.0 \pm 1.3) \unit{m\Omega / \Box}$ for the USP measurements. For the USTC design, the mean resistance was $(46.0 \pm 1.2) \unit{m\Omega / \Box}$ at CERN and $(52.3 \pm 0.5) \unit{m\Omega / \Box}$ at USP. For both designs, there is a systematic tension between the two sites, as USP observes higher resistance than CERN. Slight temperature deviations or different parasitic resistance between the setups (e.g. cabling) are relevant in this case, due to the low resistivity of aluminium. However, the small relative RMS of the distributions, below $6\%$ for IHEP and $3\%$ for USTC, indicates good thickness uniformity of the aluminium layer.

\FloatBarrier

%% file: sections/conclusions.tex
\section{Conclusion and Outlook}
\label{sec:conclusion}

For the Process Quality Control of the HGTD sensors, test-structures are produced alongside the main sensors on the wafers. They include LGADs, a PIN diode, a MOS capacitor and VDP structures, all measured during the HGTD sensor pre-production. Several technology parameters are extracted that are used to monitor the wafer quality and uniformity during production and to spot any parameter deviation over large time scales.

From the pre-production of the HGTD sensors that corresponds to $5\%$ of the total sensor production, 19 IHEP-IME and 5 USTC-IME wafers have been tested. Ten test-structures per wafer were measured at two testing sites, CERN and USP. The measurements were conducted in a semi-automatic way, allowing efficient mass testing of structures during production.

The results show good agreement between the testing sites, ruling out setup-induced systematic effects. The consistency of the measurements demonstrates the capabilities of the setups that enable low-noise measurements resulting in this level of precision. Several technology parameters were extracted by measuring the test-structures. The measured parameters lie in general within the expectations by the designs. In particular, the gain-layer depletion voltage of the LGAD showed excellent uniformity over the whole pre-production, in the $2\%$-level for IHEP structures and in the sub-$1\%$-level for the USTC structures. All pre-production wafers meet the requirement of the $2\%$ maximum relative RMS. The LGAD breakdown voltage distribution complies with measurements on the main sensors \cite{SQC}, while the low relative RMS of the $\mathrm{n^+}$-substrate resistance shows a uniform doping profile. In some cases, a slight disagreement between the measurement sites has been observed, e.g. for the leakage current of the PIN diode. By conducting the PQC in two different setups helped in validating the results and in understanding possible setup-induced systematics that explain such slight deviations.

Measurements conducted in the pre-production phase consolidated the two setups in preparation for the production. A concrete measurement procedure has been established and acceptance criteria have been defined for the production wafers, while the extracted parameters have set a benchmark for the whole production.

%% file: sections/acknowledgements.tex
\section*{Acknowledgements}
We gratefully acknowledge the financial support from the Slovenian Research and Innovation Agency (ARIS P1-0135, ARIS J7-4419), Slovenia; the National Natural Science Foundation of China (No. W2543001) and the Ministry of Science and Technology of China (No. 2023YFA1605901), China and FAPESP (2020/04867-2, 2022/14150-3, 2023/18486-9 and 2023/18484-6), MCTI/CNPq (INCT CERN Brasil 406672/2022-9) and CAPES - Code 001, Brazil. We acknowledge the support from BMFTR, Germany; NWO, Netherlands; and FCT, Portugal.